\documentclass[11pt,a4paper]{article}

\usepackage[utf8]{inputenc}
\usepackage[UKenglish]{babel}
\usepackage[p,osf]{cochineal}
\usepackage[varqu,varl,var0]{inconsolata}
\usepackage[scale=.95,type1]{cabin}
\usepackage[cochineal,vvarbb]{newtxmath}

\usepackage[top=2.4cm, bottom=3.0cm, left=2.4cm, right=2.4cm]{geometry}
\usepackage{setspace}
\makeatletter
\g@addto@macro\bfseries{\boldmath}
\makeatother
\usepackage{fancyhdr}
\usepackage{amsmath,amsthm}
\usepackage{amsfonts}
\usepackage{mathrsfs}
\usepackage{bm}
\usepackage{slashed}
\usepackage{mathtools}
\DeclareMathAlphabet{\mathpzc}{OT1}{pzc}{m}{it}

\theoremstyle{definition}

\numberwithin{equation}{section}
\allowdisplaybreaks
\usepackage{braket}

\usepackage{enumitem}
\usepackage{array}
\renewcommand{\arraystretch}{1.0}
\usepackage{tabularx}

\usepackage[textfont=it]{caption} 

\usepackage{hyperref}
\hypersetup{
    colorlinks,%
    citecolor=blue,%
    filecolor=blue,%
    linkcolor=blue,%
   	urlcolor=blue,
   	linktoc=page
}

\usepackage{cite}

\usepackage[toc,page]{appendix}

\usepackage{graphicx}
\usepackage{float}
\usepackage{subfig}
\usepackage{tikz}
\usetikzlibrary{calc}
\usetikzlibrary{decorations.pathreplacing}
\usetikzlibrary{decorations.pathmorphing}
\usetikzlibrary{decorations.markings}
\usetikzlibrary{arrows.meta}
\usetikzlibrary{positioning}
\usetikzlibrary{math}
\tikzset{every picture/.style={font issue=\footnotesize},
         font issue/.style={execute at begin picture={#1\selectfont}}
        }
\usepackage{xcolor}
\definecolor{TUWblue}{RGB}{0,107,171}
\definecolor{DarkGreen}{RGB}{0,128,0}
\definecolor{Xblue}{RGB}{1,66,106}
\definecolor{Cred}{RGB}{192,0,0}
\usepackage{mdframed}

\newcommand{\nn}{\nonumber}

\renewcommand{\textbf}[1]{\begingroup\bfseries\mathversion{bold}#1\endgroup}

\usepackage{pict2e}
\makeatletter
\newcommand{\loplus}{\mathbin{\mathpalette\dog@lsemi{+}}}
\newcommand{\dog@lsemi}[2]{\dog@semi{#1}{#2}{270,90}}
\newcommand{\dog@semi}[3]{%
  \begingroup
  \sbox\z@{$\m@th#1#2$}%
  \setlength{\unitlength}{\dimexpr\ht\z@+\dp\z@\relax}%
  \makebox[\wd\z@]{\raisebox{-\dp\z@}{%
    \begin{picture}(1,1)
    \linethickness{\variable@rule{#1}}
    \roundcap
    \put(0.5,0.5){\makebox(0,0){\raisebox{\dp\z@}{$\m@th#1#2$}}}
    \put(0.5,0.5){\arc[#3]{0.5}}
    \end{picture}%
  }}%
  \endgroup
}
\newcommand{\variable@rule}[1]{%
  \fontdimen8  
  \ifx#1\displaystyle\textfont3\else
    \ifx#1\textstyle\textfont3\else
      \ifx#1\scriptstyle\scriptfont3\else
        \scriptscriptfont3\relax
  \fi\fi\fi
}
\makeatother
\usepackage[normalem]{ulem} 
\usepackage{comment}

\usepackage{upgreek}
\usepackage{booktabs}

\newcommand{\vol}{\text{vol}_{\mathscr{I}}}

\def\bz{{\bar{z}}}
\newcommand{\vp}{\varphi}
\def\bpM{\begin{pmatrix}}
\def\epM{\end{pmatrix}}
\def\m{{\mu^z_{\bar{z}}}}
\def\mb{{\mu^{\bar{z}}_z}}
\newcommand{\mmb}{1 - \m \mb}
\newcommand{\pa}{\partial}
\newcommand{\vpb}{\bar{\vp}}
\newcommand{\norm}[1]{\left\lVert#1\right\rVert}

\def\Diff{\mathrm{Diff}}
\def\w{\wedge}
\def\o{\omega}
\def\O{\Omega}
\def\bp{\pa_{\bar z}}

\newcommand{\sG}{s_{_{\text{BMS}}}}

\begin{document}

\setstretch{1.1}

\setcounter{tocdepth}{2}

\begin{titlepage}

\begin{flushright}
\end{flushright}
\vspace{0.5cm}

\begin{center}
{\LARGE{\textbf{The Holographic 
Weyl--Carroll Anomaly
}}}
\end{center}

\vspace{7mm}
\begin{center} 
Arnaud Delfante$^a$, Simon Pekar$^b$, Matthieu Vilatte$^b$, and Tom Wetzstein$^{c}$

\vspace{2mm}
\normalsize
\bigskip\medskip
$^a$\textit{Department of Physics, College of Sciences, and Research Institute of Basic Science,\\ Kyung Hee University, Seoul 02447, Korea\\
\vspace{6mm}
$^b$\textit{Service de Physique de l'Univers, Champs et Gravitation, \\ Université de Mons -- UMONS, Place du Parc 20, 7000 Mons, Belgium}\\
\vspace{6mm}
$^c$\textit{Quantum Gravity Unit, Okinawa Institute of Science and Technology, \\ 1919-1 Tancha, Onna-son, Okinawa 904-0495, Japan}\\
}

\vspace{30pt}

\begin{abstract}

Using BRST methods, we perform an exhaustive classification of the possible local background anomalies of two-dimensional Carrollian field theories defined on a null manifold endowed with a conformal geometry, identifying in particular a mixed anomaly involving Carroll boosts and Weyl transformations. We then show how this classification leads to the centrally extended BMS$_3$ algebra, with initially undetermined central charges. Interpreting the general null manifold as null infinity of a three-dimensional asymptotically flat spacetime, we compare this intrinsically determined anomaly structure with the one obtained from Einstein gravity in the bulk through holographic renormalization prescriptions. 
To this end, we derive the asymptotic Ward identities in both covariant Newman--Unti and Bondi--Weyl gauges.
Matching the bulk and boundary results determines the central charges and provides a quantum test of flat-space holography in three bulk dimensions.

\end{abstract}

\end{center}

\end{titlepage}

\newpage

\setcounter{page}{2}

\begin{spacing}{0.85}

\tableofcontents

\end{spacing}

\vspace{15pt}
\noindent
\hrulefill

\section{Introduction}

In AdS/CFT, the trace anomaly of the boundary theory
is one of the cleanest entries of the holographic
dictionary. For gravity in AdS$_3$, the
boundary Weyl anomaly is characterized by the
Brown--Henneaux central charges
$c=\bar c=3\ell/(2G)$ \cite{Brown:1986nw}. 
Henningson and Skenderis derived this anomaly from the logarithmic divergence of the regulated on-shell action \cite{Henningson:1998gx}. 
This comparison, known as holographic anomaly matching,
forms part of holographic renormalization
\cite{Skenderis:1999nb,deHaro:2000vlm} and has two
complementary halves: an intrinsic
boundary classification of the possible anomalies
\cite{Bonora:1985cq,Deser:1993yx,Boulanger:2007st,Boulanger:2007ab},
and a bulk computation that determines which
of these anomalies are realized and fixes their
coefficients, thereby determining the
corresponding central charges \cite{Henningson:1998gx,Skenderis:2002wp}.
This is one of the great successes of the holographic
correspondence: UV-protected quantities can be
computed independently on both sides of the duality
and are shown to agree. 

The BRST formalism provides a natural framework for
the intrinsic boundary classification.
Indeed, consistent local anomalies are classified by
the local BRST cohomology at ghost number one
\cite{Bonora:1982ve,Baulieu:1984iw,Barnich:2000zw},
so that their representative-independent content is encoded
in their cohomology classes. Local counterterms can
change the representatives of these classes,
redistributing anomalous contributions among the Weyl,
diffeomorphism and, in a local-frame formulation,
Lorentz Ward identities
\cite{Bardeen:1984pm,Baulieu:1984pf,Baulieu:1989dg}.
We will therefore adopt this approach in the present
paper.

In contrast to AdS/CFT, the duality for spacetimes with
vanishing cosmological constant remains less well-established, with many key elements of the holographic
dictionary still missing. The conformal boundary of asymptotically flat spacetimes, $\mathscr I^+$, is null, and usual arguments based on conformal symmetry do not directly apply. Instead, the relevant kinematical arena is that of \emph{Carrollian} physics \cite{Bagchi:2025vri,Ruzziconi:2026bix,Duval:2014uva}, understood as the vanishing effective speed of light regime on the boundary \cite{Leblond,Ciambelli:2025unn}. Although the classical aspects of a correspondence are being increasingly understood (see, e.g., \cite{Bagchi:2010zz,Barnich:2012aw,Barnich:2012rz,Bagchi:2012xr,Barnich:2013yka,Ciambelli:2018wre,Donnay:2022aba,Campoleoni:2023fug,Fiorucci:2025twa,Geiller:2025dqe,Hartong:2025jpp}), results holding at one loop are scarce~\cite{Barnich:2015mui,Cotler:2024xhb,Aggarwal:2025hji,Chen:2024voz}. 

In four bulk dimensions, an intrinsic BRST classification of extended-BMS anomalies at $\mathscr I^+$ finds no supertranslation anomaly and two superrotation central charges, matched to the bulk by $c_\xi = c_{\bar\xi} = 1/4\pi G$ through the logarithmic soft graviton theorem \cite{Agrawal:2023zea,Baulieu:2025itt}.
Other anomaly-related developments include the bulk
derivation of a distinct superrotation anomaly
\cite{Baulieu:2023wqb,Baulieu:2024oql} and its associated
field-dependent central extension~\cite{Barnich:2011mi,Barnich:2017ubf}.
A putative local Carroll boost anomaly has also been observed
through a proposal of holographic renormalization procedure
\cite{Hartong:2025jpp,Hartong:2026rbr}.
The precise relation between these results,
including their intrinsic boundary origin, will
be presented in a forthcoming work
\cite{Baulieu:2026tba}.
However, the physical role of the field-dependent central extension
is still under discussion
\cite{Distler:2018rwu,Campiglia:2021bap,Rignon-Bret:2024gcx},
making its interpretation less straightforward
than that of the Brown--Henneaux central charges. More generally, these four-dimensional flat-space
results differ sharply from the standard
AdS$_4$/CFT$_3$ picture, where the local Weyl
anomaly vanishes \cite{Henningson:1998gx}.
It is therefore important to first understand how the
Henningson--Skenderis program is realized in
three-dimensional asymptotically flat gravity, which offers a closer parallel with
AdS$_3$/CFT$_2$ and a more direct arena for relating
intrinsic boundary anomalies to their bulk
realization.

For three-dimensional asymptotically flat gravity, the relevant asymptotic symmetry algebra is $\mathfrak{bms}_3$: the semi-direct sum of the Witt algebra of superrotations $L_m$ with an abelian ideal of supertranslations $M_m$. Barnich and Comp\`ere showed that the associated charge algebra carries a classical central extension of Virasoro type \cite{Barnich:2006av}. The most general central extension~\cite{FarahmandParsa:2018ojt} takes the form
\begin{equation} \label{eq: BMS3}
\begin{aligned}
i[L_m, L_n] &= (m-n)\, L_{m+n} + \frac{c_L}{12}\, m(m^2-1)\,\delta_{m+n,0}\,,\\
i[L_m, M_n] &= (m-n)\, M_{m+n} + \frac{c_M}{12}\, m(m^2-1)\,\delta_{m+n,0}\,,\\
i[M_m, M_n] &= 0\,,
\end{aligned}
\end{equation}
and Einstein gravity yields $c_L = 0$ and $c_M = 3/G$ \cite{Barnich:2006av,Barnich:2011ct}. This is the In\"on\"u--Wigner contraction of the two Brown--Henneaux Virasoro algebras with $c = \bar c = 3\ell/2G$ under $L_n = \mathcal{L}_n - \widebar{\mathcal{L}}_{-n}$ and $M_n = (\mathcal{L}_n + \widebar{\mathcal{L}}_{-n})/\ell$: the combination $c - \bar c$ survives as $c_L$, and $(c + \bar c)/\ell$ survives as $c_M$. Both the AdS and flat-space algebras display a unique central charge, hallmark of Einstein dynamics in the bulk. Since $c_L$ descends from $c - \bar c$, a non-vanishing $c_L$ requires parity-odd bulk dynamics, as in flat-space topologically massive gravity \cite{Bagchi:2012yk}.

This is still, however, not a complete holographic matching. Although the bulk renormalization procedure is known \cite{Hartong:2015usd,Geiller:2021vpg,Campoleoni:2022wmf} and a boundary analysis of the Weyl anomaly based on the centrally extended BMS$_3$ stress-tensor algebra was presented in \cite{Bagchi:2021gai}, what remains missing is a general two-dimensional, boundary-intrinsic analogue of the Bonora--Pasti--Bregola and Boulanger classification.
Concretely, no computation exists of the local BRST cohomology at ghost number one for two-dimensional conformal Carrollian theories coupled to a general Carrollian geometry, with diffeomorphisms, local Carroll boosts and Weyl rescalings gauged.
The missing step is to obtain this intrinsic
classification and establish its agreement with the anomaly structure derived from the
bulk, upon an appropriate identification of the anomaly coefficients. This is precisely the gap we close in this paper.

The bulk computation can be performed in a covariant Newman-Unti gauge, where the
boundary carries a Cartan frame and the residual symmetries
are boundary diffeomorphisms $\xi$, Weyl rescalings $\sigma$ and local Carroll
boosts $\lambda$.
As we will establish intrinsically, the possible
anomalies in these symmetries fall into three classes,
corresponding to pure Weyl, pure Carroll and mixed
Weyl--Carroll anomalies. Einstein gravity realizes only
the mixed class.
This can be seen already from the AdS$_3$ analysis, in which the ambiguity in the bulk
symplectic structure allows the Brown--Henneaux anomaly
to be expressed either in the Weyl or in the Lorentz Ward
identity, corresponding to two representatives of the same mixed Weyl--Lorentz
cohomology class. Of these two prescriptions considered in
\cite{Campoleoni:2022wmf}, only the latter admits a smooth
flat limit, in which the Lorentz anomaly becomes a
Carroll-boost anomaly sourced by the Weyl curvature:
\begin{equation}
    \delta_{(\xi,\sigma,\lambda)} S_{\mathrm{ren}}
    =
    \frac{1}{8\pi G}
    \int_{\mathscr I^+}
    \lambda\,\mathcal F\,\vol
    \, ,
    \label{eq:holographic_Carroll_anomaly}
\end{equation}
where $S_{\mathrm{ren}}$ is the renormalized on-shell
action and $\mathcal F$ the scalar
Weyl curvature.
This result was presented as a gravitational prediction
for a quantum anomaly in the putative dual $\mathfrak{bms}_3$-invariant field theories, noting explicitly that an
intrinsic classification of such anomalies was still
missing.\footnote{Note that the terminology \emph{Carroll--Weyl} has been used in the context of null strings \cite{Sheikh-Jabbari:2026vqh,Delfante:2026ads}, referring to volume-preserving transformations on the worldsheet. By contrast, rescalings of the radial coordinate realize Weyl transformations at null infinity which explore the conformal class of metric representatives and are thus volume-modulating.}

On the boundary side, we consider a general two-dimensional conformal Carrollian geometry, described by a coframe $e^M$, boost and Weyl connections $\omega$ and $A$, and gauge boundary diffeomorphisms $\xi^M$, local Carroll boosts $\lambda$, and Weyl rescalings $\sigma$. We construct the corresponding BRST operator $s$ and solve the Wess--Zumino consistency condition~\cite{Wess:1971yu} by computing the local BRST cohomology $H^1_2(s \mid d)$ through descent equations, in the spirit of the two-dimensional Weyl--Lorentz analysis of \cite{Baulieu:1989dg}. We find three independent cocycles and identify the cohomological equivalences among their representatives. 
In particular, this classification includes the mixed
Weyl--Carroll anomaly \eqref{eq:holographic_Carroll_anomaly},
for which we also derive an equivalent diffeomorphism
representative. We then relate the coefficients of these
anomaly classes to the $\mathfrak{bms}_3$ central charges
$c_L$ and $c_M$.
This result is independent of the microscopic details of a boundary two-dimensional conformal Carrollian field theory, and any such theory is expected to develop an anomaly belonging to one of these classes, upon quantization. This therefore provides a powerful new prediction for the quantum behavior of Carrollian CFTs. For a Carrollian CFT dual to Einstein gravity, the central
charges are then fixed holographically. Matching the anomaly
structure obtained from our intrinsic boundary classification
with \eqref{eq:holographic_Carroll_anomaly} determines the
coefficients of the three anomaly classes. Their relation
to the $\mathfrak{bms}_3$ central charges then directly
yields $c_M = 3/G$ and $c_L = 0$.

We also improve the bulk understanding of the anomaly structure by using holographic renormalization prescriptions in both covariant Newman--Unti and the Bondi--Weyl gauges and showing that the two anomaly channels are no longer related by a Bardeen--Zumino shift in the flat limit. The change of anomaly representative realized on the boundary is then linked to the change of gauge in the bulk. We complement this bulk analysis by a study of the most general gauge both from the bulk perspective through a Chern--Simons formulation, and from the boundary perspective by gauging two-dimensional conformal Carroll symmetry.

The paper is organized as follows. In Section~\ref{section_intrinsic} we classify all possible local anomalies in the internal and diffeomorphism background symmetries of a two-dimensional Carrollian field theory at $\mathscr I^+$, giving rise to three possible anomalies. We show that only two of them give rise to central extensions. We also give representatives belonging to each class, and prove that the local internal gauge and diffeomorphisms representatives are equivalent. In Section~\ref{section_bulk_analysis}, we carry out
holographic renormalization in both covariant Newman--Unti
and Bondi--Weyl gauges, and compare the resulting anomalies
with our intrinsic boundary classification. This comparison
fixes the anomaly coefficients and thereby determines the
central charges of the Carrollian field theory in terms
of the bulk gravitational parameters.
A short discussion is provided in Section~\ref{final_words}.  To keep our presentation self-contained, we complement the main text by several Appendices. In Appendix~\ref{app. C-geom-BMS-mom}, we derive the transformation laws of BMS data from gauging the two-dimensional conformal Carroll algebra and compare them with the Chern--Simons formulation of the bulk dynamics. In Appendices~\ref{appendix_riemann} and \ref{appendix_cocycles}, we provide some reminders of the Riemannian case for the background anomalies and the relation between cocycles and central charges. Finally, in Appendix~\ref{Appendix_exhaustive}, we prove that our classification is exhaustive.

\section{Boundary intrinsic BRST classification of anomalies} \label{section_intrinsic}

In this section we start by reviewing basics of conformal Carroll geometry in two dimensions, highlighting the relevant symmetry group for our analysis, namely the semi-direct product between boundary diffeomorphisms on the one hand and Weyl rescalings and Carroll boosts on the other hand. After presenting elements of the BRST formalism and the relevant cohomologies, we detail the intrinsic classification of anomalies before applying our results to a Bondi frame in order to prepare the matching with the bulk analysis of Section \ref{section_bulk_analysis}. 

\subsection{Basics of conformal Carroll geometry in two dimensions}

The holographic boundary of three-dimensional asymptotically locally flat space-times is a two-dimensional null manifold with conformal symmetry dubbed future null infinity $\mathscr I^+$. It can be described by means of a local (co)frame $e^M$ with $M=0,1$, dual to the local frame $e_M$. The first entry $e^0$ is sometimes called the clock form (and is dual to the Carrollian vector field $e_0$), while the second is a spatial einbein for the degenerate metric $g = e^1 \otimes e^1$. The (co)frame satisfies the non-holonomy relations
\begin{equation}
\label{non_holo}
    de^0 + \varphi e^0 \wedge e^1 = 0 \,,\quad de^1 - \theta e^0 \wedge e^1 = 0 \qquad \Longleftrightarrow \qquad [e_0,e_1] = \varphi e_0 - \theta e_1 \,,
\end{equation}
where the quantities $\varphi$ and $\theta$ are known as the acceleration and the expansion of the Carroll frame, respectively \cite{Campoleoni:2022wmf}.

The coframe is subject to the following transformations
\begin{equation}
\label{frametransfo}
    \delta e^0 = \mathcal L_\xi e^0 - \lambda e^1 - \sigma e^0 \,,\qquad \delta e^1 = \mathcal L_\xi e^1 - \sigma e^1 \,,
\end{equation}
where $\xi = \xi^M e_M$ is a linearized diffeomorphism, $\lambda$ parametrizes Carroll boosts\footnote{In (conformal) Carroll geometry, only the (conformal class of the) degenerate metric and Carrollian vector field are given. Carroll boosts encode the freedom of shifting the dual clock form by quantities orthogonal to the Carrollian vector field.} and $\sigma$ infinitesimal Weyl transformations.\footnote{We restrict our analysis to genuine Weyl transformations, also called volume-modulating Carroll--Weyl symmetry, as we are primarily interested in holographic anomalies arising from three-dimensional asymptotically flat Einstein gravity. The volume-preserving Carroll--Weyl symmetry, by contrast, cannot be independently realized in this setting and instead requires extending the bulk theory to conformal gravity. Nevertheless, it would be interesting to investigate this second symmetry from an intrinsic boundary BRST perspective, particularly since a corresponding classical anomaly has recently been identified from the bulk in \cite{Delfante:2026ads}.} The last two transformations are associated with the gauge connections $\omega$ and $A$ transforming as 
\begin{equation}
    \delta \omega = \mathcal L_\xi \omega + d\lambda \,,\qquad \delta A = \mathcal L_\xi A + d\sigma \,.
\end{equation}
Note that, in the terminology of \cite{Fiorucci:2025twa}, the boost and Weyl connections can be combined in a general affine connection $\omega^M{}_N$ taking values in $\mathfrak{gl}(2)$, but imposing Weyl--Carroll-metric-compatibility\footnote{By this we mean that $\nabla g + 2 A \otimes g = 0$ and $\nabla e_0 - A \otimes e_0 = 0$, where $\nabla$ is built upon the connection $\omega^M{}_N$.} sets $\omega^1{}_0 \equiv 0$ and $\omega^0{}_0 \equiv \omega^1{}_1$. We then identify $\omega \equiv \omega^0{}_1$ and $A \equiv \omega^0{}_0 \equiv \omega^1{}_1$.

We can impose the Cartan structure equations which amounts to setting both torsions to zero
\begin{equation}
\label{cl_torsionless}
    T^0 := de^0 + \omega \wedge e^1 + A \wedge e^0 = 0 \,,\qquad T^1 := de^1 + A \wedge e^1 = 0 \,.
\end{equation}
As explained in \cite{Fiorucci:2025twa,Fiorucci:2026nyg}, this fixes the temporal part of the Weyl connection in terms of the expansion \mbox{$A_0 = -\theta$}, and a linear combination of the spatial part of the Weyl connection and the temporal part of the boost connection in terms of the acceleration $\omega_0 -A_1  = \varphi$. 
The other linear combination and the spatial part of the boost connection are unspecified at this stage, but can be consistently set to zero using local special conformal transformations, see Appendix~\ref{app. C-geom-BMS-mom}. From there, we can build the Weyl and boost curvatures
\begin{equation}
\label{cl_curvatures}
    F := dA \,,\qquad R := d\omega \,,
\end{equation}
which are invariant under local Weyl and Carroll boosts transformations.

The above constitute the relevant symmetries at null infinity for holographic theories. 
We will therefore classify the anomalies in the symmetry group  
\begin{equation}
\label{background_sym}
    \mathcal{G} = \text{Diff}(\mathscr I^+) \ltimes (\text{Weyl} \times \mathbb R_{\text{Carroll}}) \,  ,
\end{equation}
from the intrinsic perspective of a field theory defined at $\mathscr I^+$ and coupled to the above background geometry. 
The precise form of the group $\mathcal{G}$, in particular its semi-direct product structure, will be made clearer in the following subsections, in particular below \eqref{eq: s on parameters}.

\subsection{Elements of BRST formalism}

Local anomalies can be classified by computing local BRST
cohomology at ghost number one \cite{Bonora:1982ve,Baulieu:1984iw,Barnich:2000zw}. We will adopt this
approach throughout the paper. We therefore begin by constructing
the BRST operator $s$ associated with the background symmetry
group $\mathcal G$ in \eqref{background_sym}, using the geometric BRST formalism \cite{Thierry-Mieg:1979fvq,Baulieu:1984pf,Baulieu:1983tg,Baulieu:1985md}.

\subsubsection*{Constructing the BRST operator $s$}

We first promote the symmetry parameters introduced in \eqref{frametransfo} to ghost fields of ghost number one.
Since the symmetry generators are bosonic, these ghosts are
Grassmann odd. We denote the internal Weyl and Carroll boost
ghosts by $\hat\sigma$ and $\hat\lambda$, respectively, and
introduce the combinations
\begin{equation}
    \xi^M = \xi^a e^M_a \, , \qquad \hat{\sigma} = \sigma - \iota_\xi A \,, \qquad  \hat{\lambda} = \lambda - \iota_\xi \omega \, .
\end{equation}
Thus, $\sigma$ and $\lambda$ are shifted ghosts that include
contractions of the connections with the diffeomorphism ghost~$\xi$,
whereas the hatted ghosts parametrize the independent internal
transformations.
Throughout, products and graded Leibniz rules are governed by
the total degree, equal to form degree plus ghost number.
In particular, the BRST differential $s$ raises the ghost number by one unit and anti-commutes with the
exterior derivative.

On diffeomorphism-covariant forms, the internal BRST
differential is obtained by subtracting the diffeomorphism
action:
\begin{equation}
\label{hat_s}
    \hat{s} = s - \mathcal{L}_\xi \, .
\end{equation}
Here, $\mathcal L_\xi$ is the Cartan Lie derivative along the
Grassmann-odd vector ghost,
\begin{equation}
    \mathcal{L}_\xi = \iota_\xi d - d \iota_\xi \, . 
\end{equation}
The differential $\hat s$ is associated with the internal
$\text{Weyl} \times \mathbb R_{\text{Carroll}}$ symmetry of \eqref{background_sym}  and acts nilpotently on
the corresponding internal complex.

As usual in the geometric BRST formalism, the internal
BRST transformations follow from horizontality conditions
on the generalized torsion and curvature two-forms.
We introduce the total differential
\begin{equation}
    \hat d = d + \hat s 
\end{equation}
and the generalized one-forms
\begin{equation}
     \hat{e}^M = e^M \,,\qquad  \hat A = A + \hat{\sigma} \,,\qquad \hat \omega = \omega + \hat{\lambda} \,.
\end{equation}
These extend the torsion two-forms \eqref{cl_torsionless}
and the curvature two-forms \eqref{cl_curvatures} to generalized
two-forms in the $\hat{d}$-bicomplex. We then impose the horizontality conditions
\begin{equation}
\label{internal_horizontality}
\begin{aligned}
    \hat T^0 &= \hat d e^0 + \hat \omega \w e^1 + \hat A \w e^0 \stackrel{!}{=} T^0 \,, &\qquad \hat T^1 &= \hat d e^1 + \hat A \w e^1 \stackrel{!}{=} T^1\,,
    \\
     \hat F &= \hat d \hat A \stackrel{!}{=} F  \,, &\qquad \hat R &= \hat d \hat \omega \stackrel{!}{=} R  \,,
    \end{aligned}
\end{equation}
while the torsion two-forms are further required to vanish, as in \eqref{cl_torsionless}.

The ghost-number-one components of \eqref{internal_horizontality} determine the internal BRST transformations of the coframe and connections:
\begin{equation}
\label{s_internal_fields}
\begin{aligned}
    \hat{s} e^0 &= - \hat{\lambda} e^1 - \hat{\sigma} e^0 \, , &\qquad \hat{s} e^1 &= - \hat{\sigma} e^1 \, ,
    \\
     \hat{s} A &= - d \hat{\sigma} \, , &\qquad \hat{s} \omega &= - d \hat{\lambda} \, .
    \end{aligned}
\end{equation}
The ghost-number-two components of the curvature conditions
give the transformations of the internal ghosts: 
\begin{equation}
\label{s_internal_ghosts}
    \hat{s} \hat{\sigma} = 0 \, , \qquad \hat{s} \hat{\lambda} = 0 \, .
\end{equation}
These transformations reflect the abelian nature of the
internal $\text{Weyl} \times \mathbb R_{\text{Carroll}}$ algebra.
The nilpotency of $\hat s$ follows from the Bianchi
identities associated with the horizontality conditions \eqref{internal_horizontality}
in the $\hat d$-bicomplex.
 
The action of the BRST operator $s$, associated with the full background symmetry group \eqref{background_sym}, on the covariant sources and internal ghosts is then readily obtained using \eqref{hat_s}. However, to complete the construction of $s$, we still need to determine the BRST transformations of the diffeomorphism ghosts $\xi^M$. These cannot be extracted from the torsion horizontality conditions in the $\hat d$-bicomplex, since $\hat e^M=e^M$ and the generalized torsion $\hat T^M$ has at most ghost number one. To obtain these missing transformations, we therefore turn to the bicomplex with total differential
\begin{equation}
\tilde{d}=d+s \, .  
\end{equation}
The hatted and tilded descriptions are related by the invertible dressing $\tilde\alpha=\exp(\iota_\xi)\hat\alpha$. Once the transformation of the diffeomorphism ghost is included, the corresponding covariant generalized forms satisfy
\begin{equation}
    \tilde d \tilde\alpha
    =\exp(\iota_\xi) \, \hat d \hat\alpha
    \, ,
\end{equation}
which can equivalently be written as $\tilde{d}  = \exp (\iota_\xi) \hat{d} \exp (-\iota_\xi)$ \cite{Baulieu:1985md}. This relation preserves the total degree, and one has $\tilde{d}^2 = 0 \iff \hat{d}^2=0$. Applying the same dressing to \eqref{internal_horizontality}, we obtain the equivalent horizontality conditions in the $\tilde d$-bicomplex:
\begin{equation}
\label{tilde_horizontaly}
\begin{aligned}
    \tilde{T}^0 &= \tilde d \tilde e^0 + \tilde \omega \w \tilde e^1 + \tilde A \w \tilde e^0 \stackrel{!}{=} \exp(\iota_\xi) T^0 = 0  \,, &\qquad \tilde T^1 &= \tilde d \tilde e^1 + \tilde A \w \tilde e^1 \stackrel{!}{=} \exp(\iota_\xi) T^1 = 0  \,,
    \\
    \tilde{F} &=  \tilde d \tilde A \stackrel{!}{=} \exp(\iota_\xi) F \, , &\qquad \tilde{R} &= \tilde{d} \tilde{\o}   \stackrel{!}{=} \exp(\iota_\xi) R \, . 
    \end{aligned}
\end{equation}
The generalized one-forms in the two descriptions are related by
\begin{equation}
\label{tilded_gen_forms}
\tilde{e}^M = e^M + \xi^M  \, , \qquad  \tilde{A} = A + \sigma \, , \qquad  \tilde{\omega} = \omega + \lambda \, .  
\end{equation}
The ghost-number-one components of \eqref{tilde_horizontaly} reproduce the full BRST transformations obtained by combining \eqref{hat_s} with \eqref{s_internal_fields}. When expressing these transformations in frame components, one must also use the non-holonomy relations \eqref{non_holo}.

The additional information supplied by the tilded description is contained in the ghost-number-two components of the torsion conditions, which determine the BRST transformations of the diffeomorphism ghosts: 
\begin{equation}
\label{s_Carroll_diff}
    s \xi^0 = - \lambda \xi^1 - \sigma \xi^0 = - \hat \lambda \xi^1 - \hat \sigma \xi^0 + (A_1 - \omega_0) \xi^0 \xi^1 \, , \qquad s \xi^1 = - \sigma \xi^1 = - \hat \sigma \xi^1 - A_0 \xi^0 \xi^1 \, . 
\end{equation}
Combining these equations with the coframe transformations \eqref{s_internal_fields}, and using $\xi^M=\xi^a e^M_a$, we obtain the familiar transformation of the coordinate components of the diffeomorphism ghost
\begin{equation}
\label{s_diff_ghosts}
    s \xi^a = \xi^b \partial_b \xi^a \, . 
\end{equation}
Furthermore, \eqref{hat_s} and \eqref{s_internal_ghosts} imply
\begin{equation}
\label{eq: s on parameters}
s\hat\sigma=\xi^a\partial_a\hat\sigma
    \, , \qquad
    s\hat\lambda=\xi^a\partial_a\hat\lambda
    \, .
\end{equation}
The semi-direct product structure of the background symmetry group $\mathcal G$ in \eqref{background_sym} is now manifest. The internal $\text{Weyl} \times \mathbb R_{\text{Carroll}}$ algebra is abelian, as expressed by \eqref{s_internal_ghosts}, while diffeomorphisms act on its local parameters.

This completes the construction of the nilpotent BRST differential $s$ associated with the full background symmetry group $\mathcal G$. Its action is well defined on both covariant and non-covariant local expressions. On diffeomorphism-covariant forms, its diffeomorphism contribution agrees with the Lie derivative, while on a non-covariant expression, this contribution is instead the variation induced by the transformations of its constituent fields. This distinction will be important when specifying the local algebras in which the anomaly cohomologies are computed.

\subsubsection*{Local $\mathcal G$-anomalies}

Having constructed the BRST differentials, we can now formulate the local anomaly problem at $\mathscr I^+$. We consider the following two cohomologies:
\begin{equation}
\label{BRST_cohomologies}
\begin{aligned}
H^1_2(s \mid d;\mathcal A)
&=
\frac{
\left\{
\Delta^1_2\in\mathcal A^{1,2}
\;\middle\vert\;
s\Delta^1_2=d\Delta^2_1
\text{ for some }\Delta^2_1\in\mathcal A^{2,1}
\right\}
}{
s\mathcal A^{0,2}+d\mathcal A^{1,1}
}
\, ,
\\[3mm]
H^1_2(\hat s \mid d;\mathcal A_{\mathrm{cov}})
&=
\frac{
\left\{
\Delta^1_2\in\mathcal A_{\mathrm{cov}}^{1,2}
\;\middle\vert\;
\hat s\Delta^1_2=d\Delta^2_1
\text{ for some }\Delta^2_1
\in\mathcal A_{\mathrm{cov}}^{2,1}
\right\}
}{
\hat s\mathcal A_{\mathrm{cov}}^{0,2}
+d\mathcal A_{\mathrm{cov}}^{1,1}
}
\, .
\end{aligned}
\end{equation}
Here, $\mathcal A^{g,p}$ denotes the subspace of ghost number $g$ and form degree $p$.

The algebra $\mathcal A$ consists of local forms in the $\tilde{d}$-bicomplex constructed from the sources $e^M$, $A$ and $\omega$, the ghosts $\xi^M$, $\hat\sigma$ and $\hat\lambda$, and finitely many derivatives. We work locally on a contractible patch of invertible coframes, allowing smooth dependence on the undifferentiated coframe components and polynomial dependence on the connection components, ghosts and positive-order derivatives. In particular, inverse coframes and non-diffeomorphism-covariant expressions are allowed wherever they are smooth on the chosen patch. This algebra is subject to the horizontality conditions \eqref{tilde_horizontaly} and their differential consequences.

The algebra $\mathcal A_{\mathrm{cov}}$ consists of the diffeomorphism-covariant local forms in the $\hat{d}$-bicomplex
constructed from the sources $\hat e^M=e^M$, $A$ and $\omega$,
the internal ghosts $\hat\sigma$ and $\hat\lambda$, and their
derivatives, without dependence on the diffeomorphism ghosts.
We impose the same restrictions on functional
dependence as in $\mathcal A$, together with the horizontality conditions \eqref{internal_horizontality}
and their differential consequences.

The distinction between these two algebras is essential.
In the hatted complex, we classify internal anomalies
within the space of diffeomorphism-covariant local
forms, on which the induced diffeomorphism action is
given by the Lie derivative. The same covariance
requirement applies to the counterterms and descent
redefinitions entering the equivalence relation.
By contrast, the full algebra $\mathcal A$ also admits
non-covariant expressions, and hence allows a larger
space of possible counterterms.

As is well known in the BRST formalism
\cite{Barnich:2000zw}, nontrivial local anomalies in
the background symmetries of a Carrollian field theory
defined at $\mathscr I^+$ are classified by
$H^1_2(s \mid d;\mathcal A)$. In a microscopic
realization of such a theory, these anomalies would
appear as quantum obstructions to the corresponding
Ward identities. 
Our goal is to classify the possible anomalies independently
of any particular microscopic realization. The strength of
the BRST approach lies precisely in this universality:
whatever the microscopic theory coupled to the background
geometry considered here, its possible local quantum
obstructions to the Ward identities must belong to the
anomaly classes identified by this geometric classification.
The microscopic details determine which of these classes
are realized and fix their coefficients, but do not alter
the classification itself.

To carry out this classification, we will proceed
in three steps:
\begin{enumerate}
    \item Compute the internal cohomology $H^1_2(\hat s \mid  d;\mathcal A_{\mathrm{cov}})$. 
    
    \item For each class in $H^1_2(\hat s\mid d;\mathcal A_{\mathrm{cov}})$, construct its image in $H^1_2(s\mid d;\mathcal A)$ and determine both internal and diffeomorphism anomaly representatives of that image.

    The passage from an internal cocycle to a full
    cocycle follows from 
    \begin{equation}
    \label{injectivity}
        \hat s \Delta^1_2 = d \Delta^2_1 \qquad \Longrightarrow \qquad s \Delta^1_2 = d ( \Delta^2_1 - \iota_\xi \Delta^1_2 ) \, . 
    \end{equation}
    Moreover, covariance of the allowed counterterms
    ensures that an internal coboundary also defines
    a full coboundary. These observations establish
    a well-defined map
    \begin{equation}
        f:
        H^1_2(\hat s\mid d;\mathcal A_{\mathrm{cov}})
        \longrightarrow
        H^1_2(s\mid d;\mathcal A)
        \, .
    \end{equation}
    \item Prove that $f$ is bijective, thereby
    establishing an isomorphism between the two
    cohomologies. This requires showing both that
    every full anomaly class admits an internal
    representative and that no nontrivial internal
    class becomes trivial through the additional
    counterterms available in $\mathcal A$. 
\end{enumerate}

In the second step, particularly when constructing
the diffeomorphism anomaly representatives, it will
be convenient to package the descent equations into
a single equation for a generalized three-form.
We therefore introduce the total cohomology
\begin{equation}
\label{tilde_3_coho}
    H_3(\tilde{d}; \mathcal{A}) = \frac{
\left\{
\tilde{\Delta}_3\in \tilde{\mathcal A}_3
\;\middle\vert\;
 \tilde{d} \tilde{\Delta}_3 = 0
\right\}
}{
\tilde{d} \tilde{\mathcal A}_2 
} \, , 
\end{equation}
where
$\tilde{\mathcal A}_n
=\bigoplus_{p+g=n}\mathcal A^{g,p}$
denotes the space of local total forms of total
degree $n=p+g$.
A total three-form
can be written as $\tilde{\Delta}_3=\Delta^1_2-\Delta^2_1+\Delta^3_0$, where the alternating sign was introduced in order to match the conventions of Equation \eqref{injectivity} above. 
The condition $\tilde d\tilde\Delta_3=0$ then gives
the descent equations
\begin{equation}
    s\Delta^1_2 = d\Delta^2_1
    \, , \qquad
    s\Delta^2_1 = d\Delta^3_0
    \, , \qquad
    s\Delta^3_0=0
    \, .
\end{equation}
In particular, its ghost-number-one component
determines a class in
$H^1_2(s\mid d;\mathcal A)$, while the total-form
description allows us to manipulate the anomaly
and its descendants simultaneously.

\subsection{Weyl and Carroll boost anomalies}
\label{section_internal_anomalies}

We begin by computing
$H^1_2(\hat s\mid d;\mathcal A_{\mathrm{cov}})$,
thereby determining the possible local anomalies in the
internal Weyl and Carroll boost symmetries.

In two spacetime dimensions, a natural way to construct
solutions of the BRST consistency condition
$\hat s\Delta^1_2=d\Delta^2_1$ is through the
Chern--Simons descent method. The starting point is the
most general
$(\text{Weyl}\times\mathbb R_{\mathrm{Carroll}})$-invariant
generalized four-form built from exterior products of the
Weyl and Carroll boost curvatures in the $\hat d$-bicomplex.
Since the internal algebra is abelian, every symmetric
bilinear form on it is invariant. In the ordered basis
consisting of the Carroll boost and Weyl generators,
we therefore write
\begin{equation}
    B=
    \begin{pmatrix}
        a_1&a_3/2\\
        a_3/2&a_2
    \end{pmatrix}
    \, ,
    \qquad
    \hat{\mathcal R}^M{}_N 
    =
    \begin{pmatrix}
        \hat F&\hat R\\
        0&\hat F
    \end{pmatrix}
    \, .
\end{equation}
The pairing is understood on the internal Lie algebra,
rather than as an ordinary trace of the curvature
matrices. It gives the invariant polynomial
\begin{equation}
\label{inv_polynomial}
\hat\Delta_4
=
\bigl\langle\hat{\mathcal R}\wedge\hat{\mathcal R}\bigr\rangle_B
=
a_1\hat R\wedge\hat R
+a_2\hat F\wedge\hat F
+a_3\hat F\wedge\hat R \, . 
\end{equation}
The coefficients $a_1$, $a_2$ and $a_3$ are the
\emph{anomaly coefficients}, whose values depend on the
microscopic realization of the theory. We do not specify
such a realization for the Carrollian field theory at
$\mathscr I^+$, but ultimately require it to admit a
gravitational dual in the bulk. We will therefore determine
these coefficients through holographic matching in
Section~\ref{section_holo_matching}, while their relation
to the BMS$_3$ central charges will be derived from the
intrinsic boundary analysis.

Each independent term in \eqref{inv_polynomial} supplies
a candidate anomaly representative through the chain
of identities
\begin{equation}
\label{CS_type_anomalies}
    0 = \Delta_4^0 \stackrel{!}{=} \hat\Delta_4 = \hat{d} ( \hat\Delta_3 ) \, , 
\end{equation}
where 
\begin{equation}
\label{hat_delta_3}
    \hat\Delta_3 = a_1 \, \hat \o \wedge \hat R
+a_2 \, \hat A \wedge\hat F
+a_3 \, \hat A\wedge\hat R \stackrel{!}{=} a_1 \, \hat \o \wedge  R
+a_2 \, \hat A \wedge  F
+a_3 \, \hat A\wedge  R  \, .
\end{equation}
The first equality in \eqref{CS_type_anomalies} follows
from the vanishing of an ordinary spacetime four-form
in two dimensions. The second expresses the horizontality
conditions \eqref{internal_horizontality}, under which
the generalized curvatures reduce to their
ghost-number-zero counterparts. Finally, the 
identity $\hat\Delta_4=\hat d\hat\Delta_3$ follows from
the abelian curvature definitions and the generalized
Bianchi identities
$\hat d\hat F=\hat d\hat R=0$. Consequently, $\hat\Delta_3$ is closed under $\hat d$ but not exact.
The ghost-number-two component of this closure condition thus
gives three candidate anomalies, weighted by the
coefficients $a_1$, $a_2$ and $a_3$. We now examine their
representatives and descendants.

\subsubsection*{Weyl--Carroll anomaly}

The ghost-number-two terms proportional to $a_3$
in \eqref{CS_type_anomalies} give
\begin{equation}
\label{mixed_anomaly}
   a_3 \,  \hat{s} (\hat{\sigma} R) = 0 \qquad \Longrightarrow \qquad \boxed{\Delta^1_{2 \, (a_3)} := \hat{\sigma} R } \in  H^1_2(\hat s \mid  d;\mathcal A_{\mathrm{cov}}) \, . 
\end{equation}
This is a candidate for a mixed Weyl--Carroll anomaly:
it describes a Weyl anomaly sourced by the Carroll
boost curvature two-form. 

The same anomaly channel
also admits a representative in which the roles of
the two internal symmetries are exchanged, namely
a Carroll boost anomaly sourced by the Weyl curvature. To establish this equivalence, we first observe that
the mixed invariant polynomial can equally be
transgressed as
$\hat F\wedge\hat R
=\hat d(\hat\omega\wedge\hat F)$.
The two choices of generalized Chern--Simons form
are related by
\begin{equation}
\label{BZ_ct}
    \hat{\omega} \w \hat{F} = \hat{A} \w \hat{R} - \hat{d} (\hat{\omega} \w \hat{A}) \, . 
\end{equation}
Taking the ghost-number-one component of this identity
gives
\begin{equation}
\label{equivalent_anomaly}
\begin{aligned}
    \hat\lambda F
    &=
    \Delta^1_{2\,(a_3)}
    -\hat s(\omega\wedge A)
    -d(\hat\lambda A+\omega\hat\sigma)
    \, ,
    \\
    A\,d\hat\lambda
    &=
    \Delta^1_{2\,(a_3)}
    -\hat s(\omega\wedge A)
    -d(\omega\hat\sigma)
    \, ,
\end{aligned}
\end{equation}
where the second relation also uses
$A\,d\hat\lambda=\hat\lambda F+d(\hat\lambda A)$.
The representative $\hat\lambda F$ makes the Carroll
boost anomaly sourced by the Weyl curvature explicit,
whereas $A\,d\hat\lambda$ is more convenient for studying
the associated central extension through BRST
descent.\footnote{These expressions represent the same
class in $H^1_2(\hat s\mid d;\mathcal A_{\mathrm{cov}})$
and therefore describe a single anomaly channel.}

As reviewed in Appendix~\ref{appendix_cocycles}, the
anomaly-induced extension of the symmetry algebra
described by $s$ is encoded in the corresponding
ghost-number-two descendant $\Delta^2_1$, obtained from the consistency condition~\eqref{injectivity}. More precisely, $\Delta^2_1$ is
a BRST $2$-cocycle modulo $d$, whose integral over a
spatial cut determines a candidate extension of the
symmetry algebra.
For the representative $A\,d\hat\lambda$ in
\eqref{equivalent_anomaly}, we find
\begin{equation}
\label{mixed_2_cocycle}
    \hat s (A d \hat{\lambda}) = - d(\hat{\sigma} d \hat{\lambda}) \qquad \Longrightarrow \qquad s (A d \hat{\lambda}) =  - d \Delta^2_{1 \, (a_3)} \quad \text{with} \quad \Delta^2_{1 \, (a_3)} =  \hat{\sigma} d \hat{\lambda} + \iota_\xi (A d \hat{\lambda}) \, . 
\end{equation}

The terms in $\Delta^2_{1\,(a_3)}$ that depend on the
classical sources $A$, $\omega$ or $e^M$ can contribute
to field-dependent extensions of the symmetry algebra.
Here, we restrict our attention to field-independent
central extensions.\footnote{The vanishing of an anomaly
density on a particular background does not imply the
absence of an anomaly-induced central extension of
the symmetry algebra.}
This restriction is motivated by the known centrally
extended BMS$_3$ algebra, and leads us to focus on the
contribution $\hat\sigma\,d\hat\lambda$, which depends
only on the ghosts and their derivatives.

Retaining only this contribution is an additional restriction
on the full descendant, so its consistency and
non-triviality must still be checked under the residual
BRST differential after background gauge fixing.
We will carry out this analysis in
Section~\ref{BMS_frame}, where it reproduces the mixed
BMS$_3$ central extension.

\subsubsection*{Pure Weyl anomaly}

The ghost-number-two terms proportional to $a_2$
in \eqref{CS_type_anomalies} give
\begin{equation}
\label{pure_Weyl_anomaly}
   a_2 \,  \hat{s} (\hat{\sigma} F) = 0 \qquad \Longrightarrow \qquad \boxed{\Delta^1_{2 \, (a_2)} := \hat{\sigma} F } \in  H^1_2(\hat s \mid  d;\mathcal A_{\mathrm{cov}}) \, . 
\end{equation}
This is a candidate pure Weyl anomaly, in which a Weyl
transformation is anomalous in the presence of the
Weyl curvature two-form.

As in the mixed channel, the descent is most easily
studied using a representative in which an exterior
derivative acts on the ghost. The relevant equivalence
is
\begin{equation}
\label{equiv_c_2}
    A d\hat\sigma
    =
    \Delta^1_{2\,(a_2)}
    +d(\hat\sigma A)
    \, .
\end{equation}
Its internal BRST variation satisfies
$\hat s(A d\hat\sigma)
=-d(\hat\sigma d\hat\sigma)$.  Restoring the
diffeomorphism contribution leads to
\begin{equation}
\label{pure_Weyl_2_cocycle}
    s (A d \hat{\sigma}) = - d \Delta^2_{1 \, (a_2)} \quad \text{with} \quad \Delta^2_{1 \, (a_2)} = \hat{\sigma} d \hat{\sigma} + \iota_\xi ( A d \hat{\sigma} ) \, . 
\end{equation}
The source-independent contribution
$\hat\sigma d\hat\sigma$ will be examined
under the residual BRST differential in
Section~\ref{BMS_frame}, alongside the mixed
descendant obtained above.

\subsubsection*{Pure Carroll anomaly}

The remaining candidate supplied by
\eqref{CS_type_anomalies} comes from the term
proportional to $a_1$, which yields
\begin{equation}
\label{pure_Carroll_anomaly}
   a_1 \,  \hat{s} (\hat{\lambda} R) = 0 \qquad \Longrightarrow \qquad \boxed{\Delta^1_{2 \, (a_1)} := \hat{\lambda} R } \in  H^1_2(\hat s \mid  d;\mathcal A_{\mathrm{cov}}) \, . 
\end{equation}
This is a candidate pure Carroll anomaly, since
it involves only the Carroll boost ghost and
the Carroll boost curvature two-form.

To investigate its possible contribution to a
field-independent central extension, we again use
a cohomologically equivalent representative with
a differentiated ghost. In this case,
\begin{equation}
\label{equiv_c_1}
    \o d \hat{\lambda} = \Delta^1_{2 \, (a_1)}  + d(\hat{\lambda} \o) \quad \text{with} \quad s (\o d \hat{\lambda}) = - d (\hat{\lambda} d \hat{\lambda} + \iota_\xi ( \o d \hat{\lambda})) \, .
\end{equation}
As in the other channels, the source-independent part
$\hat\lambda d\hat\lambda$ must be
tested under the residual BRST differential before
it can be interpreted as a  cocycle of
BMS$_3$. The existence of the background anomaly
alone does not establish that it supplies an
independent BMS$_3$ central extension.

Combining \eqref{mixed_anomaly},
\eqref{pure_Weyl_anomaly} and
\eqref{pure_Carroll_anomaly}, we have obtained three
candidate anomaly channels. These exhaust the
cohomology in the covariant small algebra, as we
now explain. More precisely, we find
\begin{equation}
\label{span_small}
H^1_2(\hat s\mid d;\mathcal A_{\mathrm{cov, small}})
=
\operatorname{span}\left\{
[\hat\lambda F],\
[\hat\sigma F],\
[\hat\lambda R]
\right\} \, , 
\end{equation}
where $\mathcal A_{\mathrm{cov, small}}=\mathbb R[
A,\omega,\hat\sigma,\hat\lambda,
F,R,d\hat\sigma,d\hat\lambda
]_{\wedge}$ is the \emph{covariant small algebra}. 
This is a subalgebra of $\mathcal A_{\mathrm{cov}}$ generated
solely by the connection and ghost forms and their exterior
derivatives, with constant coefficients. 

Unlike the full covariant algebra, it does not include
explicit coframes, inverse-coframe contractions, or
additional local scalar coefficients constructed
from the sources and their derivatives. These
restrictions make the small-algebra calculation
finite at the bidegree relevant to anomalies.
At ghost number one and form degree two, its
component takes the form
\begin{equation}
\begin{aligned}
\mathcal A_{\mathrm{cov,small}}^{1,2}
=\operatorname{span}_{\mathbb R}\bigl\{
\hat\sigma A\wedge\omega,\, 
 \hat\lambda A\wedge\omega, \,
 \hat\lambda R, \,
 \hat\lambda F, \,
 \hat\sigma R, \,
 \hat\sigma F , \, 
A d\hat\sigma, \, 
 \omega d\hat\sigma, \, 
 A d\hat\lambda, \, 
 \omega d\hat\lambda
\bigr\}.
\end{aligned}
\end{equation}
One can check that the first two generators do not satisfy the BRST consistency condition. The remaining eight generators do satisfy the consistency condition, but using the relations \eqref{BZ_ct}, \eqref{equivalent_anomaly}, \eqref{equiv_c_2} and \eqref{equiv_c_1}, the quotient by the trivial solutions leaves only three independent cohomology classes, leading exactly to \eqref{span_small}.

It remains to establish that enlarging the small
algebra to the full covariant algebra introduces
neither additional anomaly classes nor additional
relations among the three classes already found.
We prove both statements in
Appendix~\ref{Appendix_exhaustive}, thereby
establishing the main result of this subsection:
\begin{equation}
\label{full_covariant_span}
\boxed{
H^1_2(\hat s\mid d;\mathcal A_{\mathrm{cov}})
=
\operatorname{span}\left\{
[\hat\lambda F],\
[\hat\sigma F],\
[\hat\lambda R]
\right\} \, .
}
\end{equation}

\subsection{Diffeomorphism anomalies}
\label{section_diff_anomalies}

We now turn to the second step of our anomaly classification.
We first identify the classes in
$H^1_2(s\mid d;\mathcal A)$ induced by the internal anomalies
found in the previous subsection, and then construct their
diffeomorphism representatives. The aim is to determine
whether the internal and diffeomorphism sectors describe
distinct anomaly channels or different representatives
of the same classes.

The BRST cocycles obtained from the invariant polynomial
\eqref{inv_polynomial} in the $\hat d$-bicomplex were given
in \eqref{hat_delta_3}. We write them as 
\begin{equation}
\label{hat_internal_cocycles}
    \hat\Delta_3 = a_1 \, \hat \o \wedge \hat R
+a_2 \, \hat A \wedge\hat F
+a_3 \, \hat A\wedge\hat R := a_1 \, \hat\Delta_3^{(a_1)}
+a_2 \, \hat\Delta_3^{(a_2)}
+a_3 \, \hat\Delta_3^{(a_3)}  \quad \text{with} \quad \hat{d} \hat{\Delta}_3^{(a_k)} = 0 \, . 
\end{equation}
Their dressed counterparts are closed total three-forms
in the full BRST complex, since for each $k=1,2,3$,
\begin{equation}
\label{cocycle_dressing}
    \tilde{\Delta}_3^{(a_k)} = \exp(\iota_\xi) \, \hat{\Delta}_3^{(a_k)} \quad \text{with} \quad \tilde{d} \tilde{\Delta}_3^{(a_k)} = \exp(\iota_\xi) \, \hat{d} \hat{\Delta}_3^{(a_k)} =  0 \, .
\end{equation}
Explicitly, these forms are
\begin{equation}
\label{tilde_internal_anomalies}
    \tilde{\Delta}_3^{(a_1)} = \tilde{\o} \w \tilde{R} \, , \qquad \tilde{\Delta}_3^{(a_2)} = \tilde{A} \w \tilde{F} \, , \qquad \tilde{\Delta}_3^{(a_3)} = \tilde{A} \w \tilde{R} \sim \tilde{\o} \w \tilde{F} \, . 
\end{equation}
As explained below \eqref{tilde_3_coho}, their
ghost-number-one components determine representatives
in $H^1_2(s\mid d;\mathcal A)$. The independence of the
resulting classes in the full algebra will follow from
the cohomological comparison established in
Appendix~\ref{Appendix_exhaustive}.

We can now investigate whether, as in the two-dimensional
Riemannian case discussed in
Appendix~\ref{appendix_riemann}, the internal cocycles
\eqref{tilde_internal_anomalies} admit cohomologically
equivalent diffeomorphism representatives.
The Carrollian geometry makes this question more
asymmetric than in the Riemannian case. Locally, it
admits a fibre-bundle description
with a natural split between a unique vertical and an ambiguous horizontal sub-bundle.
We refer to these directions as temporal
and spatial, respectively. Their different geometric
roles are reflected in the distinct torsion horizontality
conditions \eqref{tilde_horizontaly}, suggesting that
the corresponding diffeomorphism sectors should first
be examined separately. We begin with the spatial
sector, described by the frame component~$\xi^1$ of
the diffeomorphism ghost.

\subsubsection*{Pure spatial diffeomorphism anomaly}

The spatial analysis closely parallels the construction
of the holomorphic and anti-holomorphic diffeomorphism
cocycles in Appendix~\ref{appendix_riemann}. The reason
is already visible in the spatial torsion horizontality
condition extracted from \eqref{tilde_horizontaly},
which reads
\begin{equation}
\label{spatial_horizontal_torsion}
    \tilde T^1 = \tilde d \tilde e^1 + \tilde A \w \tilde e^1 \stackrel{!}{=} 0 \, . 
\end{equation}

To make this structure explicit, we introduce local
coordinates $u$ and $\phi$ and parametrize the coframe
$e^M=e^M_a dx^a$ in a Beltrami form, 
\begin{equation}
\label{Carroll_beltrami}
    e^0 =  N (du + \kappa d\phi) := N E^0 \, , \qquad e^1 = \rho (d\phi + \mu du) := \rho E^1  \, . 
\end{equation}
We work on a patch where
$1-\kappa\mu\neq0$, taking $N$ and $\rho$
positive for definiteness.
The fields $N$ and $\rho$ carry the conformal scales
of the coframe components. As we will see, $\mu$ plays
a role analogous to a Beltrami differential (see Appendix \ref{appendix_riemann}), since it
is invariant under both Weyl transformations and
local Carroll boosts. The temporal field $\kappa$
does not share this property, reflecting the
asymmetric action of Carroll boosts on the coframe.
We will return to its transformation below.

The natural variable for the spatial analysis is
therefore the normalized coframe $E^1$, together
with its generalized extension
\begin{equation}
    \tilde{E}^1 = E^1 + \iota_\xi E^1 := E^1 + c^1 \, ,
\end{equation}
where $\xi^1=\rho c^1$. 
Here, the spatial designation refers to the frame
component of the ghost; in coordinate components,
$c^1=\xi^\phi+\mu\xi^u$.

Guided by the Riemannian calculation, we seek an
equation involving only $\tilde E^1$ and its spatial
derivative. More precisely, we will determine that
the generalized coframe satisfies the factorized
relation
\begin{equation}
\label{spatial_diff_factorization}
    \tilde{d} \tilde{E}^1 = \tilde E^1\partial_\phi\tilde E^1
    \, .
\end{equation}
We establish this relation by examining the torsion
condition at each ghost number.

At ghost number zero, the parametrization
\eqref{Carroll_beltrami} gives the expansion $\theta$ in
\eqref{non_holo} as
\begin{equation}
    \theta = - \frac{1}{N(1 - \kappa \mu) } \Big( \pa_\phi \mu + \mu \pa_\phi \ln{\rho} - \pa_u \ln{\rho} \Big) \, , 
\end{equation}
from which we deduce 
\begin{equation}
\label{GN0_spatial}
    d E^1 = E^1 \pa_\phi E^1 \, . 
\end{equation}

At ghost number one, we need the transformation of
$E^1$. Combining \eqref{hat_s} with
\eqref{s_internal_fields}, or equivalently expanding
\eqref{spatial_horizontal_torsion} at this ghost
number, gives
\begin{equation}
\label{s_rho_mu}
    s \rho = \pa_\phi \xi^1 + \xi^1 A_\phi - \rho \sigma \, , \qquad \rho s \mu = (\pa_u - \mu \pa_\phi) \xi^1 + \xi^1 (A_u - \mu A_\phi) \, . 
\end{equation}
The connection dependence in the second equation
can be eliminated using the ordinary torsion-free
condition, namely the ghost-number-zero component
of \eqref{spatial_horizontal_torsion}. It fixes
the relevant combination of Weyl connection
components through
\begin{equation}
\label{Weyl_connection_torsion_free}
    A_u - \mu A_\phi = - N(1-\kappa \mu) \theta = \pa_\phi \mu - \frac{1}{\rho}\big(  \pa_u \rho - \mu  \pa_\phi \rho  \big) \, .  
\end{equation}
Substituting this relation into \eqref{s_rho_mu}
and using $\xi^1=\rho c^1$ yields 
\begin{equation}
\label{GN1_spatial}
    s \mu = \pa_u c^1 + c^1 \pa_\phi \mu - \mu \pa_\phi c^1 \qquad \Longleftrightarrow \qquad s E^1 + d c^1 = E^1 \pa_\phi c^1 + c^1 \pa_\phi E^1 \, . 
\end{equation}
As anticipated, no independent Weyl or Carroll
boost ghost appears in this transformation. The differential~$\mu$ transforms only through the normalized
spatial diffeomorphism ghost $c^1$.

Finally, the ghost-number-two component follows
from \eqref{s_Carroll_diff}. Combining the
transformation of $\xi^1$ with~\eqref{s_rho_mu}
gives
\begin{equation}
    s c^1 = c^1 \pa_\phi c^1 \, .  
    \label{GN2_spatial}
\end{equation}
Equations \eqref{GN0_spatial},
\eqref{GN1_spatial} and \eqref{GN2_spatial}
therefore combine into Equation \eqref{spatial_diff_factorization}, establishing the factorization of the spatial
Carroll diffeomorphism sector. This equation immediately supplies a closed total degree
three-form through the same mechanism as in the
holomorphic and anti-holomorphic sectors of Riemannian geometry, reviewed in
Appendix~\ref{appendix_riemann}.
The resulting spatial diffeomorphism cocycle is 
\begin{equation}
\label{spatial_diff_anomaly}
\boxed{\tilde{\Delta}_3^{(\phi)} = \tilde{E}^1 \pa_\phi \tilde{E}^1 \pa_\phi^2 \tilde{E}^1} = - \pa_\phi \tilde{E}^1 \tilde{d} (\pa_\phi \tilde{E}^1) \quad \text{such\ that} \quad \tilde{d} \tilde{\Delta}_3^{(\phi)} = 0 \, . 
\end{equation}
Its ghost-number-one component is a candidate
pure spatial diffeomorphism anomaly, involving
only $c^1$ and the spatial coframe
$E^1$. Its ghost-number-two component gives
the corresponding descendant in the local
cohomology $H^2_1(s\mid d;\mathcal A)$,
from which a candidate extension of the symmetry
algebra can be studied.

We now show that this spatial cocycle does not
introduce a new anomaly channel since it is
cohomologically equivalent to the pure Weyl cocycle
$\tilde\Delta_3^{(a_2)}$ in
\eqref{tilde_internal_anomalies}.
To establish this relation, we seek a generalized
two-form $\tilde\eta_2\in\tilde{\mathcal A}_2$
satisfying 
\begin{equation}
\label{Carroll_coho_eq}
    \tilde{\Delta}_3^{(a_2)} = - \tilde{\Delta}_3^{(\phi)} + \tilde{d} \tilde{\eta}_2 \, . 
\end{equation}
The required transgression follows from an
explicit expression for the generalized Weyl
connection. Using~\eqref{s_rho_mu} and
\eqref{Weyl_connection_torsion_free}, we obtain
\begin{equation}
\label{explicit_tilde_A}
    \tilde{A} = \pa_\phi \tilde{E}^1 - \tilde{d} \ln{\rho} + \tilde{E}^1 ( A_\phi + \pa_\phi \ln{\rho} )  \, . 
\end{equation}
Substituting this expression and applying
\eqref{spatial_diff_factorization} gives 
\begin{equation}
\label{coho_eq_weyl_spatial}
    \tilde{A} \w \tilde{F}  = \pa_\phi \tilde{E}^1 \tilde{d} (\pa_\phi \tilde{E}^1) - \tilde{d} \left(  \tilde{A} \tilde{d} \ln{\rho} - \tilde{E}^1 \pa_\phi \tilde{E}^1 (A_\phi + \pa_\phi \ln{\rho} )\right) \, , 
\end{equation}
which proves the equivalence \eqref{Carroll_coho_eq}.

This equivalence also illustrates why the
distinction between the local algebras matters.
Although the pure Weyl cocycle
$\tilde A\wedge\tilde F$ is diffeomorphism covariant,
the representative
$\partial_\phi\tilde E^1
\tilde d(\partial_\phi\tilde E^1)$ is not.
Its weights under constant coordinate rescalings
and constant Weyl transformations vanish, but
this does not establish covariance under
general coordinate transformations.
In \eqref{coho_eq_weyl_spatial}, its
non-covariant transformation is compensated
by that of the $\tilde d$-exact
term.
The ghost-number-zero component of the
transgression form is therefore a
non-covariant local counterterm.
It implements the equivalence in the full
local algebra $\mathcal A$, but is not an
admissible counterterm in
$\mathcal A_{\mathrm{cov}}$.
The relation thus makes explicit the role
of the different counterterm spaces in
$H^1_2(s\mid d;\mathcal A)$ and
$H^1_2(\hat s\mid d;\mathcal A_{\mathrm{cov}})$,
as defined in \eqref{BRST_cohomologies}.

\subsubsection*{Mixed spatial-temporal diffeomorphism anomalies}

We now examine the temporal frame component~$\xi^0$ of the diffeomorphism ghost and the
anomalies associated with this sector.
As in the spatial calculation, we first
determine the BRST transformations of the
fields entering the Beltrami parametrization
\eqref{Carroll_beltrami}.
The relevant information is contained in
the temporal torsion horizontality condition
from \eqref{tilde_horizontaly}, which reads 
\begin{equation}
\label{temporal_tilde_torsion}
    \tilde{T}^0 = \tilde d \tilde e^0 + \tilde \omega \w \tilde e^1 + \tilde A \w \tilde e^0 \stackrel{!}{=} 0  \, . 
\end{equation}
We introduce the normalized generalized
temporal coframe
\begin{equation}
    \tilde{E}^0 = E^0 + \iota_\xi E^0 := E^0 + c^0   \, , 
\end{equation}
where $\xi^0=N c^0$ (in coordinate components, one has
$c^0=\xi^u+\kappa \xi^\phi$), and investigate whether
its $\tilde d$-variation admits a closed
expression in terms of the generalized
coframe and its derivatives. 

At ghost number zero, the acceleration
in \eqref{non_holo} is
\begin{equation}
    \vp = - \frac{1}{\rho(1-\kappa \mu)} \big( \pa_u \kappa + \kappa \pa_u \ln{N} - \pa_\phi \ln{N} \big) \, , 
\end{equation}
so that 
\begin{equation}
\label{dE0}
    d E^0 = E^0 \pa_u E^0 \, . 
\end{equation}
Thus, at this ghost number, the temporal
coframe obeys a relation analogous to
\eqref{GN0_spatial}.

At ghost number one, expanding
\eqref{temporal_tilde_torsion} determines
the transformations of $N$ and $\kappa$ as
\begin{equation} \label{sN_skappa}
\begin{split}
    s N &= \pa_u \xi^0 - \rho \mu \lambda - N \sigma + (\omega_u \xi^1 + A_u \xi^0) \, , \\
    N s \kappa &= (\pa_\phi - \kappa \pa_u) \xi^0 - \rho(1-\kappa \mu) \lambda + (A_\phi-\kappa A_u) \xi^0 + (\o_\phi - \kappa \o_u) \xi^1 \, .
\end{split}
\end{equation}
The ordinary temporal torsion constraint
also gives
\begin{equation}
\label{boost_connexion_torsion_free}
    N (A_\phi-\kappa A_u) = \rho (\o_u - \mu \o_\phi) - \pa_\phi N + \kappa \pa_u N + N \pa_u \kappa \, ,  
\end{equation}
so that we find
\begin{equation}
\label{s_kappa}
    s \kappa = \pa_\phi c^0 + c^0 \pa_u \kappa - \kappa \pa_u c^0 + \frac{\rho}{N} \left( (\o_u - \mu \o_\phi) c^0 + (\o_\phi - \kappa \o_u) c^1 - (1-\kappa \mu) \lambda \right) \, . 
\end{equation}
Unlike the spatial field $\mu$, the temporal
field $\kappa$ therefore transforms under
Carroll boosts, and its BRST variation also involves the spatial ghost $c^1$. The boost freedom allows one to set
$\kappa=0$ locally, provided the condition
is preserved by imposing
$s\kappa|_{\kappa=0}=0$. This fixes the
corresponding compensating boost ghost.
We do not impose this gauge fixing at
this stage.

Finally, combining \eqref{s_Carroll_diff}
with \eqref{sN_skappa} gives the
ghost-number-two transformation
\begin{equation}
\label{s_xi_temporal}
    s c^0 = c^0 \pa_u c^0 + \frac{\rho}{N} \left( \o_u c^0 c^1 - \lambda (c^1 - \mu c^0) \right) \, . 
\end{equation}
Equations \eqref{dE0},
\eqref{s_kappa} and
\eqref{s_xi_temporal} can consequently
be combined into
\begin{equation}
\label{non_temporal_factorization}
   \tilde{d} \tilde{E}^0 = \tilde{E}^0 \pa_u \tilde{E}^0 + \frac{\rho}{N} \left( \o_u \tilde{E}^0 \w \tilde{E}^1 - \tilde{\o} \w ( \tilde{E}^1 - \mu  \tilde{E}^0 ) \right)  \, . 
\end{equation}
The difference with the spatial equation
\eqref{spatial_diff_factorization}
is now explicit. The additional terms
couple the temporal coframe to the spatial
coframe and the boost connection, preventing
a factorization of the same
form as in the spatial sector.

The simple construction of the spatial
diffeomorphism cocycle therefore does not carry
over directly to the temporal coframe.
We instead reverse the strategy by first
expressing the generalized boost connection
through generalized coframes, their
derivatives and ordinary connection
components, and then using this expression
to construct diffeomorphism representatives
for the remaining two internal anomaly
channels in~\eqref{tilde_internal_anomalies}. Dividing \eqref{temporal_tilde_torsion}
by $N$ gives
\begin{equation}
\label{N_fac_temp_hor}
    \tilde{d} \tilde{E}^0 + (\tilde{d} \ln{N} + \tilde{A}) \w  \tilde{E}^0 + \frac{\rho}{N} \, \tilde{\o} \w \tilde{E}^1  = 0 \, . 
\end{equation}
We then contract this equation with
$\iota_{\partial_\phi}$, using
$\iota_{\partial_\phi}\tilde E^1=1$,
$\iota_{\partial_\phi}\tilde E^0=\kappa$
and
$\iota_{\partial_\phi}\tilde d\tilde E^0
=\partial_\phi\tilde E^0-\tilde d\kappa$.
Substituting the Weyl connection
\eqref{explicit_tilde_A} and rearranging
the result yields
\begin{equation}
\label{tilde_o}
    \tilde\omega = 
     \partial_\phi \tilde{\mathcal{E}}^0
     +(A_\phi+\partial_\phi\ln\rho) \tilde{\mathcal{E}}^0 -\tilde d\Big(\frac{N\kappa}{\rho} \Big) +\Big( \omega_\phi+\partial_\phi\Big(\frac{N\kappa}{\rho}\Big) \Big) \tilde E^1 \, , 
\end{equation}
where we have introduced the modified
temporal generalized coframe
\begin{equation}
\label{beltrami_gen_coframe}
\tilde{\mathcal{E}}^0:=\frac N\rho
        \bigl(\tilde E^0-\kappa\tilde E^1\bigr) \, . 
\end{equation} 
This generalized one-form has vanishing Weyl weight.
The factor $N/\rho$ also ensures that
its weights under constant coordinate
rescalings agree with those of
$\tilde E^1$. The combination
\eqref{beltrami_gen_coframe} provides a
particularly useful way to reorganize
the coupled temporal equation.
Using the spatial torsion condition \eqref{spatial_horizontal_torsion},
together with the connection expressions
\eqref{explicit_tilde_A} and
\eqref{tilde_o}, we can rewrite~\eqref{non_temporal_factorization} as
\begin{equation}
\label{temporal_bel_hor}
    \tilde{d} \tilde{\mathcal{E}}^0 = \tilde{E}^1 \pa_\phi \tilde{\mathcal{E}}^0 + \tilde{\mathcal{E}}^0 \pa_\phi \tilde{E}^1 \, . 
\end{equation}
Together with
\eqref{spatial_diff_factorization},
this gives a closed pair of equations
for $\tilde E^1$ and
$\tilde{\mathcal E}^0$.

We now have the ingredients needed to
construct diffeomorphism representatives
for the mixed Weyl--Carroll cocycle $\tilde{\Delta}_3^{(a_3)}$ and pure
Carroll cocycle $\tilde{\Delta}_3^{(a_1)}$ in \eqref{tilde_internal_anomalies}.
The crucial property of
\eqref{tilde_o} is analogous to that
of \eqref{explicit_tilde_A}: the dependence on the internal ghosts is entirely contained in a $\tilde{d}$-exact contribution, while the
remaining generalized one-form contains
only diffeomorphism
ghosts.\footnote{Using \eqref{s_rho_mu}
and \eqref{sN_skappa}, one finds
\begin{equation}
\label{pure_gauge_Carroll}
    \left.
    s\left(\frac{N\kappa}{\rho}\right)
    \right|_{\xi^M=0}
    =-\lambda.
\end{equation}
Thus, the ghost-number-one component
of $\tilde d(N\kappa/\rho)$ contains
the internal boost ghost.}
Using
\eqref{spatial_diff_factorization},
\eqref{explicit_tilde_A},
\eqref{tilde_o} and
\eqref{temporal_bel_hor}, we obtain
the explicit transgressions
\begin{equation} 
\label{mixed_spatial_temp_anomaly_1}\tilde{\Delta}_3^{(a_3)}\sim\tilde{\omega}\tilde{d}\tilde{A} = \boxed{
-\tilde E^1\,
\partial_\phi \tilde{\mathcal{E}}^0 \, 
\partial_\phi^2\tilde E^1 }
+\tilde d \, \bigg[
(A_\phi+\partial_\phi\ln\rho)\tilde E^1
\partial_\phi \tilde{\mathcal{E}}^0
+\frac{N}{2\rho}(A_\phi+\partial_\phi\ln\rho)^2
\, \tilde E^1 \wedge \tilde E^0
-\frac{N\kappa}{\rho} \, \tilde d\tilde A
\bigg] \, , 
\end{equation}
and 
\begin{equation}
\label{mixed_spatial_temp_anomaly_2}\tilde{\Delta}_3^{(a_1)}= \tilde{\omega}\tilde{d}\tilde{\omega} = \boxed{ - R_{01} \,
\tilde E^0\, \partial_\phi \tilde{\mathcal{E}}^0 \, \tilde E^1 } - \tilde{d} \bigg[ \frac{N \kappa}{\rho} \, \tilde{d} \tilde{\o} \bigg] 
 \, .
\end{equation}
Here, $R_{01} =  \big( 
\frac{\partial_u\omega_\phi-\partial_\phi\omega_u}
{1-\kappa\mu} \big)$ denotes the curvature
coefficient in the normalized
$E^M$ basis. 
Equivalently, the boxed representative
in \eqref{mixed_spatial_temp_anomaly_2}
is thus 
$\partial_\phi\tilde{\mathcal E}^0\,
\tilde R$. The closure of the boxed expressions
can be checked directly.
For the mixed channel, it follows
from~\eqref{spatial_diff_factorization}
and \eqref{temporal_bel_hor}, while
for the pure Carroll channel,
one additionally uses curvature
horizontality and the Bianchi identity
$\tilde d\tilde R=0$.
Neither expression contains an
independent internal ghost.
Together with~\eqref{Carroll_coho_eq}, these
transgressions therefore show that
all three internal $\text{Weyl} \times \mathbb R_{\text{Carroll}}$
anomaly channels admit
diffeomorphism representatives.

Several features distinguish these
representatives.
Unlike the pure spatial 
cocycle \eqref{spatial_diff_anomaly},
the expressions in
\eqref{mixed_spatial_temp_anomaly_1}
and \eqref{mixed_spatial_temp_anomaly_2}
involve both temporal and spatial
generalized coframes, consistent
with the coupling displayed in
\eqref{temporal_bel_hor}.
There is nevertheless an important
difference between the two.
The mixed Weyl--Carroll channel
admits a diffeomorphism representative
constructed entirely from the
coframe and its derivatives.
The pure Carroll channel also
admits a representative containing
only diffeomorphism ghosts, but
it retains the independent Carroll
boost curvature as a source.
Thus, transferring the anomaly
to the diffeomorphism sector does
not, in this channel, eliminate
the independent connection data.
This distinction will also be
reflected in its role in the
BMS$_3$ central-extension analysis
of section~\ref{BMS_frame}.

For completeness, the ghost-number-one components of \eqref{spatial_diff_anomaly}, \eqref{mixed_spatial_temp_anomaly_1} and \eqref{mixed_spatial_temp_anomaly_2} give
explicit diffeomorphism anomaly representatives in
the form
\begin{equation}
\label{all_diff_anomalies}
\begin{aligned}
    \Delta^{1, \, \mathrm{diff}}_{2\,(a_2)}
    ={}& 2
    \Big(
\partial_\phi\mu\,\partial_\phi^2 c^1
    \Big) \, du\wedge d\phi
    \, ,
    \\
    \Delta^{1,\mathrm{diff}}_{2\,(a_3)}
    ={}&
      \Big(
        (\xi^\phi+\mu\xi^u)
        \partial_\phi^3\mathcal E^0_u
        +\mathcal E^0_u\,\xi^u\partial_\phi^3\mu
    \Big) \, du\wedge d\phi
    \, ,
    \\
    \Delta^{1,\mathrm{diff}}_{2\,(a_1)}
    ={}& \Big( \mathcal{E}^0_u
    \bigl(
        \partial_u\omega_\phi
        -\partial_\phi\omega_u
    \bigr) \, 
    \partial_\phi \xi^u \Big) \, du\wedge d\phi
    \, .
\end{aligned}
\end{equation}
Here, we have used the expressions of $c^0$ and $c^1$ in terms of $\xi^u$ and $\xi^\phi$, and $\mathcal{E}^0_u = \frac{N(1-\kappa\mu)}{\rho}$.  
These formulas make explicit that all three
representatives contain only diffeomorphism ghosts,
while the pure Carroll channel retains the ordinary
boost curvature.

This completes the second step of
our classification: for each
internal anomaly class in
$H^1_2(\hat s\mid d;
\mathcal A_{\mathrm{cov}})$,
we have constructed representatives
in $H^1_2(s\mid d;\mathcal A)$,
both in internal and diffeomorphism
form. We have thereby made explicit
the map
\begin{equation}
        f : H^1_2(\hat s \mid  d;\mathcal A_{\mathrm{cov}}) \rightarrow H^1_2(s \mid d;\mathcal A) \, . 
    \end{equation}
The proof that this map is both
injective and surjective is given
in Appendix~\ref{Appendix_exhaustive},
completing the third and final step
of the classification.
Combining that result with the
representatives constructed above,
we conclude that
\begin{equation}
\label{final_coho}
\boxed{
    H^1_2(s\mid d;\mathcal A)
    =
    \operatorname{span}_{\mathbb R}
    \left\{
        \bigl[(\tilde\omega\tilde F)^1_2\bigr],
        \bigl[(\tilde A\tilde F)^1_2\bigr],
        \bigl[(\tilde\omega\tilde R)^1_2\bigr]
    \right\}
    \, .
}
\end{equation}
Here, the superscript $1$ and subscript
$2$ select the ghost-number-one,
form-degree-two component, while
the outer brackets denote its
cohomology class.
Diffeomorphism representatives of
these three classes are supplied
by \eqref{all_diff_anomalies}.

\subsection{Reduction to a Bondi frame and BMS$_3$ central extensions}
\label{BMS_frame}

Our ultimate goal is to study Carrollian field theories
at null infinity that could provide holographic duals
to gravity in an asymptotically flat bulk. For such a duality to hold, the
global symmetries of the boundary theory must match the
asymptotic symmetries of its proposed bulk dual. In this paper, we will focus on Einstein gravity in a three-dimensional
asymptotically flat spacetime, whose asymptotic symmetry
algebra is the centrally extended BMS$_3$ algebra \cite{Barnich:2006av}.
Before turning to the bulk analysis in the next section, we explain how BMS$_3$ symmetry emerges from
our intrinsic boundary analysis upon restriction to a
Bondi frame, and how its central extensions follow
directly from the preceding classification of background
anomalies.

The BMS$_3$ symmetry arises as the residual symmetry
of a BRST-invariant fixing of the background frame.
Locally, the two diffeomorphism parameters, together
with the Weyl and Carroll boost parameters of
$\mathcal G$ in~\eqref{background_sym}, allow us to
choose the Bondi frame
\begin{equation}
\label{gauge_fixing}
    e^0 = d u \, , \qquad e^1 = d \phi \, . 
\end{equation}
For the integrations below, we now take the null
manifold to have the topology of a cylinder,
with $u\in\mathbb R$ and
$\phi\sim\phi+2\pi$.
In the frame \eqref{gauge_fixing}, the torsion-free
conditions \eqref{Weyl_connection_torsion_free}
and \eqref{boost_connexion_torsion_free} reduce to
\begin{equation}
\label{torsionless_GF}
A_u = 0 \, , \qquad A_\phi = \o_u \, . 
\end{equation} 
The remaining connection data can therefore be
parametrized by the boost connection $\omega$. The latter is unfixed but irrelevant in the following calculation. Indeed, it can be set to zero as it is pure-gauge under the special conformal transformations of Appendix~\ref{app. C-geom-BMS-mom}, seen as subleading bulk diffeomorphisms (see \cite{Fiorucci:2026nyg} for a discussion on that point and the relation with Penrose-Brown-Henneaux diffeomorphisms).

The residual transformations must preserve the
chosen frame. Substituting \eqref{gauge_fixing}
and \eqref{torsionless_GF} into
\eqref{s_rho_mu} and \eqref{sN_skappa}, and
requiring $se^0=se^1=0$, gives the ghost
restrictions
\begin{equation}
\label{residual_ghosts}
    \partial_u \xi^\phi = 0 \,,\qquad \hat{\sigma} = \partial_u \xi^u = \partial_\phi \xi^\phi\,,\qquad \hat{\lambda} = \partial_\phi \xi^u \,.
\end{equation}
These equations are solved by the \emph{BMS$_3$ diffeomorphism ghosts} 
\begin{equation}
\label{BMS_ghosts}
    \xi^u = T(\phi) + u Y'(\phi) \,,\qquad \xi^\phi = Y(\phi) \,,
\end{equation}
where $T$ and $Y$ are the supertranslation and
superrotation ghosts, respectively.
From now on, a prime denotes a derivative with
respect to $\phi$.

To determine the algebra of these residual
symmetries, we introduce the restricted BRST
differential $\sG$ by imposing
\eqref{gauge_fixing}, \eqref{torsionless_GF}
and \eqref{residual_ghosts} in the
$s$-transformations derived above.
These restrictions are preserved by the BRST
action, so they define a nilpotent differential
on the restricted algebra.
In particular, substituting~\eqref{BMS_ghosts} into
\eqref{s_diff_ghosts} yields\footnote{The coordinates themselves are held fixed in
our BRST convention. The explicit
$u$-dependence in \eqref{BMS_ghosts} is already
accounted for by these transformations.}
\begin{equation}
\label{s_BMS3}
    \sG T = T Y' + Y T' \, , \qquad \sG Y = Y Y' \, . 
\end{equation}

The transformations \eqref{s_BMS3} encode the
centerless BMS$_3$ algebra.
To display its mode structure, we Fourier
expand the ghosts on the spatial circle as
\begin{equation}
\label{fourier_ghosts}
    T(\phi) = \sum_n T_n \mathrm{e}^{in\phi} \, , \qquad Y(\phi) = \sum_n Y_n \mathrm{e}^{in\phi}  \, . 
\end{equation}
The first equation in
\eqref{s_BMS3} then becomes
\begin{equation}
\begin{split}
    \sG T &= i \sum_{n,m} (m-n) T_n Y_m  \, \mathrm{e}^{i(n+m)\phi} = i \sum_k \sum_{n+m=k} (m-n) T_n Y_m \, \mathrm{e}^{ik\phi}\,, \\
    &\qquad \Longrightarrow \qquad \sG T_k = i \sum_{n+m=k}  (m-n) T_n Y_m  \, .
\end{split}
\end{equation}
The same calculation for the superrotation
ghost gives
\begin{equation}
    \sG Y_k
    =
    -\frac{i}{2}
    \sum_{n+m=k}(n-m)Y_nY_m
    \, .
\end{equation}
Defining the structure constants through
\begin{equation}
\label{def_structure_const}
    \sG T_k  := \sum_{n,m} \left(  f_{knm} T_n Y_m + \frac{1}{2} g_{knm} T_n T_m \right) \, ,
    \qquad
    \sG Y_k := \sum_{n,m} \left(  k_{knm} Y_n T_m + \frac{1}{2} h_{knm} Y_n Y_m \right) \, ,
\end{equation}
we therefore obtain
\begin{equation}
\label{centerless_strct_const}
    f_{knm} = -i (n-m) \delta_{k,n+m} \, , \qquad g_{knm} = 0 \, , \qquad 
    k_{knm} = 0
    \, , \qquad h_{knm} = -i (n-m) \delta_{k,n+m} \, . 
\end{equation}

In the diffeomorphism ghost $\xi=\xi^a \pa_a$, the modes $T_n$ and $Y_n$ respectively multiply the
cylinder vector fields
\begin{equation}
    M_n=\mathrm{e}^{in\phi}\partial_u
    \, ,
    \qquad
    L_n=\mathrm{e}^{in\phi}
    \bigl(\partial_\phi+inu\partial_u\bigr)
    \, .
\end{equation}
Computing the Lie brackets of these vector-field representatives, we recover precisely the structure
constants~\eqref{centerless_strct_const} extracted from the BRST transformations
\eqref{s_BMS3}.
The resulting mode algebra is
\begin{equation}
\label{centerless_BMS}
\begin{aligned}
    [M_n,M_m]
    &=\sum_k g_{knm}M_k
     =0
    \, ,
    \\
    [L_n,M_m]
    &=\sum_k\bigl(f_{knm}M_k+k_{knm}L_k\bigr)
     =-i (n-m)M_{n+m}
    \, ,
    \\
    [L_n,L_m]
    &=\sum_k h_{knm}L_k
     =-i (n-m)L_{n+m}
    \, .
\end{aligned}
\end{equation}
This agreement makes explicit how the residual BRST
transformations \eqref{s_BMS3} encode the structure
of the centerless BMS$_3$ algebra in the chosen
Fourier basis.

As reviewed in Appendix~\ref{appendix_cocycles}, possible
central extensions of the algebra \eqref{centerless_BMS}
are described by ghost-number-two local BRST cocycles. For the extensions induced by our background
anomalies, such cocycles are obtained by descent from
representatives of
$H^1_2(\sG\mid d;\mathcal A_{\mathrm{GF}})$, which
classifies possible BMS$_3$ anomalies.
Here, $\mathcal A_{\mathrm{GF}}$ denotes the local algebra
$\mathcal A$ defined in \eqref{BRST_cohomologies},
restricted by the background gauge-fixing conditions~\eqref{gauge_fixing}, \eqref{torsionless_GF}
and \eqref{residual_ghosts}.
The procedure relating our anomaly classification to
BMS$_3$ extensions can therefore be summarized
schematically as\footnote{On $\mathcal{A}_{_\text{GF}}$, $\sG$ coincides
with $s$. We nevertheless retain
the subscript to emphasize that we are working in
the gauge-fixed algebra in what follows.}
\begin{equation}
\label{reasonning_chain}
    H^1_2(s \mid d;\mathcal A) \xrightarrow{\text{gauge fixing}}
    H^1_2(\sG \mid d;\mathcal{A}_{_\text{GF}}) \xrightarrow{\text{BRST descent}}
      H^2_1(\sG \mid d;\mathcal{A}_{_\text{GF}})   \, . 
\end{equation}

We are interested specifically in field-independent
central extensions. We therefore impose an additional
restriction on the resulting descendants: we retain
only one-forms whose coefficients depend on the residual
ghosts and their derivatives, excluding dependence on
the remaining, unfixed, classical source $\omega$. 
This additional restriction need not preserve the BRST
consistency condition. Consequently, starting from an
anomaly representative $\Delta^1_2$ and applying
\eqref{reasonning_chain}, we must check that the
field-independent part of the resulting descendant~$\Delta^2_1$ still satisfies
\begin{equation}
\sG\Delta^2_1=d\Delta^3_0
\end{equation}
for some local ghost-dependent zero-form $\Delta^3_0$.
Only then does it define a class in the field-independent
sector of the residual cohomology. Its non-triviality
modulo BRST coboundaries and total derivatives must
also be established before identifying an independent
BMS$_3$ central extension.

For clarity, we fix the normalization
used to extract the central terms
from $\Delta^2_1$.
If $K_{MM}^{nm}$,
$K_{LM}^{nm}$ and
$K_{LL}^{nm}$ denote the central
extensions in the brackets written
as in \eqref{centerless_BMS}, their
ghost encoding is
\begin{equation}
\label{cochain}
    K=
    \frac12\sum_{n,m}K_{MM}^{nm}T_nT_m
    +\sum_{n,m}K_{LM}^{nm}Y_nT_m + \frac12\sum_{n,m}K_{LL}^{nm}Y_nY_m := K_{MM} + K_{LM} + K_{LL}
    \, .
\end{equation}
We choose the normalization
so that the
field-independent part of a descendant obtained from
$s\Delta^1_{2 \, (a_k)}=d\Delta^2_{1\, (a_k)}$ contributes
$a_k\int_{C_u}\Delta^2_{1\, (a_k)}$ to $K$, with the one-form understood to be pulled
back to the spatial cut $C_u\simeq S^1$ of null infinity.
The central extensions can then be
read directly from the Fourier
expansion.

\subsubsection*{$c_M$ central extension}

Under the procedure
\eqref{reasonning_chain}, the mixed
central extension of BMS$_3$ originates
from the Weyl--Carroll anomaly~\eqref{mixed_anomaly}, or equivalently
from its spatial-temporal
diffeomorphism representative~\eqref{mixed_spatial_temp_anomaly_1}. The full descendant was obtained
in \eqref{mixed_2_cocycle}.
Retaining its source-independent part, restoring the anomaly coefficient
$a_3$ and integrating over the
spatial cut gives
\begin{equation}
    K_{LM}
    = -
     a_3\int_{C_u}
    \hat\sigma\,d\hat\lambda
    \stackrel{\eqref{residual_ghosts}}{=}
     a_3\int_0^{2\pi}
    d\phi\,Y'T''
    \stackrel{\eqref{fourier_ghosts}}{=}
     -2\pi i a_3
    \sum_{n,m}
    n^3\delta_{n+m,0}\,Y_nT_m
    \, .
    \label{link_c_M}
\end{equation}
This expression gives the familiar
central term in the mixed bracket,
which takes the form \cite{Barnich:2006av,Ecker:2026lel}
\begin{equation}
    [L_m,M_n] = -i (m-n)M_{m+n} - \frac{i c_M}{12} \, m^3\delta_{m+n,0} \, .
\end{equation}
Using \eqref{cochain} and comparing its central coefficient
with \eqref{link_c_M} gives
 \begin{equation}
\label{link_cM_a3}
    \boxed{ c_M = 24 \pi \, a_3 \, . }
\end{equation}

The consistency of this central extension
can be checked directly from
\eqref{s_BMS3}, 
\begin{equation}
    \sG (Y' T'') = \pa_\phi \left( Y Y' T'' + Y' Y'' T \right) \, , \qquad Y' T'' \neq \sG (\dots) + \pa_\phi(\dots) \, . 
\end{equation}
Thus, the local form $\Delta^2_{1 \, (a_3)}=  Y' T''  d\phi$
obtained from the procedure \eqref{reasonning_chain} is a non-trivial BMS--BRST $2$-cocycle.

\subsubsection*{$c_L$ central extension}

The superrotation central extension of the BMS$_3$ algebra originates
from the pure Weyl anomaly \eqref{pure_Weyl_anomaly}, or
equivalently from the spatial diffeomorphism anomaly
\eqref{spatial_diff_anomaly}.
Retaining the source-independent part of its descendant
\eqref{pure_Weyl_2_cocycle}, restoring the anomaly coefficient
$a_2$ and integrating over the spatial cut gives
\begin{equation}
\label{KLL}
    K_{LL}
    =
    -a_2\int_{C_u}\hat\sigma\,d\hat\sigma
    =
    a_2\int_0^{2\pi}d\phi\,Y'Y''
    =
    -2\pi i a_2
    \sum_{n,m}n^3\delta_{n+m,0}\,Y_nY_m
    \, .
\end{equation}
This determines the central term in the superrotation
bracket,
\begin{equation}
    [L_m,L_n]
    =
    -i(m-n)L_{m+n}
    -\frac{i c_L}{12}\,
     m^3\delta_{m+n,0}
    \, .
\end{equation}
Using \eqref{cochain} and comparing its central coefficient
with \eqref{KLL} gives
\begin{equation}
\label{link_cL_a2}
    \boxed{c_L=48\pi a_2\, .}
\end{equation}
The consistency of this central extension follows directly
from \eqref{s_BMS3}, which allows us to verify the non-triviality of $\Delta_{1\, (a_2)}^2$ as it reads \mbox{$\Delta_{1\, (a_2)}^2 =  Y' Y'' d\phi \in H^2_1(\sG \mid d;\mathcal{A}_{_\text{GF}})$}.

\subsubsection*{Other central extensions?}

A natural question is whether the remaining anomaly
channel, associated with the pure Carroll anomaly
\eqref{pure_Carroll_anomaly} or its diffeomorphism
representative \eqref{mixed_spatial_temp_anomaly_2},
could produce another central extension of BMS$_3$.
Evaluating the source-independent part of the descendant
obtained from \eqref{equiv_c_1} on the residual ghosts
\eqref{residual_ghosts} gives
\begin{equation}
\label{pure_C_2cocycle?}
    \left.\Delta^2_{1\,(a_1)}\right|_{C_u}
    =
    \left(
        T'T''+2uT'Y'''+u^2Y''Y'''
    \right)d\phi
    \, .
\end{equation}

Unlike the previous two channels, none of these three
terms satisfies the BMS--BRST cocycle condition,
\begin{equation}
\label{non_2_cocycle}
    \sG(T'T'')
    \neq\partial_\phi(\dots)
    \, ,
    \qquad
    \sG(T'Y''')
    \neq\partial_\phi(\dots)
    \, ,
    \qquad
    \sG(Y''Y''')
    \neq\partial_\phi(\dots)
    \, .
\end{equation}
The retained source-independent expression consequently
fails to define a BMS--BRST $2$-cocycle for each coefficient in the $u$ polynomial \eqref{pure_C_2cocycle?},
and also for the total expression because the BRST differential does not act on $u$.
Therefore, the pure Carroll anomaly does not induce an additional
field-independent central extension through \eqref{reasonning_chain}.

This conclusion is independent of the value of the anomaly coefficient $a_1$
and proves that only the extensions of the BMS$_3$
algebra which satisfy $[M_n,M_m]=0$, as in \eqref{eq: BMS3}, are valid.
In particular, the contribution to $K_{MM}$ that could arise
from this anomaly channel is associated with the
$u$-independent term in \eqref{pure_C_2cocycle?}, which fails the consistency
condition in \eqref{non_2_cocycle}.

To summarize, the relations \eqref{link_cM_a3} and \eqref{link_cL_a2}
connect the anomaly coefficients $a_3$ and $a_2$ to the central charges $c_M$ and $c_L$, whereas
$a_1$ is not constrained by the central-extension analysis.
At this stage, however, the coefficients $a_1$, $a_2$
and $a_3$ remain undetermined, since their values depend
on the microscopic realization of the theory.
If the Carrollian field theory admits a gravitational bulk
dual, these coefficients can instead be determined by
matching the full background anomaly structure with an asymptotic
bulk computation.
We now turn to the bulk gravitational analysis to
implement this matching explicitly.

\section{Bulk analysis and holographic matching} \label{section_bulk_analysis}

The intrinsic analysis relates the undetermined anomaly coefficients to the central extensions of BMS$_3$. We now fix the values of these coefficients holographically: for three-dimensional Einstein gravity with vanishing cosmological constant, we extract the mixed Weyl--Carroll coefficient from the response of the renormalized bulk action to transformations of the Carrollian sources.

To chart the bulk, we use coordinates $x^\mu=(r,u,\phi)$\,, where $u$ is the retarded time in the Bondi frame and $\phi\sim\phi+2\pi$\,. Future null infinity $\mathscr I^+$ is then reached as $r\to\infty$ at fixed $x^a=(u,\phi)$\,. Given these coordinates, Bondi--Sachs and Newman--Unti are two standard gauge choices for asymptotically flat spacetimes. In both gauges, $\partial_r$ is tangent to the outgoing null congruence. In Bondi--Sachs gauge, the relaxed determinant condition fixes the radial dependence of the angular metric component~\cite{Bondi:1962px,Sachs:1962wk,Geiller:2021vpg},
\begin{equation} \label{eq. BSgauge}
    g_{rr} = 0 \, , \qquad g_{r\phi} = 0 \, , \qquad \partial_r \left( \frac{g_{\phi\phi}}{r^2} \right) = 0 \, .
\end{equation}
Newman--Unti gauge takes $r$ to be an affine parameter along the null geodesics and fixes its normalization~\cite{Newman:1962cia},
\begin{equation} \label{eq. NUgauge}
    g_{rr} = 0 \, , \qquad g_{r\phi} = 0 \, , \qquad g_{ru} = -1 \, .
\end{equation}
Either gauge describes the standard Bondi phase space. In Bondi--Sachs gauge, $R_{rr}=0$ implies $\partial_r g_{ru}=0$\,, so the boundary condition $g_{ru}\to-1$ fixes $g_{ru}=-1$\,. In Newman--Unti gauge, the same equation makes $\sqrt{g_{\phi\phi}}$ an affine function of $r$\,. The boundary condition $r^{-2}g_{\phi\phi}\to1$ fixes its slope to unity, and a choice of affine origin gives $g_{\phi\phi}=r^2$\,. With the standard falloffs for $g_{uu}$ and $g_{u\phi}$\,, both gauges then give
\begin{equation} \label{eq. flatbcs}
    ds^2 = -2\,du\,dr + r^2\,d\phi^2 + \mathcal{O}(1)\,du^2 + \mathcal{O}(1)\,du\,d\phi \, .
\end{equation}
These falloffs select the Bondi frame~\eqref{gauge_fixing} and the associated surface charges realize the standard centrally extended BMS$_3$ algebra~\cite{Barnich:2006av}.

To probe the local anomalies, we allow the boundary Carrollian coframe to vary before imposing the Bondi frame~\cite{Grumiller:2017sjh,Adami:2020ugu,Adami:2024rkr}. This leads to the covariant Newman--Unti (CNU) and Bondi--Weyl (BW) gauges, respectively. In the former gauge, $r$ remains affine and the boundary clock form can vary freely. Local Weyl rescalings and Carroll boosts act independently on the coframe. For the renormalized presymplectic structure of~\cite{Campoleoni:2022wmf}, the Weyl charges vanish and the Carroll boosts carry nontrivial surface charges. The anomalous boost Ward identity is the flat limit of the Lorentz Ward identity in AdS$_3$. Bondi--Weyl gauge, however, drops the radial determinant condition and keeps the clock form proportional to $du$\,. A boundary diffeomorphism that would change this alignment must be accompanied by a compensating Carroll boost. Local Weyl rescalings remain independent and carry nontrivial surface charges in the prescription of~\cite{Geiller:2021vpg}. A related anomalous boundary variation was studied in~\cite{Delfante:2026ads}.

We review both constructions for asymptotically flat spacetimes and derive the renormalized Ward identities to match the bulk anomalies to the intrinsic boundary classification. The boost anomaly in covariant Newman--Unti gauge and the combined trace and temporal diffeomorphism anomaly in Bondi--Weyl gauge realize two representatives of the same mixed Weyl--Carroll class and yield the same value for its coefficient. In Bondi--Weyl gauge, the compensating boost also accounts for the anomalous contribution to the temporal diffeomorphism Ward identity.

\subsection{Covariant Newman--Unti gauge} \label{section_covariant_NU}

\subsubsection*{Solution space}

The covariant Newman--Unti gauge generalizes~\eqref{eq. NUgauge} by allowing the boundary clock form to vary while keeping $r$ affine~\cite{Campoleoni:2018ltl,Campoleoni:2022wmf,Ciambelli:2020eba}. The gauge conditions are
\begin{equation} \label{eq. covNUgauge}
    g_{rr} = 0 \, , \qquad \partial_r g_{ra} = 0 \qquad \Longrightarrow \qquad g_{ra} = -e^0_a(x^b) \, .
\end{equation}
They imply $\Gamma^\mu_{rr}=0$\,, so the curves of fixed $x^a$ are null geodesics affinely parametrized by $r$\,. The line element takes the form
\begin{equation} \label{eq. covNUansatz}
    ds^2 = -2 e^0_a(x^b)\,dr\,dx^a + g_{ab}(r,x^c)\,dx^a\,dx^b \, .
\end{equation}

We impose the falloff
\begin{equation} \label{eq. covNUbcs}
    g_{ab} = r^2 e^1_a e^1_b + \mathcal{O}(r) \, , \qquad e^0\wedge e^1 \neq 0 \, ,
\end{equation}
where $e^M=e^M_a\,dx^a$\,, with $M=0,1$\,, depend only on the boundary coordinates. The pullback of the conformally compactified metric $r^{-2}g$ to $\mathscr{I}^+$ is the degenerate metric $e^1\otimes e^1$\,, as constructed in Appendix \ref{app. C-geom-BMS-mom} from gauging. The pair $(e^0,e^1)$ thus supplies the intrinsic Carrollian coframe, with dual frame $e_M=e_M^a\partial_a$ satisfying $e^M(e_N)=\delta^M_N$\,. Its expansion $\theta$ and acceleration $\varphi$ are defined through~\eqref{non_holo}.

With the boost connection set to $\omega=0$\,, the torsion-free conditions~\eqref{cl_torsionless} fix the Weyl--Carroll connection to~\cite{Campoleoni:2018ltl,Campoleoni:2022wmf}
\begin{equation} \label{eq. covNUWeyl}
    A = -\theta e^0 - \varphi e^1 \, .
\end{equation}
Such a choice of connection will be referred to as \emph{composite}, since it is determined in terms of boundary geometric data. Using~\eqref{non_holo}, its curvature two-form and the corresponding scalar are related by 
\begin{equation} \label{eq. covNUcurvature}
    F = -\mathcal{F}\,e^0\wedge e^1 := dA \,,
\end{equation}
where $\mathcal{F} = e_0(\varphi)-e_1(\theta)$ in this gauge. 

To integrate the radial Einstein equations, we first extend the dual frame into the bulk by preserving $\mathcal L_{\partial_r} e_M=0$, so that $e_M=e_M^a(u,\phi)\partial_a$. We then define the bulk metric $g_{IJ} := g(e_I,e_J)$ in terms of the frame $e_I=(e_M,\pa_r)$ and denote $R_{IJ}:=\mathrm{Ric}(e_I,e_J)$. Equation $R_{rr}=0$ gives $\partial_r^2\sqrt{g_{11}}=0$. The leading term in~\eqref{eq. covNUbcs} fixes the slope of $\sqrt{g_{11}}$ to one, and a boundary-dependent shift of the affine origin sets $g_{11}=r^2$\,. The equation $R_{r1}=0$ then determines~$g_{01}$ up to an integration function, with the falloff $g_{01}=\mathcal{O}(r)$ setting the quadratic homogeneous term to zero. Finally, $R_{11}=0$ fixes the radial dependence of $g_{00}$\,. The resulting metric is 
\begin{equation} \label{eq. ds2-covBondi}
    ds^2 = -2e^0(dr-rA) + r^2(e^1)^2 + 8\pi G\,e^0(Me^0+Je^1) \, .
\end{equation}
Products of one-forms in the line element are symmetrized. Radial integrations leave the mass and angular-momentum aspects $M(x^a)$ and $J(x^a)$ as free data,\footnote{For the identification of the Bondi mass and angular-momentum aspects in asymptotically FLRW$_3$ spacetimes, see~\cite{Campoleoni:2026abr}.} with the normalization used for the BMS momenta in the Chern--Simons reconstruction~\eqref{eq. appNUkappamatrix}.

For this metric, $R_{r0}=0$ is automatic. Equation $R_{01}=0$ gives the evolution of $J$, and $R_{00}=0$ then gives the evolution of $M$. Together, they read
\begin{equation} \label{eq. add-eoms}
    \begin{aligned}
        (e_0+2\theta)M &= -\frac{1}{4\pi G}(e_1+2\varphi)\mathcal{F} \, ,\\
        (e_0+2\theta)J &= (e_1+2\varphi)M \, .
    \end{aligned}
\end{equation}
These equations are Weyl-covariant of weight three. The scalars $M$, $J$ and $\mathcal{F}$ have a Weyl weight two, and $e_0+w\theta$ and $e_1+w\varphi$ raise the Weyl weight of a scalar from $w$ to $w+1$. In the Bondi frame~\eqref{gauge_fixing}, $\theta=\varphi=\mathcal{F}=0$ and~\eqref{eq. add-eoms} integrates to
\begin{equation} \label{eq. covNUflatframe}
    M = M_0(\phi) \, , \qquad J = J_0(\phi)+uM_0'(\phi) \, ,
\end{equation}
where a prime denotes a derivative with respect to $\phi$. Minkowski spacetime corresponds to $M_0=-1/(8\pi G)$ and $J_0=0$.

\subsubsection*{Residual symmetries}

The residual diffeomorphisms preserving the on-shell family \eqref{eq. ds2-covBondi} are generated by~\cite{Campoleoni:2022wmf}
\begin{equation} \label{eq. covNUresidual}
    v = \left(\xi^a-\frac{\lambda}{r}e_1^a\right)\partial_a + \left(-r\sigma+(e_1+\varphi)\lambda -\frac{4\pi G}{r}J\lambda\right)\partial_r \, .
\end{equation}
The independent boundary parameters are $\xi=\xi^a(u,\phi)\partial_a$ for diffeomorphisms, $\sigma=\sigma(u,\phi)$ for Weyl rescalings and $\lambda=\lambda(u,\phi)$ for Carroll boosts. All four functions are arbitrary, smooth and periodic in $\phi$, with no $r$ dependence. Together, they parametrize the background symmetry group $\mathcal G$ introduced in \eqref{background_sym}.

The coframe transforms as in~\eqref{frametransfo},
\begin{equation} \label{eq. covNUdyadvariation}
    \delta_{(\xi,\sigma,\lambda)}e^0 = \mathcal{L}_\xi e^0-\sigma e^0-\lambda e^1 \, , \qquad \delta_{(\xi,\sigma,\lambda)}e^1 = \mathcal{L}_\xi e^1-\sigma e^1 \, .
\end{equation}
The sign of $-r\sigma$ in~\eqref{eq. covNUresidual} follows from the convention $\delta_\sigma e^M=-\sigma e^M$. The two aspects transform as
\begin{subequations} \label{eq. covNUmomentavariation}
    \begin{align}
        \delta_{(\xi,\sigma,\lambda)}M &= \mathcal{L}_\xi M+2\sigma M -\frac{1}{4\pi G} \left[(e_0+\theta)e_1(\lambda)+\lambda\mathcal{F}\right] \, ,\\
        \delta_{(\xi,\sigma,\lambda)}J &= \mathcal{L}_\xi J+2\sigma J+2\lambda M -\frac{1}{4\pi G}(e_1+\varphi)e_1(\lambda) \, .
    \end{align}
\end{subequations}
Together with~\eqref{eq. covNUdyadvariation}, these variations preserve~\eqref{eq. add-eoms}. Requiring the coframe variation to vanish in the Bondi frame recovers the BMS$_3$ transformations of subsection~\ref{BMS_frame}.\footnote{These transformations can also be obtained through the gauging of the conformal Carroll algebra in two dimensions, see Appendix \ref{app. C-geom-BMS-mom}.}

\subsubsection*{Composite Weyl connection}

The intrinsic classification allows independent variations of $A$ and $\omega$. For the CNU metric, \eqref{eq. covNUWeyl} fixes $A$ in terms of the coframe. Equations~\eqref{non_holo} and~\eqref{eq. covNUdyadvariation} give
\begin{equation} \label{eq. covNUconnectionvariation}
    \delta_{(\xi,\sigma,\lambda)}A = \mathcal{L}_\xi A+d\sigma-e_0(\lambda)e^1 \, .
\end{equation}
The corresponding curvature variation is $\delta_{(\xi,\sigma,\lambda)} F=\mathcal L_\xi F-d\bigl(e_0(\lambda)e^1\bigr)$. When gauging the conformal Carroll algebra, the parameters of special conformal transformations are related to the boost parameter by $Z^0=-e_1(\lambda)$ and $Z^1=e_0(\lambda)$ in order to ensure that the condition $\omega=0$ is preserved. Given the generic transformations for $A$ in \eqref{transforgaugeconnectionsgauging}, spatial special conformal transformations $Z^1$ induce the last term in \eqref{eq. covNUconnectionvariation}, and the same compensated transformation yields the variations~\eqref{eq. covNUmomentavariation} of the BMS momenta.

The boost representative~\eqref{equivalent_anomaly} of the intrinsic mixed Weyl--Carroll class gives the local anomaly density
\begin{equation} \label{eq. covNUanomalyrepresentative}
    \Delta^{1,\,\mathrm{CNU}}_{2\,(a_3)} := \hat{\lambda}F = -\hat{\lambda}\mathcal{F}\,e^0\wedge e^1 \, .
\end{equation}
The boost Ward identity in subsection~\ref{section_holo_renormalization} fixes its coefficient by varying the renormalized action with this compensated transformation of the sources.

\subsection{Bondi--Weyl gauge} \label{section_Bondi_Weyl}

\subsubsection*{Solution space}

The Bondi--Weyl gauge is defined by $g_{rr}=g_{r\phi}=0$ and $\partial_r g_{ru}=0$~\cite{Geiller:2021vpg}. The last condition replaces the determinant condition in~\eqref{eq. BSgauge} and makes $r$ an affine parameter along the radial null geodesics. The line element is
\begin{equation} \label{eq. BWansatz}
    ds^2 = \mathrm{e}^{2\beta}\frac{\mathcal{V}}{r}du^2-2\mathrm{e}^{2\beta}du\,dr+r^2\mathcal{W}\left(d\phi-\mathcal{U}du\right)^2 \, ,
\end{equation}
where $\beta=\beta(u,\phi)$ and $\mathcal V,\mathcal U,\mathcal W$ are functions of $(r,u,\phi)$. In these variables, the falloff~\eqref{eq. covNUbcs} amounts to $\mathcal W=\mathrm{e}^{2\psi}+\mathcal O(r^{-1})$, $\mathcal U=U+\mathcal O(r^{-1})$ and $\mathcal V/r=\mathcal O(r)$, with $\psi=\psi(u,\phi)$ and $U=U(u,\phi)$. The boundary coframe and its dual are
\begin{equation} \label{eq. BWframe}
    \begin{aligned}
        e^0 &= \mathrm{e}^{2\beta}du \, ,&\qquad e^1 &= \mathrm{e}^{\psi}\left(d\phi-Udu\right) \, ,\\
        e_0 &= \mathrm{e}^{-2\beta}\left(\partial_u+U\partial_\phi\right) \, ,&\qquad e_1 &= \mathrm{e}^{-\psi}\partial_\phi \, .
    \end{aligned}
\end{equation}
In the intrinsic Beltrami parametrization~\eqref{Carroll_beltrami}, the coframe is described by
\begin{equation} \label{eq. BWBeltramidictionary}
    N=\mathrm{e}^{2\beta} \, , \qquad \rho=\mathrm{e}^{\psi} \, , \qquad \kappa=0 \, , \qquad \mu=-U \, .
\end{equation}
Compared to the covariant Newman--Unti coframe, the additional restriction is $\kappa=0$, i.e.\ $e^0_\phi=0$. As noted in \eqref{pure_gauge_Carroll}, $\kappa$ is not a Beltrami-type field and can be gauged away by a Carroll boost. Requiring this restriction to be preserved by the residual symmetries therefore fixes the Carroll boost parameter in terms of the diffeomorphism parameters. We will return to this point shortly.

With dots and primes denoting derivation with respect to $u$ and $\phi$, respectively, we define
\begin{equation} \label{eq. BWK}
    \mathcal{K} := \dot\psi+U\psi'+U' \, .
\end{equation}
The non-holonomy relations~\eqref{non_holo} then give
\begin{equation} \label{eq. BWholonomy}
    \theta=\mathrm{e}^{-2\beta}\mathcal{K} \, , \qquad \varphi=2\mathrm{e}^{-\psi}\beta' \,,
\end{equation}
and we define the boundary volume form and its coordinate density
\begin{equation} \label{dual_volume_form}
    \vol=e^0\wedge e^1= \mathcal D\,du\wedge d\phi \,,\qquad \mathcal D := \mathrm{e}^{2\beta+\psi} \,.
\end{equation}
For comparison with CNU, we evaluate the connection~\eqref{eq. covNUWeyl} on the coframe~\eqref{eq. BWframe},
\begin{equation}
    A=-\mathcal K\,du-2\beta'(d\phi-Udu) \, ,\qquad \omega=0 \, .
\end{equation}
The corresponding scalar $\mathcal F$ in~\eqref{eq. covNUcurvature} is given by
\begin{equation} \label{eq. BWexplicitF}
    \mathcal F=\mathrm{e}^{-2\beta-\psi}\,\partial_\phi\left[2(\dot\beta+U\beta')-\mathcal K\right] \, .
\end{equation}

To integrate the radial Einstein equations, write $S=\sqrt{g_{\phi\phi}}$. The affine condition $\partial_r\beta=0$ reduces \mbox{$R_{rr}=-S^{-1}[\partial_r^2 S-2(\partial_r\beta)\partial_r S]$} to $-S^{-1}\partial_r^2 S$. Thus $R_{rr}=0$ gives $S=\mathrm{e}^{\psi}(r-\mathcal H)$ near $\mathscr I^+$, where $\mathcal H(u,\phi)$ specifies the affine origin. The equations $R_{r\phi}=0$ and $R_{\phi\phi}=0$ then determine $\mathcal U$ and $\mathcal V$, with integration functions $\mathcal N(u,\phi)$ and $\mathcal M(u,\phi)$, respectively. At vanishing cosmological constant, the result is~\cite{Geiller:2021vpg}
\begin{subequations} \label{eq. BWsolution}
    \begin{align}
        \mathcal{W} &= \mathrm{e}^{2\psi}\left(1-\frac{\mathcal{H}}{r}\right)^2 \, ,
        \\
        \mathcal{U} &= U+\frac{\mathrm{e}^{2(\beta-\psi)}}{(r-\mathcal{H})^2}\left[2(r-2\mathcal{H})\beta'-\mathcal{N}\right] \, ,
        \\
        \frac{\mathcal{V}}{r} &= 2\mathcal{M}-2r\mathcal{K}+\frac{\mathrm{e}^{2(\beta-\psi)}}{(r-\mathcal{H})^2}\left(\mathcal{N}+2\mathcal{H}\beta'\right)\left[2(2r-3\mathcal{H})\beta'-\mathcal{N}\right] \, .
    \end{align}
\end{subequations}
The affine origin $\mathcal H$ enters the angular metric at subleading order and controls the departure from the determinant condition,
\begin{equation} \label{eq. BWdeterminant}
    \partial_r\left(\frac{g_{\phi\phi}}{r^2}\right) = \frac{2\mathrm{e}^{2\psi}\mathcal{H}(r-\mathcal{H})}{r^3} \, .
\end{equation}
Setting $\mathcal H=0$ recovers the relaxed Bondi--Sachs determinant condition~\eqref{eq. BSgauge}.

\subsubsection*{Relation to the covariant Newman--Unti solution}

The remaining Einstein equations govern the evolution of the Bondi--Weyl aspects $\mathcal M$ and $\mathcal N$. It is convenient to obtain these equations from their covariant Newman--Unti form~\eqref{eq. add-eoms}. To do this, we introduce the shifted affine coordinate and aspects~\cite{Ciambelli:2024vhy}
\begin{equation} \label{eq. BWshiftedaspects}
    \bar r:=r-\mathcal{H} \, , \qquad \overline{\mathcal{M}}:=\mathcal{M}-\mathcal{H}\mathcal{K}-\dot{\mathcal{H}}-U\mathcal{H}' \, , \qquad \overline{\mathcal{N}}:=\mathcal{N}+2\mathcal{H}\beta'-\mathcal{H}' \, .
\end{equation}
Substituting $dr=d\bar r+d\mathcal H$ into the line element~\eqref{eq. BWansatz} with~\eqref{eq. BWsolution} gives the covariant Newman--Unti metric~\eqref{eq. ds2-covBondi}, with affine radial coordinate $\bar r$, coframe~\eqref{eq. BWframe} and aspects
\begin{equation} \label{eq. BWmomentadictionary}
    8\pi G M=2\mathrm{e}^{-2\beta}\overline{\mathcal{M}}+\varphi^2 \, , \qquad 4\pi G J=\mathrm{e}^{-\psi}\overline{\mathcal{N}} \, .
\end{equation}

Once the radial equations have been solved, $R_{ru}=0$ holds automatically. The equation $R_{u\phi}=0$ gives the evolution of the angular-momentum aspect, and $R_{uu}=0$ then gives the mass equation. Using~\eqref{eq. BWmomentadictionary}, the CNU equations~\eqref{eq. add-eoms} become
\begin{subequations} \label{eq. BWevolution}
    \begin{align}
        (e_0+2\theta)\left(\mathrm{e}^{-2\beta}\overline{\mathcal M}+\frac{\varphi^2}{2}\right) &= -(e_1+2\varphi)\mathcal F \, , \\
        (e_0+2\theta)\left(\mathrm{e}^{-\psi}\overline{\mathcal N}\right) &= (e_1+2\varphi)\left(\mathrm{e}^{-2\beta}\overline{\mathcal M}+\frac{\varphi^2}{2}\right) \, .
    \end{align}
\end{subequations}
Chern--Simons flatness gives the same equations through \eqref{eq. appBWcompareJ} and~\eqref{eq. appBWcompareM}, with the coordinate expressions~\eqref{eq. appBWcoordinateEOM}. In the Bondi frame $\beta=\psi=U=0$, choosing $\mathcal H=0$ gives $(\mathcal M,\mathcal N)=4\pi G(M,J)$ and recovers~\eqref{eq. covNUflatframe}.

\subsubsection*{Residual symmetries}

A residual vector $v$ must preserve the gauge conditions, so $(\mathcal L_vg)_{rr}=(\mathcal L_vg)_{r\phi}=0$ and $\partial_r(\mathcal L_vg)_{ru}=0$. On the solution~\eqref{eq. BWsolution}, the first two conditions give $\partial_r v^u=0$ and $\partial_r v^\phi=\mathrm e^{2(\beta-\psi)}\partial_\phi v^u/\bar r^2$. Substituting their solutions into the third gives
\begin{equation}
    \partial_r\!\left[\partial_r v^r-\frac{\mathrm e^{2(\beta-\psi)}}{\bar r^2}(\mathcal N+2\mathcal H\beta')\partial_\phi v^u\right]=0 \, .
\end{equation}
Integrating these equations gives the residual vector 
\begin{subequations} \label{eq. BWresidual}
    \begin{align}
        v^u &= f \, , \\
        v^\phi &= g-\frac{\mathrm{e}^{2(\beta-\psi)}}{\bar r}f' \, , \\
        v^r &= -\bar r\sigma-k+\mathrm{e}^{2(\beta-\psi)}\left[f''+(4\beta'-\psi')f'-\frac{\mathcal{N}+2\mathcal{H}\beta'}{\bar r}f'\right] \, .
    \end{align}
\end{subequations}
Here $f,g,\sigma,k$ are four arbitrary smooth functions of $(u,\phi)$, periodic in $\phi$ and independent of $r$. The leading tangential components define the boundary diffeomorphisms $\xi=f\partial_u+g\partial_\phi$, while $\sigma$ is a Weyl rescaling. The role of $k$ is to shift the affine origin and, as we shall see below, it acts trivially on the boundary coframe and connections.
Accordingly, $k$ does not enter the boundary symmetry transformations.\footnote{As we will see, however, radial translations generated by $k$ are symplectically paired with Weyl rescalings at the level of surface charges. They therefore play a nontrivial role in the realization of the asymptotic symmetry algebra.} 

Moreover, note that the residual symmetries in \eqref{eq. BWresidual} preserve the condition $e^0_\phi=0$, so that the bulk variation $\delta_{\mathrm{BW}}:=\delta^{\mathrm{BW}}_{(\xi,\sigma,k)}$ satisfies $\delta_{\mathrm{BW}}e^0_\phi=0$. On the general coframe boundary variation $\delta_{(\xi,\sigma,\lambda)}$, where $\lambda$ is still an independent Carroll boost, 
this is implemented by constraining $\lambda$ as
\begin{equation} \label{eq. BWcompensatingboost}
    \lambda=\lambda_\xi=\frac{(\mathcal L_\xi e^0)_\phi}{e^1_\phi}=\mathrm{e}^{2\beta-\psi}f' \, .
\end{equation}
In the bulk variation, this is already taken into account  through the residual diffeomorphism $v^\phi=g-\lambda_\xi e_1^\phi/\bar r$. 

The boundary symmetries in the Bondi--Weyl gauge are thus parametrized by independent boundary diffeomorphisms $\xi$ and Weyl rescalings $\sigma$, together with the constrained Carroll boost $\lambda_\xi$. These transformations do not realize the full background symmetry group $\mathcal G$, but the consistent reduction
\begin{equation} \label{eq. reducedgroup}
    \mathcal G_{\mathrm{red}}\simeq\mathrm{Diff}(\mathscr I^+)\ltimes\mathrm{Weyl} \, ,
\end{equation}
in which the Carroll boost parameter is fixed according to \eqref{eq. BWcompensatingboost}. We should therefore not expect the Bondi--Weyl Ward identities to probe the full anomaly structure classified intrinsically at the boundary in Section~\ref{section_intrinsic}. Instead, they probe its consistent restriction to the residual symmetry group $\mathcal G_{\rm red}$.

The induced variation of the coframe~\eqref{eq. BWframe} is obtained by plugging the field-dependent Carroll boost $\lambda_\xi$ in~\eqref{eq. covNUdyadvariation}, while that of the affine origin is obtained from $\mathcal L_vg$. Altogether, we find
\begin{subequations} \label{eq. BWsourcetransformations}
    \begin{align}
        \delta_{\mathrm{BW}}\beta &= f\dot\beta+g\beta'+\frac{1}{2}\left(\dot f+Uf'-\sigma\right) \, , \\
        \delta_{\mathrm{BW}}\psi &= f\dot\psi+g\psi'+g'-Uf'-\sigma \, , \\
        \delta_{\mathrm{BW}}U &= f\dot U+gU'+U\left(\dot f-g'+Uf'\right)-\dot g \, , \\
        \delta_{\mathrm{BW}}\mathcal H &= f\dot{\mathcal H}+g\mathcal H'+k \, .
    \end{align}
\end{subequations}
The $\bar r$-independent term in $v^r$ is parametrized so that $k$ acts as an additive shift of $\mathcal H$, and we see directly that $\delta_k e^M=0$, as anticipated. The aspects $M$ and~$J$ transform according to~\eqref{eq. covNUmomentavariation} with $\lambda=\lambda_\xi$, and their variations vanish for a pure radial translation. The variations of the shifted and unshifted Bondi--Weyl aspects then follow by varying~\eqref{eq. BWmomentadictionary} and~\eqref{eq. BWshiftedaspects}.

For a pure Weyl rescaling, write $\delta_\sigma:=\delta^{\mathrm{BW}}_{(0,\sigma,0)}$. Its generator is $v_\sigma=-\bar r\sigma\partial_r$ and it acts as
\begin{equation} \label{eq. BWpureWeyl}
    \delta_\sigma\beta=-\frac{\sigma}{2} \, , \qquad \delta_\sigma\psi=-\sigma \, , \qquad \delta_\sigma U=\delta_\sigma\mathcal H=0 \, .
\end{equation}
The scalars $M,J$ have Weyl weight two. Inverting~\eqref{eq. BWmomentadictionary} gives $\overline{\mathcal M}=\mathrm e^{2\beta}(4\pi GM-\varphi^2/2)$ and $\overline{\mathcal N}=4\pi G\,\mathrm e^\psi J$. The prefactors have weight $-1$, so the homogeneous weight of both shifted aspects is one. Using $\delta_\sigma\varphi=\sigma\varphi-e_1(\sigma)$ gives
\begin{equation} \label{eq. BWaspectWeyl}
    \delta_\sigma\overline{\mathcal M}=\sigma\overline{\mathcal M}+2\mathrm{e}^{2(\beta-\psi)}\beta'\sigma' \, , \qquad \delta_\sigma\overline{\mathcal N}=\sigma\overline{\mathcal N} \, .
\end{equation}

\subsubsection*{Composite boundary connections}

To compare with the intrinsic anomaly classification, we choose the torsion-free representative with $A_{\mathrm{BW}}(e_1)=\omega_{\mathrm{BW}}(e_1)=0$. The torsion conditions~\eqref{cl_torsionless} then fix
\begin{equation} \label{eq. BWtorsionfreeconnections}
    A_{\mathrm{BW}}=-\theta e^0=-\mathcal K\,du \, , \qquad \omega_{\mathrm{BW}}=\varphi e^0=2\mathrm{e}^{2\beta-\psi}\beta'\,du \, .
\end{equation}
The corresponding Weyl and boost curvatures are
\begin{equation} \label{eq. BWconnectioncurvatures}
    F_{\mathrm{BW}}=dA_{\mathrm{BW}}=(e_1+\varphi)\theta\,\vol \, , \qquad R_{\mathrm{BW}}=d\omega_{\mathrm{BW}}=-(e_1+\varphi)\varphi\,\vol \, .
\end{equation}
The scalar $\mathcal F$ in the evolution equations~\eqref{eq. BWevolution} is computed from the Weyl one-form $A=A_{\mathrm{BW}}-\varphi e^1$ that enters the metric~\eqref{eq. ds2-covBondi}.

When gauging the conformal Carroll algebra, preserving $A_{\mathrm{BW}}(e_1)=\omega_{\mathrm{BW}}(e_1)=0$ fixes the special conformal parameters $Z^0=-(e_1+\varphi)\lambda_\xi$ and $Z^1=e_1(\sigma)-\theta\lambda_\xi$, as in~\eqref{eq. appBWcompensators}. Both are functions of $(u,\phi)$. Substituting them into~\eqref{transforgaugeconnectionsgauging} gives
\begin{subequations} \label{eq. BWconnectionvariations}
    \begin{align}
        \delta_{\mathrm{BW}} A_{\mathrm{BW}} &= \mathcal L_\xi A_{\mathrm{BW}}+e_0(\sigma)e^0+\theta\lambda_\xi e^1 \, ,
        \\
        \delta_{\mathrm{BW}}\omega_{\mathrm{BW}} &= \mathcal L_\xi\omega_{\mathrm{BW}}+\left[(e_0+\theta)\lambda_\xi-e_1(\sigma)\right]e^0-\varphi\lambda_\xi e^1 \, .
    \end{align}
\end{subequations}
The curvature variations are $\delta_{\mathrm{BW}}F_{\mathrm{BW}}=\mathcal L_\xi F_{\mathrm{BW}}-d(Z^1e^1)$ and $\delta_{\mathrm{BW}}R_{\mathrm{BW}}=\mathcal L_\xi R_{\mathrm{BW}}+d(Z^0e^1-Z^1e^0)$. 

Evaluating the Weyl representative of the mixed Weyl--Carroll class~\eqref{equivalent_anomaly} on these sources gives the trace contribution
\begin{equation} \label{eq. BWanomalyrepresentative}
    \Delta^{1,\,\mathrm{BW}}_{2\,(a_3)} := \hat\sigma R_{\mathrm{BW}} = -\hat\sigma(e_1+\varphi)\varphi\,\vol \, .
\end{equation}
The trace Ward identity in subsection~\ref{section_holo_renormalization} fixes its coefficient. The Ward identity for boundary diffeomorphisms in the same prescription also receives a contribution from the compensating boost~\eqref{eq. BWcompensatingboost}.

\subsection{Renormalization and Ward identities} \label{section_holo_renormalization}

We take the renormalization prescriptions for both gauges from the literature and use them to extract the Ward identities at null infinity. In covariant Newman--Unti gauge, we adopt the Carrollian prescription of~\cite{Campoleoni:2022wmf}, which already gives the boost anomaly. In Bondi--Weyl gauge, we use the flat limit of the $\alpha=1$ boundary action together with the corner prescription of~\cite{Geiller:2021vpg}. We express their finite source responses in common coframe conventions to identify the anomalous terms in each gauge and match them to the intrinsic mixed Weyl--Carroll class.

Indeed, allowing the boundary Carrollian sources to vary produces radial divergences in the bare presymplectic potential. It is well known that, in AdS/CFT, local boundary counterterms render the on-shell action finite, and variation with respect to the sources gives the renormalized one-point functions~\cite{deHaro:2000vlm,Ciambelli:2019bzz,Alessio:2020ioh}. In AdS$_3$, the logarithmic divergence fixes the Weyl anomaly~\cite{Henningson:1998gx}. At null infinity, boundary and corner terms implement the radial subtraction in the prescriptions used here. Their role in the covariant phase space and in asymptotic renormalization has been studied in~\cite{Freidel:2019ohg,Flanagan:2019vbl,Chandrasekaran:2021vyu,Campoleoni:2023eqp,Ciambelli:2023ott,Capone:2023roc,McNees:2023tus,Riello:2024uvs,McNees:2024iyu,Delfante:2024npo,Delfante:2025lxn}. See also~\cite{Campoleoni:2025bhn,Ammon:2025jmy,Hartong:2025jpp,Krishna:2026sba} for recent work on renormalized actions and boundary responses in flat space. Under the semiclassical identification of the renormalized on-shell action with the boundary generating functional, its finite variation under residual symmetries determines the anomalous Ward identities of the dual theory.

We normalize the Einstein--Hilbert action as
\begin{equation} \label{eq. EHnormalization}
    S_{\mathrm{EH}}=\frac{1}{16\pi G}\int_M \mathcal R[g]\,\mathrm{vol}_M \, .
\end{equation}
On shell, $\delta L_{\mathrm{EH}}\approx d\Theta_{\mathrm{EH}}$. The prescriptions below use the ambiguities~\cite{Lee:1990nz,Iyer:1994ys}
\begin{equation} \label{eq. IWambiguities}
    \Theta_{\mathrm{EH}}\longrightarrow\Theta_{\mathrm{EH}}+\delta B+dC \, ,
\end{equation}
where $B$ is a boundary two-form and $C$ is a corner one-form linear in the field variations. The finite part of $B$ enters the definition of the local currents. A finite local term built from the sources shifts the anomaly representative by its symmetry variation. The corner term can affect the presymplectic form and the surface charges~\cite{Baulieu:2024rfp} on a cut $C_u$, the circle of constant $u$ on $\mathscr I^+$. For the local Ward identities, we take variations of compact support in $u$ and use periodicity in $\phi$. We write $\doteq$ for equality of pullbacks modulo tangential exact forms and use $\vol=e^0\wedge e^1=\mathcal D\,du\wedge d\phi$ as in \eqref{dual_volume_form}.

A finite potential of the form $(\mathcal J_M^a\delta e^M_a)\vol$ defines the currents conjugate to the coframe. The mixed stress tensor, its boost contraction and the diffeomorphism Ward operator are then
\begin{equation} \label{eq. NUstress}
    \begin{aligned}
        T^a{}_b &:= \mathcal J_M^a e^M_b \, ,\\
        \mathcal B[T] &:= e^1_a T^a{}_b e_0^b = e^1(\mathcal J_0) \, ,\\
        \mathcal W_b[\mathcal J] &:= \mathcal D^{-1}\partial_a(\mathcal D T^a{}_b)-\mathcal J_M^a\partial_b e^M_a \, .
    \end{aligned}
\end{equation}
Substituting the coframe transformation~\eqref{eq. covNUdyadvariation} and integrating the Lie derivative by parts gives the variation of the renormalized on-shell action
\begin{equation} \label{eq. coframeWardresponse}
    \delta_{(\xi,\sigma,\lambda)}S=-\int_{\mathscr I^+}\left(\xi^b\mathcal W_b[\mathcal J]+\sigma T^a{}_a+\lambda\mathcal B[T]\right)\vol \, .
\end{equation}

\subsubsection*{Covariant Newman--Unti prescription}

We use the finite Carrollian presymplectic potential of~\cite{Campoleoni:2022wmf} and recall the main results. On the Ricci-flat metric~\eqref{eq. ds2-covBondi}, the boundary and corner terms realizing this prescription in the conventions of \eqref{eq. IWambiguities} can be written as
\begin{subequations} \label{eq. NUcounterterms}
    \begin{align}
        B_{\mathrm{CNU}} &= \left(\frac{r\theta}{8\pi G}-\frac{M}{2}\right)\vol \, ,\\
        C_{\mathrm{CNU}} &= \frac{r}{16\pi G}\,\iota_{\delta e_0}\vol+\frac{1}{16\pi G}\,\iota_{\varphi\delta e_1-(\delta\varphi)e_1}\vol \, .
    \end{align}
\end{subequations}
The contractions in $C_{\mathrm{CNU}}$ involve variations of the dual frame vectors. The terms linear in $r$ cancel the divergence of the pullback of $\Theta_{\mathrm{EH}}$. The vacuum Einstein--Hilbert Lagrangian vanishes on shell at $\Lambda=0$, so the finite contribution at $\mathscr I^+$ is
\begin{equation} \label{eq. NUonshellaction}
    S_{\mathrm{CNU}}\approx-\frac12\int_{\mathscr I^+}M\,\vol \, ,
\end{equation}
up to contributions on the cuts. 

In our coframe conventions the finite potential and currents read
\begin{equation} \label{eq. NUpotential}
    \Theta_{\mathrm{CNU}}=\left(\mathcal J_0^a\delta e^0_a+\mathcal J_1^a\delta e^1_a\right)\vol \, ,
\end{equation}
with\footnote{In terms of the conformal Carroll connection~\eqref{eq. appNUkappamatrix} which gauges the special conformal transformations, this reads
\begin{equation} \label{eq. NUcurrentsCS}
    \mathcal J_M=-\frac{1}{8\pi G}\kappa^N{}_M e_N \quad (\text{in the gauge } \omega=0) \, .
\end{equation}
}
\begin{equation} \label{eq. NUcurrents}
    \mathcal J_0=-\frac M2 e_0-\frac{\mathcal F}{8\pi G}e_1 \, , \qquad \mathcal J_1=-\frac J2 e_0+\frac M2 e_1 \, .
\end{equation}
This prescription also gives a finite, generically nonzero Carroll boost charge.

\subsubsection*{Covariant Newman--Unti Ward identities}

The currents~\eqref{eq. NUcurrents} give the Weyl and boost Ward identities through the trace and the boost contraction of the stress tensor,
\begin{equation} \label{eq. NUalgebraicWard}
    T^a{}_a=0 \, , \qquad \mathcal B[T]=-\frac{\mathcal F}{8\pi G} \, .
\end{equation}
The diffeomorphism Ward operator projected onto the dual frame reads
\begin{subequations} \label{eq. NUdiffWard}
    \begin{align}
        \mathcal W_b[\mathcal J]e_0^b &= -\frac12(e_0+2\theta)M-\frac{1}{8\pi G}(e_1+2\varphi)\mathcal F \approx 0 \, ,\\
        \mathcal W_b[\mathcal J]e_1^b &= -\frac12(e_0+2\theta)J+\frac12(e_1+2\varphi)M \approx 0 \, .
    \end{align}
\end{subequations}
Here we used $\mathrm{div}_{\vol}e_0=\theta$ and $\mathrm{div}_{\vol}e_1=\varphi$. Both projections vanish by the Einstein equations~\eqref{eq. add-eoms}. 

The local Ward response \eqref{eq. coframeWardresponse} thus reduces to
\begin{equation} \label{eq. NUactionanomaly}
    \delta_{(\xi,\sigma,\lambda)}S_{\mathrm{CNU}}=\frac{1}{8\pi G}\int_{\mathscr I^+}\lambda\mathcal F\,\vol=-\frac{1}{8\pi G}\int_{\mathscr I^+}\lambda F \, .
\end{equation}
This is the holographic computation of the mixed Weyl--Carroll anomaly. It coincides with the Carroll boost representative \eqref{equivalent_anomaly} identified in our intrinsic boundary classification. In subsection~\ref{section_holo_matching}, we will use the normalization in \eqref{eq. NUactionanomaly} to determine the corresponding anomaly coefficient.

\subsubsection*{Bondi--Weyl prescription}

The boundary sources in Bondi--Weyl gauge are $\beta,\psi,U$ in~\eqref{eq. BWframe}. We adopt the $\alpha=1$ boundary action of \cite{Geiller:2021vpg}. Their construction involves temporarily reinstating the cosmological constant $\Lambda=-1/\ell^2$, for which $\mathcal R[g]$ in \eqref{eq. EHnormalization} is replaced by $\mathcal R[g]+2/\ell^2$, then taking $\Lambda \to 0$. On the timelike cutoff $r=r_c$, let $\gamma_{ab}$ be the induced metric and $D_a$ its Levi-Civita derivative. The future-directed unit vector tangent to the cutoff and orthogonal to its constant-$u$ cuts is
\begin{equation} \label{eq. BWunitvector}
    v^a\partial_a=\frac{\sqrt{g_{\phi\phi}}}{\sqrt{-\det\gamma}}\left(\partial_u+\mathcal U\partial_\phi\right) \, , \qquad \gamma_{ab}v^av^b=-1 \, .
\end{equation}
Let $\mathrm{vol}_{\gamma}:=\sqrt{-\det\gamma}\,du\wedge d\phi$ be the induced volume form on the cutoff $r=r_c$. In the notation of~\eqref{eq. IWambiguities}, the $\alpha=1$ prescription gives
\begin{equation} \label{eq. BWboundaryaction}
    B_{\mathrm{BW}}=\frac{1}{8\pi G}\left[-D_av^a+\frac{1}{\ell}+\frac{\ell}{2}(D_av^a)^2\right]\mathrm{vol}_{\gamma} \, , \qquad S_{\partial}^{\mathrm{BW}}=\int_{r=r_c}B_{\mathrm{BW}} \, .
\end{equation}
Similarly, the corner one-form on a constant-$u$ cut at $r=r_c$ is
\begin{equation} \label{eq. BWcorner}
    \left.C_{\mathrm{BW}}\right|_{r_c,u}=-\frac{\mathrm e^\psi}{8\pi G}(r_c-\mathcal H)\delta\beta\,d\phi \, .
\end{equation}
This is the choice $c_1=1$, $c_2=0$ of~\cite{Geiller:2021vpg}. The term linear in $r_c$ removes the corner divergence and the finite term proportional to $\mathcal H$ enters the integrable charges. In their integrable slicing, $\mathcal H$ pairs with the Weyl parameter and $\mathrm e^\psi$ with the radial-translation parameter. The Weyl charge is then finite and generically nonzero.

Combining the bulk and boundary contributions in \cite{Geiller:2021vpg} cancels the radial divergences modulo tangential total derivatives. We remove the cutoff at fixed $\ell$ and take the flat limit of the finite action. The resulting contribution at null infinity is
\begin{equation} \label{eq. BWonshellaction}
    S_{\mathrm{BW}}\approx-\frac{1}{8\pi G}\int_{\mathscr I^+}du\,d\phi\,\mathrm e^\psi\left[\overline{\mathcal M}+2\mathrm e^{2(\beta-\psi)}\mathcal Q\right] \, ,
\end{equation}
where
\begin{equation} \label{eq. BWQ}
    \mathcal Q:=\beta''+2(\beta')^2-\beta'\psi' \, .
\end{equation}

To extract the finite source response from this prescription, we compare the two potentials using the radial shift and the aspect dictionary~\eqref{eq. BWshiftedaspects}--\eqref{eq. BWmomentadictionary}. On the Ricci-flat solution space, $L_{\mathrm{EH}}\approx0$ and $d\Theta_{\mathrm{EH}}\approx0$ for variations tangent to that space. The pullbacks of $\Theta_{\mathrm{EH}}$ to the two radial cutoffs thus agree modulo a tangential exact form. The radial diffeomorphism induced by varying the field-dependent shift also contributes an exact form, by the on-shell Noether identity. To compare the finite boundary terms, we use
\begin{equation} \label{eq. BWcurvatureQ}
    e_1(\varphi)+\varphi^2=2\mathrm e^{-2\psi}\mathcal Q \, , \qquad \bigl[e_1(\varphi)+\varphi^2\bigr]\vol=d(\varphi\,\iota_{e_1}\vol) \, .
\end{equation}
Equations~\eqref{eq. NUonshellaction}, \eqref{eq. BWmomentadictionary} and \eqref{eq. BWonshellaction} then give
\begin{equation} \label{eq. actionrelation}
    S_{\mathrm{BW}}\approx\left.S_{\mathrm{CNU}}\right|_{e^0_\phi=0}+Z_{\mathrm{fin}} \, , \qquad Z_{\mathrm{fin}}:=\frac{1}{16\pi G}\int_{\mathscr I^+}\varphi^2\vol \, .
\end{equation}
The functional $Z_{\mathrm{fin}}$ thus records the finite difference between the two prescriptions. 

Define $\tilde\Theta:=\Theta_{\mathrm{CNU}}+\delta(\varphi^2\vol/(16\pi G))$ on general coframes. Restricting to $e^0_\phi=\delta e^0_\phi=0$ and integrating by parts on $\mathscr I^+$ gives
\begin{equation} \label{eq. BWpotential}
    \Theta_{\mathrm{BW}}\doteq\frac{\mathrm e^\psi}{8\pi G}\left[-2\left(\overline{\mathcal M}+2\mathrm e^{2(\beta-\psi)}\mathcal Q\right)\delta\beta+\overline{\mathcal M}\,\delta\psi+\overline{\mathcal N}\,\delta U\right]du\wedge d\phi \, .
\end{equation}
The local Dirichlet variational principle fixes $\beta$, $\psi$ and $U$. For arbitrary $\delta\mathcal H$, the potential~\eqref{eq. BWpotential} then vanishes modulo terms on the endpoint cuts of the $u$-interval.

\subsubsection*{Bondi--Weyl Ward identities}

The original Bondi--Weyl analysis left the boundary stress tensor and the holographic Weyl anomaly for further study~\cite{Geiller:2021vpg}. A subsequent Chern--Simons analysis of the combined covariant Bondi--Weyl phase space found an anomalous boundary variation in a different presymplectic prescription~\cite{Delfante:2026ads}. Here we use the finite response of the $\alpha=1$ Dirichlet prescription to derive the local trace and diffeomorphism Ward identities on general Bondi--Weyl sources.

To apply the Ward formula~\eqref{eq. coframeWardresponse}, we consider arbitrary variations of the extended coframe \mbox{$\delta e^M=\chi^M{}_N e^N$}, with all four components of $\chi^M{}_N$ independent. The acceleration then varies as
\begin{equation} \label{eq. BWaccvariation}
    \delta\varphi=e_1(\chi^0{}_0)-(e_0+\theta)\chi^0{}_1-\varphi\chi^1{}_1 \, .
\end{equation}
Adding the variation of $Z_{\mathrm{fin}}$ in~\eqref{eq. actionrelation} to the covariant Newman--Unti response~\eqref{eq. NUcurrents} and integrating by parts gives the currents conjugate to the extended sources,
\begin{subequations} \label{eq. BWextendedcurrents}
    \begin{align}
        8\pi G\,\tilde{\mathcal J}_0 &= -\left(4\pi GM+e_1(\varphi)+\tfrac12\varphi^2\right)e_0+e_1(\theta)e_1 \, ,\\
        8\pi G\,\tilde{\mathcal J}_1 &= -4\pi GJ\,e_0+\left(4\pi GM-\tfrac12\varphi^2\right)e_1 \, .
    \end{align}
\end{subequations}

We now restrict to variations tangent to the Bondi--Weyl slice $e^0_\phi=0$, so that $\chi^0{}_1=0$. These variations satisfy $\delta e^0=2\delta\beta\,e^0$ and $\delta e^1=\delta\psi\,e^1-\mathrm e^{\psi-2\beta}\delta U\,e^0$. In the same coframe conventions as in~\eqref{eq. NUpotential}, the presymplectic potential~\eqref{eq. BWpotential} then takes the form
\begin{equation} \label{BW_symplectic_potential}
    \Theta_{\mathrm{BW}}\doteq
    \left(\tilde{\mathcal J}_0^a\delta e^0_a
         +\tilde{\mathcal J}_1^a\delta e^1_a\right)\vol \, .
\end{equation}
Note that the boost contraction $\mathcal B[\tilde T]$ of the stress tensor $\tilde T^a{}_b := \tilde{\mathcal J}_M^a e^M_b$ would be the response coefficient of~$\chi^0{}_1$. However, since  $\chi^0{}_1=0$ in the Bondi--Weyl gauge, it does not make sense to discuss the Carroll boost Ward identity.

In order to study the other Ward identities, we first compute the boost curvature for the torsion-free connections~\eqref{eq. BWtorsionfreeconnections}:
\begin{equation} \label{eq. BWconnections}
    R_{\mathrm{BW}}=d\omega_{\mathrm{BW}}=-\bigl[e_1(\varphi)+\varphi^2\bigr]\vol=-2\mathrm e^{-2\psi}\mathcal Q\,\vol \, .
\end{equation}
Taking the trace of $\tilde T^a{}_b$ therefore gives the Weyl Ward identity and the associated variation of the Dirichlet action,
\begin{equation} \label{eq. BWtraceanomaly}
    \begin{aligned}
        \tilde T^a{}_a &=-\frac{e_1(\varphi)+\varphi^2}{8\pi G} \, ,\\
        \delta_\sigma S_{\mathrm{BW}} &=-\int_{\mathscr I^+}\sigma\tilde T^a{}_a\,\vol=-\frac{1}{8\pi G}\int_{\mathscr I^+}\sigma R_{\mathrm{BW}} \, .
    \end{aligned}
\end{equation}
The finite action~\eqref{eq. BWonshellaction} gives the same trace response. Indeed, using~\eqref{eq. BWpureWeyl}--\eqref{eq. BWaspectWeyl} and writing $E:=\mathcal E^0_u=\mathrm e^{2\beta-\psi}$, where $\mathcal E^0_u$ is the Beltrami component of~\eqref{all_diff_anomalies} evaluated with~\eqref{eq. BWBeltramidictionary}, we obtain
\begin{equation} \label{eq. BWWeylvariation}
    \delta_\sigma S_{\mathrm{BW}}=\frac{1}{8\pi G}\int_{\mathscr I^+}du\,d\phi\,E(\sigma''-\psi'\sigma')=\frac{1}{4\pi G}\int_{\mathscr I^+}du\,d\phi\,\sigma E\mathcal Q \, .
\end{equation}
The second equality uses periodicity in $\phi$ and $E''+(E\psi')'=(2E\beta')'=2E\mathcal Q$. Since $R_{\mathrm{BW}}=-2E\mathcal Q\,du\wedge d\phi$, this is precisely~\eqref{eq. BWtraceanomaly}.

For the extension $\tilde\Theta$, the response to ordinary Lie derivatives obeys $\mathcal W_b[\tilde{\mathcal J}]\approx0$ by~\eqref{eq. NUdiffWard} and the diffeomorphism invariance of $Z_{\mathrm{fin}}$. In Bondi--Weyl gauge, however, a diffeomorphism comes with the Carroll boost $\lambda_\xi=\mathrm e^{2\beta-\psi}\partial_\phi\xi^u$ of~\eqref{eq. BWcompensatingboost}. Defining $\mathcal W_b^{\mathrm{BW}}$ by $\delta_{(\xi,0,0)}^{\mathrm{BW}}S_{\mathrm{BW}}=-\int_{\mathscr I^+}\xi^b\mathcal W_b^{\mathrm{BW}}\vol$, substituting $\lambda_\xi$ into~\eqref{eq. coframeWardresponse} and integrating by parts gives the diffeomorphism Ward identities
\begin{equation} \label{eq. BWdiffWard}
    \begin{aligned}
        \mathcal W_b^{\mathrm{BW}} &= \mathcal W_b[\tilde{\mathcal J}]-\frac{\delta_b^u}{\mathcal D}\partial_\phi\!\left(\mathrm e^{4\beta}\mathcal B[\tilde T]\right) \approx - \frac{\delta^u_b}{8\pi G \mathcal D} \partial_\phi\!\left(\mathrm e^{4\beta}e_1(\theta)\right) \,.
    \end{aligned}
\end{equation}
The compensating boost thus produces an anomalous term in the temporal component.  A shift of $\tilde{\mathcal J}_0$ along~$e_1$ changes the two terms on the first line by opposite amounts, so $\mathcal W_b^{\mathrm{BW}}$ depends only on the response on the slice. Since a radial translation leaves $\beta,\psi,U$ invariant, $\delta^{\mathrm{BW}}_{(0,0,k)}S_{\mathrm{BW}}=0$ locally by~\eqref{eq. BWpotential}, and the trace and diffeomorphism Ward identities combine into
\begin{equation} \label{eq. BWcompleteanomaly}
    \delta^{\mathrm{BW}}_{(\xi,\sigma,k)}S_{\mathrm{BW}}=-\frac{1}{8\pi G}\int_{\mathscr I^+}\bigl(\sigma R_{\mathrm{BW}}+\lambda_\xi e_1(\theta)\vol\bigr) \, .
\end{equation}

\subsection{Change of anomaly representative} \label{section_change_representative}

The two prescriptions realize the anomaly of the dual theory in different Ward identities. With $\mathcal A:=-\delta S_{\mathrm{ren}}$, the responses~\eqref{eq. NUactionanomaly} and~\eqref{eq. BWcompleteanomaly} read
\begin{equation} \label{eq. twoanomalies}
    \mathcal A_{\mathrm{CNU}}=\frac{1}{8\pi G}\int_{\mathscr I^+}\lambda F \, , \qquad
    \mathcal A_{\mathrm{BW}}=\frac{1}{8\pi G}\int_{\mathscr I^+}\Bigl(\sigma R_{\mathrm{BW}}+\lambda_\xi\,e_1(\theta)\,\vol\Bigr) \, .
\end{equation}
In the intrinsic boundary analysis, the mixed class admits boost, Weyl and diffeomorphism representatives, related by the Bardeen--Zumino term~\eqref{BZ_ct}~\cite{Bardeen:1984pm} and by the non-covariant transgression~\eqref{mixed_spatial_temp_anomaly_1}. In the bulk, however, the connections are composite, with $\omega$ pure gauge under special conformal transformations rather than an independent source, and the Bondi--Weyl gauge which fixes the Carroll boosts. We first explain how the latter accounts for the form of $\mathcal A_{\mathrm{BW}}$, and then determine which representatives can be reached through local counterterms.

Throughout this subsection, we introduce
\begin{equation}
    \delta:=\delta_{(\xi,\sigma,\lambda)} \, , \qquad \delta_{\mathrm{red}}:=\delta_{(\xi,\sigma, \lambda_\xi)} \, .
\end{equation}
They denote the boundary transformations associated with $\mathcal G$ and $\mathcal G_{\mathrm{red}}$, respectively.\footnote{In this sense, when replacing the symmetry parameters by their corresponding ghosts, $\delta$ is equivalent to the BRST operator intrinsically constructed at $\mathscr I^+$ in Section~\ref{section_intrinsic}.} In particular, $\delta$ coincides with the boundary action of the residual symmetries \eqref{eq. covNUresidual} in the covariant Newman--Unti gauge, and $\delta_{\mathrm{red}}$ with the boundary action of the residual transformations \eqref{eq. BWsourcetransformations} of the Bondi--Weyl gauge. We emphasize that they differ from the previously considered transformations since here we do not consider them as extended into the bulk. That is the reason why $\delta_{\mathrm{red}}$ does not depend on the bulk radial translations $k$.

\subsubsection*{Structure of the Bondi--Weyl anomaly}

Starting from a general coframe, a transformation of $\mathcal G$ preserves the slice $e^0_\phi=0$ only if $\lambda=\lambda_\xi$, as in~\eqref{eq. BWcompensatingboost}. The relation~\eqref{eq. actionrelation} between the two renormalized actions then gives
\begin{equation} \label{eq. BWNUrelation}
    \mathcal A_{\mathrm{BW}}[\xi,\sigma]
    =\bigl(\mathcal A_{\mathrm{CNU}}-\delta Z_{\mathrm{fin}}\bigr)[\xi,\sigma,\lambda=\lambda_\xi]\Big|_{e^0_\phi=0} \, ,
\end{equation}
where, on general coframes, $Z_{\mathrm{fin}}$ is diffeomorphism invariant and
\begin{equation} \label{eq. finiteBZvariation}
    \delta_\sigma Z_{\mathrm{fin}} = -\frac{1}{8\pi G}\int_{\mathscr I^+}\sigma R_{\mathrm{BW}} \, ,\qquad
    \delta_\lambda Z_{\mathrm{fin}} = -\frac{1}{8\pi G}\int_{\mathscr I^+}\lambda\, e_0(\varphi)\vol \, .
\end{equation}
The Bondi--Weyl anomaly is therefore the restriction to $\mathcal G_{\mathrm{red}}$ of the following representative of the mixed class of $\mathcal G$:
\begin{equation} \label{eq. extendedBWanomaly}
    \tilde{\mathcal A}:=\mathcal A_{\mathrm{CNU}}-\delta Z_{\mathrm{fin}}
    =\frac{1}{8\pi G}\int_{\mathscr I^+}\Bigl(\sigma R_{\mathrm{BW}}+\lambda\,e_1(\theta)\,\vol\Bigr) \, .
\end{equation}
This accounts for its structure without further computation. Its coefficient is the same $1/(8\pi G)$, and it is automatically consistent, since $\tilde{\mathcal A}$ is consistent under $\mathcal G$ and the compensated transformations preserve the slice.\footnote{Since $\lambda_\xi$ is Weyl invariant, $\delta_\sigma\int\lambda_\xi e_1(\theta)\vol=\int\lambda_\xi\bigl[\theta\,e_1(\sigma)-e_1e_0(\sigma)\bigr]\vol$, which is generically non-zero. The corresponding variation of $R_{\mathrm{BW}}$ under compensated diffeomorphisms, beyond the Lie derivative, is $d(Z^0e^1-Z^1e^0)$ with $Z^0=-(e_1+\varphi)\lambda_\xi$ and $Z^1=-\theta\lambda_\xi$, as in~\eqref{eq. BWconnectionvariations}. After integration by parts, the two contributions differ by $\int(e_1+\varphi)\bigl(\lambda_\xi e_0(\sigma)\bigr)\vol=0$.} The term $\lambda_\xi e_1(\theta)\vol$, which sources the temporal diffeomorphism Ward identity~\eqref{eq. BWdiffWard}, is simply the image of the boost part of $\tilde{\mathcal A}$ once boosts are tied to diffeomorphisms.

In particular, as already noted below \eqref{BW_symplectic_potential}, the Bondi--Weyl gauge contains no independent boost Ward identity, and it is not meaningful to speak of a boost anomaly there. The boost contraction of the stress tensor depends on how the slice is extended to general coframes. Two extensions differ by a functional vanishing at $e^0_\phi=0$, and $S_{\mathrm{CNU}}+Z_{\mathrm{fin}}$ is one of them.

\subsubsection*{Moving the anomaly into diffeomorphisms}

Within $\mathcal G_{\mathrm{red}}$, the boost representative restricted to the slice is already a diffeomorphism anomaly, since $\lambda_\xi$ is fixed by $\xi$ and the sources. Adding $\delta_{\mathrm{red}}Z_{\mathrm{fin}}$ to $\mathcal A_{\mathrm{BW}}$ removes the trace anomaly and, by~\eqref{eq. BWNUrelation}, leaves this restricted boost representative. Explicitly, we find
\begin{equation} \label{eq. BWboostonslice}
    \mathcal A_{\mathrm{BW}}+\delta_{\mathrm{red}}Z_{\mathrm{fin}}=\frac{1}{8\pi G}\int_{\mathscr I^+}du\,d\phi\,Ef'\bigl[U''-\partial_\phi((\partial_u + U \partial_\phi)\ln E)\bigr] \, .
\end{equation}
The Weyl-invariant counterterm
\begin{equation} \label{eq. Zdiff}
    \begin{aligned}
        Z_{\mathrm{diff}}&=-\frac{1}{16\pi G}\int_{\mathscr I^+}du\,d\phi\,\frac{(E')^2}{E} \, ,\\
        \delta Z_{\mathrm{diff}}&=\frac{1}{8\pi G}\int_{\mathscr I^+}du\,d\phi\,\Bigl[(\ln E)''+\frac12\bigl((\ln E)'\bigr)^2\Bigr]\delta E \, ,
    \end{aligned}
\end{equation}
then brings this density to the Beltrami form of subsection~\ref{section_diff_anomalies}. 
Indeed, collecting the coefficients of $f$ and $g$ modulo total derivatives gives
\begin{equation} \label{eq. BWdiffrepresentative}
    \mathcal A_{\mathrm{BW}}+\delta_{\mathrm{red}}\bigl(Z_{\mathrm{fin}}+Z_{\mathrm{diff}}\bigr)=\frac{1}{8\pi G}\int_{\mathscr I^+}du\,d\phi\,\bigl[(g-Uf)E'''-EfU'''\bigr] \, .
\end{equation}
This is the mixed diffeomorphism representative in~\eqref{all_diff_anomalies} at $\xi^u=f$, $\xi^\phi=g$, $\kappa=0$, $\mu=-U$, with the same coefficient $1/(8\pi G)$.

As expected from subsection~\ref{section_diff_anomalies}, $Z_{\mathrm{diff}}$ depends on the coordinate component $\mathcal E^0_u$ and is not diffeomorphism covariant. For $S_{\mathrm{diff}}:=S_{\mathrm{BW}}-Z_{\mathrm{fin}}-Z_{\mathrm{diff}}$, with the associated stress tensor denoted as $T^a{}_b$, and $\mathcal W^{\mathrm{diff}}_b$ defined as in~\eqref{eq. BWdiffWard}, the trace anomaly disappears and both diffeomorphism Ward identities become anomalous,
\begin{equation} \label{eq. diffWard}
    T^a{}_a=0 \, , \qquad
    \mathcal W^{\mathrm{diff}}_\phi\approx\frac{\partial_\phi^3E}{8\pi G\,\mathcal D} \, , \qquad
    \mathcal W^{\mathrm{diff}}_u+U\,\mathcal W^{\mathrm{diff}}_\phi\approx-\frac{E\,\partial_\phi^3U}{8\pi G\,\mathcal D} \, .
\end{equation}
They are sourced by $\partial_\phi^3\mathcal E^0_u$ and $\mathcal E^0_u\,\partial_\phi^3\mu$, in close analogy with the holomorphic Ward identity of two-dimensional conformal field theory, sourced by $\partial^3\mu$ (see Appendix~\ref{appendix_riemann}).

\subsubsection*{Moving the anomaly into the trace: a flat-space obstruction}

We now ask whether the anomaly obtained in either covariant Newman--Unti or Bondi--Weyl gauge can be moved entirely into the trace Ward identity. In Bondi--Weyl gauge, Carroll boosts are constrained by the diffeomorphisms, making the intrinsic exchange
between $\hat\lambda F$ and $\hat\sigma R$ through
the Bardeen--Zumino counterterm~\eqref{BZ_ct} less
direct. In covariant Newman--Unti gauge, for which
Carroll boosts remain independent, therefore provides
the natural starting point for attempting this
exchange. We will nevertheless show that it fails
in both gauges. In the covariant Newman--Unti case,  we trace this failure to an
obstruction inherent to the flat-space setting.

In covariant Newman--Unti gauge, the question is whether the boost anomaly can be moved entirely into the trace by a local counterterm, as in AdS$_3$~\cite{Campoleoni:2022wmf}. Suppose that it is the case, namely that 
\begin{equation}
    \mathcal A_{\mathrm{CNU}}-\delta Z=\int\sigma X\vol
\end{equation}
on general coframes, for some local functional $Z$, polynomial in derivatives but not necessarily covariant. The Wess--Zumino consistency conditions then constrain $X$. 

Since Weyl rescalings commute with boosts, one of these conditions implies $\delta_\lambda(X\vol)=0$, and since $\vol$ is boost-invariant, $\delta_\lambda X = 0$. Likewise, the absence of a diffeomorphism component in the would-be anomaly requires $X\vol$ to transform by Lie derivatives, so $X$ is a diffeomorphism-covariant scalar. The Weyl-weight argument of Appendix~\ref{Appendix_exhaustive} only uses the Weyl weights of the fields and applies here as well, so only the part of $X$ of Weyl weight two can contribute non-trivially. Since the connections are composite, such a scalar is a combination of $\theta^2$, $\varphi^2$, $\theta\varphi$, $e_M(\theta)$ and $e_M(\varphi)$. Under boosts,
\begin{equation} \label{boost_BW_transf}
    \delta_\lambda\theta=0 \, ,\qquad \delta_\lambda\varphi=(e_0+\theta)\lambda \, ,\qquad
    \delta_\lambda e_0=0 \, ,\qquad \delta_\lambda e_1=\lambda e_0 \, .
\end{equation}
The structures $e_1\left(e_0(\lambda)\right)$, $e_0^2(\lambda)$, $\varphi\,e_0(\lambda)$ and $\theta\,e_0(\lambda)$ produced by $e_1(\varphi)$, $e_0(\varphi)$, $\varphi^2$ and $\theta\varphi$ cannot cancel against each other, after which the term $\lambda\,e_0(\theta)$ produced by $e_1(\theta)$ is left alone. Boost invariance thus leaves \mbox{$X=c_1\,e_0(\theta)+c_2\,\theta^2$}. Wess--Zumino consistency between two Weyl rescalings then gives
\begin{equation} \label{eq. pureWeylWZ}
    \int_{\mathscr I^+}\bigl(\sigma_2\,\delta_{\sigma_1}-\sigma_1\,\delta_{\sigma_2}\bigr)(X\vol)=2(c_1-c_2)\int_{\mathscr I^+}\theta\bigl(\sigma_2\,e_0(\sigma_1)-\sigma_1\,e_0(\sigma_2)\bigr)\vol=0 \, ,
\end{equation}
so that $c_2=c_1$, and the resulting anomaly is trivial,
\begin{equation} \label{eq. trivialWeyl}
    \int_{\mathscr I^+}\sigma\bigl[e_0(\theta)+\theta^2\bigr]\vol=\delta_\sigma\Bigl(\frac12\int_{\mathscr I^+}\theta^2\vol\Bigr) \, , \qquad \bigl[e_0(\theta)+\theta^2\bigr]\vol=d(\theta e^1) \, .
\end{equation}
Since the mixed class is non-trivial, no local counterterm, covariant or not, moves the boost anomaly of covariant Newman--Unti gauge entirely into the trace.

A trace-only representative of $\mathcal A_{\mathrm{BW}}$ would  require the same boost-invariant Weyl-covariant scalar $X$.
Indeed, it cannot depend on $\mathcal H$, since radial translations shift it by an arbitrary function and are not anomalous. Moreover, the slice variables are in one-to-one correspondence with the boost-invariant pair $(e_0,e^1)$ in \eqref{eq. BWframe}, on which compensated diffeomorphisms act by Lie derivatives.
This leaves only the $X$ considered above.
Therefore the same argument applies to $\mathcal G_{\mathrm{red}}$. This establishes that the Bondi--Weyl anomaly also cannot be moved entirely into the trace Ward identity.

We now give a complementary explanation of the
obstruction in covariant Newman--Unti gauge.
When the boost and Weyl connections are independent,
the intrinsic Bardeen--Zumino counterterm
\begin{equation}
\label{eq. fullBZterm}
    Z_{\mathrm{BZ}}
    =
    -\frac{1}{8\pi G}
    \int_{\mathscr I^+}\omega\wedge A
    \, ,
    \qquad
    \delta Z_{\mathrm{BZ}}
    =
    \frac{1}{8\pi G}
    \int_{\mathscr I^+}
    \bigl(\lambda F-\sigma R\bigr)
    \,
\end{equation}
exchanges the boost and Weyl representatives.
In the covariant Newman--Unti prescription, however,
the connections are composite and
$\omega_{\mathrm{CNU}}=0$. The counterterm therefore
vanishes identically, so this exchange cannot be
implemented while remaining in the same gauge.
The natural next step is thus to perform the finite special
conformal transformation \eqref{eq. appfiniteK} that takes the vanishing
boost connection in covariant Newman--Unti gauge
to the expression it would have in Bondi--Weyl gauge.
This allows for a nonvanishing Bardeen--Zumino
counterterm, now expressed in terms of the
non-holonomy coefficients $(\vp,\theta)$.
Nevertheless, even allowing this change of gauge
does not suffice to move the anomaly entirely
into the trace Ward identity. As we will show,
the remaining obstruction arises because the
expansion $\theta$ is invariant under Carroll boosts.

The above situation is specific to the flat-space setting. Indeed, it differs from AdS$_3$, where the
connections are also composite but nonvanishing
and depend on the non-holonomy coefficients,
both of which transform under Lorentz boosts.
The Lorentz-anomalous and Weyl-anomalous
prescriptions are then related within the same
covariant Bondi gauge by a finite boundary
term~\cite{Campoleoni:2022wmf}.
Only the Lorentz-anomalous prescription, however,
admits a smooth flat limit, which already hinted
at the obstruction encountered here.
We now examine this comparison in detail.

Using the usual Fefferman--Graham gauge in the bulk, the boundary Weyl connection vanishes. For the boundary metric $g_\ell=-\ell^{-2}(e^0)^2+(e^1)^2$, with orthonormal coframe $(e^0/\ell,e^1)$, the torsion-free Lorentz connection $\Omega_\ell$, defined by $d(e^0/\ell)+\Omega_\ell\wedge e^1=0$ and $de^1+\Omega_\ell\wedge e^0/\ell=0$, satisfies
\begin{equation} \label{eq. Lorentzconnection}
    \ell\,\Omega_\ell=\omega_{\mathrm{BW}}+\ell^2\theta\,e^1 \, , \qquad \ell\,d\Omega_\ell=R_{\mathrm{BW}}+\ell^2 d(\theta e^1) \, .
\end{equation}
The rescaled Lorentz boost $\delta_\lambda e^0=-\lambda e^1$, $\delta_\lambda e^1=-\ell^{-2}\lambda e^0$ shifts $\ell\,\Omega_\ell$ by $d\lambda$ and gives
\begin{equation} \label{eq. contractedLorentz}
    \delta_\lambda\varphi=(e_0+\theta)\lambda \, , \qquad \delta_\lambda\theta=\ell^{-2}(e_1+\varphi)\lambda \, ,
\end{equation}
so that, unlike in the strict Carrollian case, $\theta$ transforms with a contribution that vanishes in the $\ell \to \infty$ limit. In particular, the boost-invariance argument below \eqref{boost_BW_transf}  no longer restricts $X$ to $c_1e_0(\theta)+c_2\theta^2$: the Lorentz-invariant density $\ell\,d\Omega_\ell$ is available. 

Modulo tangential total derivatives, the boundary term relating the Lorentz-anomalous to the Weyl-anomalous prescription is
\begin{equation} \label{eq. relativisticBZlimit}
    Z_\ell := \frac{1}{16\pi G}\int\bigl(\varphi^2-\ell^2\theta^2\bigr)\vol \, ,
\end{equation}
whose variations are, for any $\ell$,
\begin{equation} \label{eq. singularBZvariation}
    \delta_\lambda Z_\ell=-\frac{1}{8\pi G}\int\lambda\mathcal F\,\vol \, , \qquad
    \delta_\sigma Z_\ell=-\frac{1}{8\pi G}\int\sigma\,\ell\,d\Omega_\ell \, .
\end{equation}
Thus, $Z_\ell$ is the composite Bardeen--Zumino term of AdS$_3$: it trades the boost representative for the Weyl representative $\frac{1}{8\pi G}\int\sigma\,\ell\,d\Omega_\ell$, with the Brown--Henneaux coefficient $c/(24\pi)$ in scalar-curvature conventions, since $d\Omega_\ell=\tfrac12\mathcal R[\mathbf g_\ell]\,\mathrm{vol}_{\mathbf g_\ell}$ and $c=3\ell/(2G)$. Its regular part is $Z_{\mathrm{fin}}$. This result is independent of a choice of a bulk gauge. The singular part $-\ell^2\theta^2$ has no flat limit, yet its boost variation is finite, since $\ell^2$ is compensated by the $\ell^{-2}$ in $\delta_\lambda\theta$, and supplies exactly the missing $\frac{1}{8\pi G}\int\lambda\,e_1(\theta)\vol$. The flat limit and the change of representative therefore do not commute: $\lim_{\ell\to\infty}\delta_\lambda Z_\ell$ cancels the whole boost anomaly, whereas $\delta_\lambda Z_{\mathrm{fin}}$ leaves the residual term of~\eqref{eq. extendedBWanomaly}. Correspondingly, the Weyl representative diverges through $\ell^2d(\theta e^1)$, which is the Weyl-exact density~\eqref{eq. trivialWeyl}. At $\Lambda=0$, Carroll boosts leave $\theta$ invariant. Consequently, a finite counterterm proportional to $\int\theta^2\vol$ has vanishing boost variation.

\medskip

In summary, the bulk realizes three representatives of the mixed class, all with coefficient $1/(8\pi G)$. The boost representative arises in covariant Newman--Unti gauge, where $\mathcal G$ acts with independent boosts. The Weyl representative completed by a temporal diffeomorphism term arises in Bondi--Weyl gauge, as the restriction to $\mathcal G_{\mathrm{red}}$ of $\tilde{\mathcal A}=\mathcal A_{\mathrm{CNU}}-\delta Z_{\mathrm{fin}}$. The diffeomorphism representative~\eqref{eq. BWdiffrepresentative} follows within $\mathcal G_{\mathrm{red}}$. A pure Weyl representative is not reachable in either gauge, with any local counterterm: in Bondi--Weyl gauge the boosts are fixed, and in covariant Newman--Unti gauge the connections are composite while strict Carroll boosts leave $\theta$ invariant. In AdS$_3$, by contrast, the counterterm $-\ell^2\theta^2$ supplies the missing contribution, and the exchange takes place within a single gauge, but this terms is singular in the flat limit.

A flat-space setting in which one could move between the boost, Weyl and diffeomorphism representatives within a single gauge would thus require both independent boosts and boundary data beyond the coframe, such as independent boost or Weyl connections. Indeed, the argument above excludes any construction whose sources reduce to the coframe and to fields shifted by non-anomalous transformations, such as $\mathcal H$. A covariant Bondi--Weyl construction, in the spirit of~\cite{Delfante:2026ads}, is a natural candidate for such a setting. Here, we have restricted ourselves to the Einstein gravity gauges studied in the literature, in order to understand their anomalies, and we leave this investigation for future work.

\subsection{Holographic matching of central charges} \label{section_holo_matching}

\subsubsection*{Anomaly coefficients}

We identify the bulk parameters $\sigma$ and $\lambda$ with the internal ghosts $\hat\sigma$ and $\hat\lambda$, and evaluate the intrinsic representatives on the composite connections of each gauge. Through~\eqref{eq. coframeWardresponse}, the three sets of anomalous Ward identities, \eqref{eq. NUalgebraicWard}--\eqref{eq. NUdiffWard}, \eqref{eq. BWtraceanomaly}--\eqref{eq. BWdiffWard} and~\eqref{eq. diffWard}, are equivalent to
\begin{equation} \label{eq. threeanomalies}
    \begin{gathered}
        \mathcal A_{\mathrm{CNU}}=\frac{1}{8\pi G}\int_{\mathscr I^+}\hat\lambda F \, , \qquad
        \mathcal A_{\mathrm{diff}}=\frac{1}{8\pi G}\int_{\mathscr I^+}\left.\Delta^{1,\mathrm{diff}}_{2\,(a_3)}\right|_{\mathrm{BW}} \, ,\\
        \mathcal A_{\mathrm{BW}}=\frac{1}{8\pi G}\int_{\mathscr I^+}\Bigl(\hat\sigma R_{\mathrm{BW}}+\lambda_\xi\,e_1(\theta)\,\vol\Bigr) \, .
    \end{gathered}
\end{equation}
With the normalization of~\eqref{inv_polynomial}, the general intrinsic boundary anomaly is $\int\bigl(a_1\hat\lambda R+a_2\hat\sigma F+a_3\hat\lambda F\bigr)$ up to local counterterms. The boost~\eqref{equivalent_anomaly},  diffeomorphism~\eqref{all_diff_anomalies}, and Weyl~\eqref{mixed_anomaly}  (completed on the slice by its temporal diffeomorphism contribution)
representatives all belong to the mixed class and are all holographically realized by~\eqref{eq. threeanomalies}. For each of them, the bulk computation gives $a_3=1/(8\pi G)$.

Neither of the other two boundary anomaly classes is holographically realized. Indeed, \eqref{eq. threeanomalies} contains no contribution proportional to the pure Weyl representative $\hat\sigma F$ or to its equivalent diffeomorphism representative \eqref{spatial_diff_anomaly}, which gives $a_2=0$.

The pure Carroll class requires a separate check. Its boost representative $\hat\lambda R$ and its equivalent diffeomorphism representative \eqref{all_diff_anomalies} both vanish in covariant Newman--Unti gauge, since $\omega_{\mathrm{CNU}}=0$. This gauge therefore does not constrain $a_1$, which must instead be determined from the Bondi--Weyl computation. A nonzero coefficient would contribute $\left.\Delta^{1,\mathrm{diff}}_{2\,(a_1)} \right|_{\mathrm{BW}}$ to $\mathcal A_{\mathrm{diff}}$, or a term proportional to $\lambda_\xi R_{\mathrm{BW}}$ to $\mathcal A_{\mathrm{BW}}$. The latter would descend from an unrestricted $\hat\lambda R_{\mathrm{BW}}$ contribution to the consistent completion $\tilde{\mathcal A}$ in \eqref{eq. extendedBWanomaly}, defined for the full background symmetry group $\mathcal G$. Neither contribution is present in the bulk result, and thus $a_1=0$.

The values of the anomaly coefficient for Einstein gravity are therefore
\begin{equation} \label{eq. holographicanomalycoefficients}
    a_1=0 \, , \qquad a_2=0 \, , \qquad a_3=\frac{1}{8\pi G} \, ,
\end{equation}
and the intrinsic relations~\eqref{link_cM_a3} and~\eqref{link_cL_a2} give the BMS$_3$ central charges
\begin{equation} \label{eq. holographiccentralcharges}
    \boxed{c_M=24\pi a_3=\frac{3}{G} \, , \qquad c_L=48\pi a_2=0 \, .}
\end{equation}

\subsubsection*{Bondi-frame charge algebra}

The gravitational surface charges realize~\eqref{eq. holographiccentralcharges} explicitly. Preserving the Bondi coframe~\eqref{gauge_fixing} with fixed radial origin gives
\begin{equation} \label{eq. bulkBMSparameters}
    f=T(\phi)+uY'(\phi) \, , \qquad \xi=f\partial_u+Y\partial_\phi \, , \qquad \sigma=Y' \, , \qquad \lambda=f' \, ,
\end{equation}
as for the residual ghosts~\eqref{residual_ghosts}--\eqref{BMS_ghosts}. On shell, \eqref{eq. covNUmomentavariation} reduces to
\begin{subequations} \label{eq. bulkBMSmomenta}
    \begin{align}
        \delta M &= YM'+2Y'M-\frac{1}{4\pi G}Y''' \, ,
        \\
        \delta J &= fM'+YJ'+2Y'J+2f'M-\frac{1}{4\pi G}f''' \, .
    \end{align}
\end{subequations}

The integrable charges in the Einstein normalization are~\cite{Barnich:2006av,Campoleoni:2022wmf}
\begin{equation} \label{eq. bulkBMScharges}
    Q[T,Y]=\frac12\int_0^{2\pi}d\phi\,\bigl(fM+YJ\bigr)=\frac12\int_0^{2\pi}d\phi\,\bigl(TM_0+YJ_0\bigr) \, ,
\end{equation}
where the second equality, and conservation, follow from~\eqref{eq. covNUflatframe}, since the $u$-dependent part of the integrand is $u\,\partial_\phi(YM_0)$. With $[Q_1,Q_2]=\delta_2Q_1$, the homogeneous terms in~\eqref{eq. bulkBMSmomenta} reproduce the BMS$_3$ bracket, while the inhomogeneous ones contribute $-(8\pi G)^{-1}\int_0^{2\pi}d\phi\,(f_1Y_2'''+Y_1f_2''')$. Its part proportional to $u$ is the total derivative $\partial_\phi(Y_1Y_2''')$, and integrating the rest by parts gives
\begin{equation} \label{eq. bulkBMSextension}
    K(1,2)=\frac{1}{8\pi G}\int_0^{2\pi}d\phi\,\bigl(Y_1'T_2''-Y_2'T_1''\bigr) \, ,
\end{equation}
which is the polarization of $a_3\int_{C_u}Y'T''\,d\phi$ in~\eqref{link_c_M} for $a_3=1/(8\pi G)$.

Although the anomaly density vanishes on the Bondi background, its descent thus yields a field-independent cocycle that survives the restriction to BMS$_3$. For $L_n:=Q[0,\mathrm e^{in\phi}]$ and $M_n:=Q[\mathrm e^{in\phi},0]$,
\begin{equation} \label{eq. bulkBMSalgebra}
    \begin{aligned}
        [L_m,L_n] &= -i(m-n)L_{m+n} \, , \qquad [M_m,M_n] = 0 \, ,\\
        [L_m,M_n] &= -i(m-n)M_{m+n}-\frac{i}{4G}m^3\delta_{m+n,0} \, ,
    \end{aligned}
\end{equation}
which reproduces~\eqref{eq. holographiccentralcharges}, since $c_M/12=1/4G$. Subtracting the Minkowski value $Q[1,0]_{\mathrm{Mink}}=-1/(8G)$ from the supertranslation zero mode replaces $m^3$ by $m(m^2-1)$, as in~\eqref{eq: BMS3}.

The bulk computation thus fixes a single anomaly coefficient, $a_3=1/(8\pi G)$, in all three representatives, and the intrinsic relations of Section~\ref{section_intrinsic} turn it into $c_M=3/G$ and $c_L=0$, in agreement with the Bondi-frame charge algebra. The boundary classification and the bulk renormalization therefore match at the level of the anomaly, and not only of the classical charge algebra.

\section{Final words} \label{final_words}

We have intrinsically classified the anomalies of two-dimensional conformal Carrollian field theories by solving the Wess--Zumino consistency condition in the local BRST cohomology at ghost number one, and we have identified the corresponding cocycles in the asymptotically flat bulk, in the spirit of Henningson and Skenderis \cite{Henningson:1998gx}. The classification yields three non-trivial classes. As in the relativistic case, only the cohomology class of an anomaly is physical: local counterterms move its representative between the local internal symmetries and the diffeomorphisms. Therefore, each class admits  equivalent descriptions in terms of an internal cocycle and a diffeomorphism cocycle, as summarized in Table~\ref{tab:anomaly-classification-summary}.
\begin{table}[!htbp]
\centering
\begingroup
\small
\setlength{\tabcolsep}{4pt}
\renewcommand{\arraystretch}{1.4}
\renewcommand{\tabularxcolumn}[1]{m{#1}}
\begin{tabularx}{\linewidth}{@{}m{0.19\linewidth}
    >{\centering\arraybackslash}X
    >{\centering\arraybackslash}X
    >{\centering\arraybackslash}X@{}}
\toprule
\textbf{Anomaly sector}
  & \shortstack{\textbf{Pure Weyl}\\$a_2$}
  & \shortstack{\textbf{Mixed Weyl--Carroll}\\$a_3$}
  & \shortstack{\textbf{Pure Carroll}\\$a_1$}
  \\
\midrule
\shortstack[l]{Internal cocycle}
  & $\tilde A\tilde F$
  & $\begin{gathered}
      \tilde A\tilde R 
      \simeq\tilde\omega\tilde F
    \end{gathered}$
  & $\tilde\omega\tilde R$
  \\
\addlinespace[5pt]
\shortstack[l]{Equivalent\\diffeomorphism\\cocycle}
  &  $\tilde E^1(\tilde E^1)'(\tilde E^1)''$
  &  $\tilde E^1(\tilde{\mathcal E}^{0})'
       (\tilde E^1)''$
  & $(\tilde{\mathcal E}^{0})'\tilde R$
  \\
\addlinespace[5pt]
\shortstack[l]{Internal anomaly\\representative}
  & $\hat\sigma F$
  & $\hat\sigma R\simeq\hat\lambda F$
  & $\hat\lambda R$
  \\
\midrule
\shortstack[l]{BMS$_3$\\central charge}
  & $c_L=48\pi a_2$
  & $c_M=24\pi a_3$
  & \shortstack{No independent\\central charge}
  \\
\midrule
\shortstack[l]{Einstein gravity\\matching}
  & $a_2=0$
  & $a_3=\dfrac{1}{8\pi G}$
  & $a_1=0$
  \\
\bottomrule
\end{tabularx}
\endgroup

\caption{Summary of the three local anomaly classes in the setup
of this work and their relation to the field-independent
BMS$_3$ central extensions after reduction to a Bondi frame.
The mixed Weyl and Carroll anomaly representatives describe a
single class, redistributed between Ward identities by local
counterterms. The pure Carroll diffeomorphism representative
retains the independent boost curvature. The last row gives
the values selected by matching to three-dimensional
asymptotically flat Einstein gravity; in particular, $a_1=0$
is a result of this matching, independent of the absence of a
third BMS$_3$ central charge.}
\label{tab:anomaly-classification-summary}
\end{table}

This pattern has a simple heuristic interpretation in the Chern--Simons formulation of three-dimensional gravity~\cite{Afshar:2013vka,Gonzalez:2013oaa,DArcy:2026hgl}, whose gauge algebra $\mathfrak{iso}(2,1)$ is the global part of $\mathfrak{bms}_3$. The most general non-degenerate invariant
bilinear form on $\mathfrak{iso}(2,1)$ reads, in the notations of Appendix \ref{app. C-geom-BMS-mom},
\begin{equation}
\langle J_I, P'_J \rangle = \alpha\, \eta_{IJ}\,, \qquad
\langle J_I, J_J \rangle = \beta\, \eta_{IJ}\,, \qquad
\langle P'_I, P'_J \rangle = 0\,,
\label{eq:bilinear}
\end{equation}
where $\eta_{IJ}$ is the Minkowski metric. The central charges of the asymptotic algebra are inherited from this pairing: $c_M \propto \alpha$ and $c_L \propto \beta$. The Einstein--Hilbert action corresponds to $\alpha \neq 0$, $\beta = 0$. Its bilinear form pairs in particular the dilation with the boost generators, which is the mixed Weyl--Carroll boost channel, and it gives $c_M = 3/G$ with $c_L = 0$. The gravitational Chern--Simons term of topologically massive gravity switches on $\beta$. It pairs the dilation with itself, which is the pure Weyl channel, and gives $c_L = 3/(\mu G)$ in the language of \cite{Bagchi:2012yk}. Finally, no invariant form pairs translations among themselves, in line with the fact that the pure boost class has no counterpart among the central extensions of $\mathfrak{bms}_3$, which admits no $[M_m,M_n]$ cocycle.\footnote{Note that conformal gravity, in addition to enlarging the $\mathfrak{bms}_3$ algebra, produces a $c_L$ but no $c_M$ \cite{Afshar:2013bla,Horne:1988jf,Fuentealba:2024thk}.} Although it does not lead to any central extension of the BMS algebra, the anomaly with coefficient $a_1$ is allowed and it remains an open question to find a bulk theory realizing an anomaly in this channel.

We stress that the classification relies only on BRST techniques and on the Carrollian geometry to which the theory couples. It is therefore independent of the microscopic content of the theory and serves as a non-trivial test of flat-space holography beyond tree-level. Conversely, our result can be taken as a prediction for any conformal Carrollian field theory quantized on a curved Carrollian background. Its one-loop effective action must reproduce a combination of the three cocycles through anomalous Ward identity on its stress tensor in at least one channel: Weyl, boost or diffeomorphisms. 

We recall here the classical bulk result for the case of interest, namely Einstein gravity. In the covariant Newman--Unti prescription, the Ward identities for boundary diffeomorphisms, Weyl rescalings and Carroll boosts are
\begin{equation}
\label{boost_WI_broken}
    \mathcal W_b[\mathcal J]\approx 0 \, , \qquad T^a{}_a=0 \, , \qquad e^1_a T^a{}_b e_0^b=-\frac{\mathcal F}{8\pi G} \, ,
\end{equation}
where the diffeomorphism identity holds for $b=(u,\phi)$ and $\mathcal F=e_0(\varphi)-e_1(\theta)$\,. In the Bondi--Weyl prescription, while there is no Carroll boost Ward identity, the trace and the two components of the compensated diffeomorphism Ward identity are
\begin{equation}
\label{weyl_WI_broken}
        \mathcal W_\phi[\mathcal J] \approx 0 \, ,\qquad \mathcal W_u[\mathcal J] \approx -\frac{1}{8\pi G\,\mathcal D}\partial_\phi\!\left(\mathrm e^{4\beta}e_1(\theta)\right) ,\qquad T^a{}_a = -\frac{\mathcal{R}_{\mathrm{BW}}}{8\pi G} \,,
\end{equation}
where $\mathcal R_{\mathrm BW} = (e_1+ \varphi)\varphi$. The source in the temporal identity comes from the Carroll boost $\lambda_\xi=\mathrm e^{2\beta-\psi}\partial_\phi\xi^u$ required to preserve $e^0_\phi=0$. 
The trace anomaly in \eqref{weyl_WI_broken} can then be transferred entirely to the diffeomorphism Ward identity by adding local counterterms, yielding
\begin{equation}
\label{diff_broken_WI}
    \mathcal W_\phi[\mathcal{J]}\approx\frac{\partial_\phi^3E}{8\pi G\,\mathcal D} \, , \qquad
    \mathcal W_u[\mathcal{J}]+U\,\mathcal W_\phi[\mathcal{J}]\approx-\frac{E\,\partial_\phi^3U}{8\pi G\,\mathcal D} \, , \qquad T^a{}_a=0 \, .    
\end{equation}

The boost anomaly in covariant Newman--Unti gauge \eqref{boost_WI_broken}, the trace anomaly in Bondi--Weyl gauge \eqref{weyl_WI_broken}, and the diffeomorphism anomaly \eqref{diff_broken_WI} all fix the coefficient of the intrinsic mixed Weyl--Carroll class to $a_3=1/(8\pi G)$\,.
Loop computations in Carrollian field theories must
reproduce at least one of these breakings, although
such computations lie beyond the technical scope of
the present paper. Some quantum aspects of Carrollian
field theories have nevertheless been investigated,
\emph{e.g.}, in \cite{Marsot:2021tvq,Mehra:2023rmm,Cotler:2024xhb,Aggarwal:2025hji,Chen:2024voz,Martin:2026xvl,Copetti:2019ooe}.

The same program can be pursued in one higher dimension. For four-dimensional asymptotically flat spacetimes, the analogous BRST classification for the three-dimensional boundary at $\mathscr I^+$ was carried out in \cite{Baulieu:2025itt}, with details to appear in a forthcoming paper \cite{Baulieu:2026tba}. The parent three-dimensional Lorentzian CFT being anomaly-free, the emergence of non-trivial anomaly sectors in the Carrollian limit constitutes a genuinely unexpected result.

Finally, our results may be of interest beyond holography in asymptotically flat spacetimes. The worldsheet of null (tensionless) strings is a two-dimensional conformal Carrollian manifold, and its residual gauge symmetry is also $\mathfrak{bms}_3$ \cite{Isberg:1993av,Bagchi:2013bga}.
Our cocycles constrain the central terms that can arise in the quantization of such strings~\cite{Gustafsson:1994kr,Figueroa-OFarrill:2024wgs,Batlle:2024ahz} once the Carrollian worldsheet symmetries are gauged. Recent works have completed the null string by a Carroll--Weyl gauge symmetry \cite{Sheikh-Jabbari:2026vqh,Sheikh-Jabbari:2026tpf,Duary:2026rlo,Duary:2026lmk,Chen:2026cau}, while a fully Carrollian string has also been quantized \cite{Figueroa-OFarrill:2025njv}.
The Weyl symmetry considered in the former references acts as a volume-preserving rescaling of the Carrollian structure together with a homothety of the embedding fields, and is therefore not the one gauged here. Two-dimensional Carrollian geometry can be endowed with two independent notions of a Weyl rescaling, and extending our classification to include both would provide a common framework for three-dimensional flat-space holography and null strings~\cite{Delfante:2026ads,Duary:2026izp}.

\section*{Acknowledgments}

TW thanks Laurent Baulieu and Luca Ciambelli for collaboration on related topics, and Glenn Barnich for helpful discussions.
We thank the organizers of the 2026 workshop on
Carrollian Physics and Geometry at the Solvay Institutes, where the discussions
that eventually led to this project began.
The work of AD is supported by the Brain Pool Program funded by the Ministry of Science and ICT through the National Research Foundation of Korea (RS-2025-25457100). The work of SP is supported by the \emph{European Research Council (ERC) Project 101076737 -- CeleBH}. Views and opinions expressed are however those of the author only and do not necessarily reflect those of the European Union or the European Research Council. Neither the European Union nor the granting authority can be held responsible for them. The work of MV is supported by the \textit{Fonds de la Recherche Scientifique} -- FNRS Belgium under the Grant No. T.0047.24.

\paragraph{Statement on the use of AI.}

The ideas and results presented in the main text
were developed by the authors. We used the ChatGPT
models GPT-6 Astra and GPT-6.1 Sol to improve the
writing and to assist in developing and checking
various steps of the proof in
Appendix~\ref{Appendix_exhaustive}.
The authors take full responsibility for the
content of this paper, including all mathematical
arguments and results.

\appendix

\section{Boundary geometry from gauging and bulk from Chern-Simons} 
\label{app. C-geom-BMS-mom}

In this Appendix we recall how to construct the conformal Carroll geometry of null infinity from the gauging of the associated algebra. Imposing the vanishing of all gauge curvatures renders the affine connection Weyl--Carroll-Levi-Civita (in the sense of \cite{Fiorucci:2026nyg}), while it allows to identify the connection for special conformal transformations with the Carrollian counterpart of the holographic stress tensor, whose evolution equations follow from setting the associated curvature to zero. These general equations, together with their momenta, can be related to the bulk analysis by the selection of the relevant gauge, covariant Newman--Unti or Bondi--Weyl. This choice imposes a relation between the parameters of gauge transformations. From the general transformation laws of the gauge connections, the transformations of the BMS momenta follow and match with the one obtained in the bulk. To make an even clearer contact between these algebraic statements on the boundary and the bulk, we also revisit the lift from a boundary gauge connection and the Chern-Simons formulation of Einstein gravity. Here again, $M,N = 0,1$.

\subsubsection*{Gauging the conformal Carroll algebra in two dimensions}

Following~\cite{Fiorucci:2026nyg} (see also \cite{Herfray:2020rvq, Herfray:2021qmp, Hartong:2026bvh,Figueroa-OFarrill:2022mcy} for related analyses), we start by recalling the non-vanishing commutators of the conformal Carroll algebra
\begin{equation}
\begin{split}
    [\mathbb D,\mathbb P_1] &= \mathbb P_1 \,,\qquad [\mathbb D,\mathbb P_0] = \mathbb P_0 \,,\qquad [\mathbb D,\mathbb K_1] = - \mathbb K_1 \,,\qquad [\mathbb D,\mathbb K_0] = - \mathbb K_0 \,,\\
    [\mathbb K_1,\mathbb P_1] &= 2 \mathbb D \,,\qquad [\mathbb B,\mathbb P_1] = \mathbb P_0 \,,\qquad [\mathbb B,\mathbb K_1] = \mathbb K_0 \,,\qquad [\mathbb K_0,\mathbb P_1] = -2 \mathbb B = - [\mathbb K_1,\mathbb P_0] \,,
\end{split}
\end{equation}
which is isomorphic to the Poincaré algebra $\mathfrak{iso}(2,1)$ with the change of basis
\begin{equation}
\begin{aligned}
    J_0 &= - \tfrac12 (\mathbb P_1 + \mathbb K_1) \,,&\qquad J_1 &= - \mathbb D \,,&\qquad J_2 &= - \tfrac12 (\mathbb P_1 - \mathbb K_1) \,,\\
    P'_0 &= \tfrac12 (\mathbb P_0 - \mathbb K_0) \,,&\qquad P'_1 &= \mathbb B \,,&\qquad P'_2 &= \tfrac12 (\mathbb P_0 + \mathbb K_0) \,,
\end{aligned}
\end{equation}
and the commutators $[J_I, J_J] = \varepsilon_{IJ}{}^K J_K$ and $[J_I, P'_J] = \varepsilon_{IJ}{}^K P'_K$ with $\varepsilon_{012} = +1$. The Einstein pairing is $\langle J_I, P'_J \rangle = \eta_{IJ}$ with $\eta_{IJ} = \text{diag}(-1,+1,+1)$. One then introduces a gauge connection taking values in this algebra
\begin{equation}
    \Gamma := \mathbb P_M e^M + \mathbb B \omega + \mathbb D A + \tfrac12 \mathbb K_M \kappa^M \,,
\end{equation}
where the connections in the sum take successively the interpretation of local coframe, Carroll boost and Weyl connections, and special conformal gauge fields. The local gauge parameters (excluding therefore diffeomorphisms) are packaged in a function expanded in the basis of generators
\begin{equation}
    \Sigma := \mathbb B \lambda + \mathbb D \sigma + \tfrac12 \mathbb K_M Z^M \, .
\end{equation}
The internal variation $\delta_\Sigma\Gamma=\mathrm d\Sigma+[\Gamma,\Sigma]$ gives the transformations of the coframe and connection one-forms
\begin{equation}
\begin{split}
\label{transforgaugeconnectionsgauging}
    \delta_\Sigma e^0 &= - \lambda e^1 - \sigma e^0 \,,\qquad \delta_\Sigma e^1 = - \sigma e^1 \,,\qquad \delta_\Sigma \omega = d\lambda + Z^0 e^1 - Z^1 e^0 \,,\qquad \delta_\Sigma A = d\sigma - Z^1 e^1 \,,\\
    \delta_\Sigma \kappa^0 &= (d-A)Z^0 + \sigma \kappa^0 - \lambda \kappa^1 + Z^1 \omega \,,\qquad \delta_\Sigma \kappa^1 = (d-A)Z^1 + \sigma \kappa^1 \,,
\end{split}
\end{equation}
while the total curvatures derive from $R[\Gamma] = d\Gamma + \Gamma \wedge \Gamma$ and read
\begin{equation}
\label{eq: gauge curvatures}
\begin{split}
    R[\mathbb P]^M &= T^M \,,\qquad R[\mathbb B] = R - \kappa^0 \wedge e^1 + \kappa^1 \wedge e^0 \,,\qquad R[\mathbb D] = F + \kappa^1 \wedge e^1 \,,\\
    R[\mathbb K]^0 &= d\kappa^0-A\wedge\kappa^0 + \omega \wedge \kappa^1 \,,\qquad R[\mathbb K]^1 = d\kappa^1-A\wedge\kappa^1 \,.
\end{split}
\end{equation}

We shall now impose the requirement that all the aforementioned gauge curvatures vanish, as bulk Einstein dynamics is equivalent to the vanishing of the curvatures gauging the Poincar\'e algebra and imply, in particular, that all the curvatures of a gauge connection living on the boundary vanish. First, from $T^M = 0$ we get $A_0 = - \theta$ and $\omega_0 - A_1 = \varphi$ in terms of the non-holonomy introduced in \eqref{non_holo}. Then $R[\mathbb B] = 0$ and $R[\mathbb D] = 0$ lead to
\begin{equation}
    \label{eq: curv zero gauging}
    d\omega = (\kappa^0{}_0 + \kappa^1{}_1) e^0\wedge e^1 \,, \qquad \kappa^1{}_0 = \mathcal{F} \,,
\end{equation}
where $\mathcal{F}$ is defined, irrespective of the gauge, by
\begin{equation}
    \label{eq: def de F absolue}
    F := dA = -\mathcal{F} e^0 \wedge e^1 \, .
\end{equation}
The remaining pieces of $\kappa^M$ are left unfixed, constraint to obey the following equations
\begin{align}
    \label{eq: time eq kappa}
    (e_0 + 2 A_0)\kappa^1{}_1 - (e_1 + 2 A_1)\kappa^1{}_0  &=0 \, , 
    \\
    \label{eq: space eq kappa}
    (e_0 + 2 A_0) \kappa^0{}_1 - (e_1 + 2 A_1) \kappa^0{}_0 &=0 \, ,
\end{align}
as a consequence of $R[\mathbb K]^M = 0$. These components are to be the BMS$_3$ momenta and in order to ease the comparison with the bulk analysis of Section \ref{section_bulk_analysis} we finally display their transformation laws
\begin{subequations}
\begin{align}
\label{eq: transfo kappa00}
    \delta_{(\xi,\sigma,\lambda,Z)} \kappa^0{}_0 &= \mathcal L_\xi \kappa^0{}_0 + 2\sigma \kappa^0{}_0 - \lambda \kappa^1{}_0 + (e_0 - A_0) Z^0 + Z^1 \omega_0 \,,\\
\label{eq: transfo kappa01}
    \delta_{(\xi,\sigma,\lambda,Z)} \kappa^0{}_1 &= \mathcal L_\xi \kappa^0{}_1 + 2\sigma \kappa^0{}_1 + \lambda (\kappa^0{}_0 - \kappa^1{}_1) + (e_1 - A_1)Z^0 + Z^1 \omega_1 \,,\\
\label{eq: transfo kappa10}
    \delta_{(\xi,\sigma,\lambda,Z)} \kappa^1{}_0 &= \mathcal L_\xi \kappa^1{}_0 + 2\sigma \kappa^1{}_0 + (e_0 - A_0)Z^1 \,,\\
\label{eq: transfo kappa11}
    \delta_{(\xi,\sigma,\lambda,Z)} \kappa^1{}_1 &= \mathcal L_\xi \kappa^1{}_1 + 2\sigma \kappa^1{}_1 + \lambda \kappa^1{}_0 + (e_1 - A_1)Z^1 \,.
\end{align}
\end{subequations}
Before imposing the gauge conditions leading to either covariant Newman--Unti or Bondi-Weyl we make a small detour in the bulk by reviewing the lift from the boundary gauge connection $\Gamma$ to the bulk Chern-Simons connection $\mathscr A$. 

\subsubsection*{Bulk reconstruction}

The action of three-dimensional vacuum Einstein gravity with $\Lambda=0$ can be written as~\cite{Achucarro:1986uwr,Witten:1988hc}
\begin{equation} \label{eq. appCSaction}
    S_{\mathrm{CS}}[\mathscr A]=\frac{k_{\mathrm{CS}}}{4\pi}\int_{\mathcal M}
       \left\langle \mathscr A\wedge  d\mathscr A+
       \tfrac23\mathscr A\wedge\mathscr A\wedge\mathscr A\right\rangle
       +S_{\partial} \, ,\qquad k_{\mathrm{CS}}=\frac{1}{4G} \, .
\end{equation}
With Lorentz generators $J_I=-\frac12\epsilon_I{}^{JK}J'_{JK}$, $\epsilon_{012}=+1$, the Einstein pairing is $\langle J_I,P'_J\rangle=\eta_{IJ}$ and $\langle J_I,J_J\rangle=\langle P'_I,P'_J\rangle=0$. Since $J_1=-\mathbb D$ and $P'_1=\mathbb B$, it follows that $\langle\mathbb D,\mathbb B\rangle=-1$. The boundary term $S_{\partial}$ specifies the variational principle.

Set
\begin{equation} \label{eq. appCSradial}
    b(r)=\exp\!\left(-\tfrac r2\mathbb K_0\right) \, ,\qquad
    \mathscr A=b^{-1}(  d+\Gamma)b
       =\Gamma-r e^1\mathbb B+\tfrac12(rA-  dr)\mathbb K_0 \, .
\end{equation}
The two commutators in the conjugation are $[\mathbb K_0,\mathbb P_1]=-2\mathbb B$ and $[\mathbb K_0,\mathbb D]=\mathbb K_0$. The translational part of~$\mathscr A$ is
\begin{equation} \label{eq. appCSdreibein}
    \mathscr E=e^0\mathbb P_0+(\omega-r e^1)\mathbb B+
                    \tfrac12(\kappa^0-  dr+rA)\mathbb K_0 \, .
\end{equation}
The two bulk null translation generators satisfy $\eta(\mathbb P_0,\mathbb K_0)=2$, and $\mathbb B$ is a unit spacelike translation orthogonal to both. The metric is therefore
\begin{equation} \label{eq. appCSmetric}
      ds^2=(\omega-r e^1)^2+2e^0(\kappa^0-  dr+rA) \, .
\end{equation}
Products of one-forms are symmetrized. In the asymptotic region the primed dreibein gives the orientation $  dr\wedge\vol$ used in the bulk descent. Since $\mathscr F[\mathscr A]=b^{-1}(  d\Gamma+\Gamma\wedge\Gamma)b$, Einstein's equations for an invertible dreibein are indeed equivalent to the vanishing of all boundary gauge curvatures~\eqref{eq: gauge curvatures}. 

\subsubsection*{Covariant Newman--Unti choice}

Using the freedom left by special conformal transformations we set $\omega = 0$. While this choice imposes 
\begin{equation}
    \label{eq: Z in CNU}
    Z^0=-e_1(\lambda) \,, \qquad Z^1=e_0(\lambda) \, ,
\end{equation}
the requirement of vanishing torsion implies that $\kappa^M{}_M = 0$, $\kappa^1{}_0 = \mathcal{F}$, and that $A=-\theta e^0-\varphi e^1$. With the momenta normalized by~\eqref{eq. ds2-covBondi}, equations \eqref{eq: time eq kappa} and \eqref{eq: space eq kappa} reproduces \eqref{eq. add-eoms} upon the following identification
\begin{equation} \label{eq. appNUkappamatrix}
    \bigl(\kappa^M{}_N\bigr)_{\mathrm{CNU}}
      =\begin{pmatrix}
         4\pi GM & 4\pi GJ\\
         \mathcal F & -4\pi GM
       \end{pmatrix} \, .
\end{equation}
The transformations~\eqref{eq: transfo kappa00} and \eqref{eq: transfo kappa01} give~\eqref{eq. covNUconnectionvariation} and~\eqref{eq. covNUmomentavariation} given \eqref{eq: Z in CNU}. Note also that inserting \eqref{eq. appNUkappamatrix} and $A$ into~\eqref{eq. appCSmetric} gives the covariant Newman--Unti metric exactly.

\subsubsection*{Bondi--Weyl gauge choice}

We first require the conditions $A_1=\omega_1=0$ which give $A_{\mathrm{BW}}=-\theta e^0$ and $\omega_{\mathrm{BW}}=\varphi e^0$ by torsion-freeness. This choice, called traceless-metric in~\cite{Fiorucci:2026nyg}, fixes the auxiliary connections for any invertible coframe. To preserve $A_1=\omega_1=0$, the parameters of special conformal transformations need to satisfy
\begin{equation} \label{eq. appBWcompensators}
    Z^0=-(e_1+\varphi)\lambda \, ,\qquad
    Z^1=e_1(\sigma)-\theta\lambda \, .
\end{equation}
The algebraic flatness conditions now give
$\kappa^M{}_M = -(e_1+\varphi)\varphi$ and $\kappa^1{}_0= \mathcal F_\text{BW} = -(e_1+\varphi)\theta$.

The Bondi-Weyl gauge and the covariant Newman--Unti one can be related by a finite $\mathbb K_1$ transformation. Starting from the Newman--Unti choice, take $Z^1=-\varphi$, $Z^0=0$. Since $\varphi$ is fixed along this transformation, integrating~\eqref{transforgaugeconnectionsgauging} for a parameter $0\le t\le1$ gives
\begin{equation} \label{eq. appfiniteK}
\begin{aligned}
    A_t&=A_{\mathrm{CNU}}+t\varphi e^1 \, ,&
    \qquad\omega_t&=t\varphi e^0 \, ,\\
    \kappa_t^0&=\kappa_{\mathrm{CNU}}^0-\tfrac12 t^2\varphi^2e^0 \, ,&\qquad
    \kappa_t^1&=\kappa_{\mathrm{CNU}}^1-t  d\varphi
                  +t\varphi A_{\mathrm{CNU}}+\tfrac12t^2\varphi^2e^1 \, .
\end{aligned}
\end{equation}
At $t=1$ the auxiliary connections are those of~\eqref{eq. BWtorsionfreeconnections}, and
\begin{equation} \label{eq. appBWkappamatrix}
    \bigl(\kappa^M{}_N\bigr)_{\mathrm{BW}}
       =\begin{pmatrix}
           4\pi GM-\tfrac12\varphi^2 & 4\pi GJ\\
           -(e_1+\varphi)\theta & -4\pi GM-e_1(\varphi)-\tfrac12\varphi^2
         \end{pmatrix} \, .
\end{equation}
The terms proportional to $r\varphi e^0 e^1$ and $\varphi^2(e^0)^2$ cancel in~\eqref{eq. appCSmetric}, leaving the same metric. The radial coordinate in this reconstruction is the affine coordinate with fixed origin. In the Bondi--Weyl variables it is $\bar r=r-\mathcal H$, so the intrinsic connection depends on the shifted aspects. In particular,
\begin{equation} \label{eq. appBWaspectkappa}
    \bigl(\kappa^0{}_0\bigr)_{\mathrm{BW}}
         =\mathrm e^{-2\beta}\overline{\mathcal M} \, ,\qquad
    \bigl(\kappa^0{}_1\bigr)_{\mathrm{BW}}
         =\mathrm e^{-\psi}\overline{\mathcal N} \, .
\end{equation}
The field $\mathcal H$ can contribute to the symplectic prescription on a cut.

For the equation of motion we first substitute~\eqref{eq. appBWkappamatrix} into \eqref{eq: space eq kappa} and get
\begin{equation} \label{eq. appBWcompareJ}
    (e_0+2\theta)J=(e_1+2\varphi)M \, .
\end{equation}
For \eqref{eq: time eq kappa}, given the expression of the trace $\kappa^M{}_M$ and of $\kappa^1{}_0$ we find
\begin{equation}
    (e_0+2\theta)\bigl[e_1(\varphi)+\tfrac12\varphi^2\bigr]
       -(e_1+\varphi)^2\theta=(e_1+2\varphi)\mathcal F_\text{CNU} \,,
\end{equation}
with $\mathcal F_\text{CNU} = e_0(\varphi) - e_1(\theta)$\,. Consequently,
\begin{equation} \label{eq. appBWcompareM}
    (e_0+2\theta)M=-\frac{1}{4\pi G}(e_1+2\varphi)\mathcal F_\text{CNU} \, .
\end{equation}
These are~\eqref{eq. BWevolution} with~\eqref{eq. BWmomentadictionary}. In coordinates, the operators used there are
\begin{equation} \label{eq. appBWcoordinateEOM}
    e_0+2\theta=\mathrm e^{-2\beta}(\partial_u+U\partial_\phi+2\mathcal K) \, ,\qquad
    e_1+2\varphi=\mathrm e^{-\psi}(\partial_\phi+4\beta') \, .
\end{equation}
Note finally that the Bondi--Weyl metric additionally uses $e^0_\phi=0$, which ties $\lambda$ to $\xi$ as in~\eqref{eq. BWcompensatingboost}, although the transformation of the two independent components can also be checked before imposing this restriction on~$\lambda$. Indeed, given~\eqref{eq. appBWcompensators} as well as $\delta_\sigma\varphi=\sigma\varphi-e_1(\sigma)$ and $\delta_\lambda\varphi=(e_0+\theta)\lambda$, \eqref{eq: transfo kappa00} and \eqref{eq: transfo kappa01} give ~\eqref{eq. covNUmomentavariation} for $4\pi GM=\kappa^0{}_0+\varphi^2/2$ and $4\pi GJ=\kappa^0{}_1$.

\subsubsection*{Ward identities}

The Newman--Unti currents~\eqref{eq. NUcurrentsCS} identify the trace and the boost response with $\kappa^M{}_M=0$ and $\kappa^1{}_0=\mathcal F$, respectively. In Bondi--Weyl gauge, the finite shift of the potential gives, for the extension chosen in~\eqref{eq. BWextendedcurrents},
\begin{equation} \label{eq. appBWcurrentdictionary}
    8\pi G\, e^M_a\tilde T^a{}_b e_N^b
      =\begin{pmatrix}
          \kappa^1{}_1 & -\kappa^0{}_1\\
          -\kappa^1{}_0-\varphi\theta & \kappa^0{}_0
        \end{pmatrix}_{\mathrm{BW}} \, .
\end{equation}
The trace therefore gives
\begin{equation} \label{eq. appBWanomalydictionary}
    R_{\mathrm{BW}}=\kappa^M{}_M\,\vol \, ,\qquad
    \delta_\sigma S_{\mathrm{BW}}=-\frac{1}{8\pi G}\int\sigma\kappa^M{}_M\,\vol \, .
\end{equation}
The lower-left component in~\eqref{eq. appBWcurrentdictionary} equals $e_1(\theta)$. It enters the physical Ward identity through the compensator~$\lambda_\xi$, yielding~\eqref{eq. BWdiffWard}. This component depends on the finite improvement from $Z_{\mathrm{fin}}$. To check the differential identities directly, write $R[\mathbb K]^M=\mathcal R_{\mathbb K}^M\vol$. In this extension,
\begin{equation}
    8\pi G\,\mathcal W_b[\tilde{\mathcal J}]e_0^b
       =\mathcal R_{\mathbb K}^1 \, ,\quad
    8\pi G\,\mathcal W_b[\tilde{\mathcal J}]e_1^b
       =-\mathcal R_{\mathbb K}^0 \, .
\end{equation}
On-shell, only the compensating term in~\eqref{eq. BWdiffWard} survives. The boundary terms defining the currents thus enter the anomaly alongside the flatness equations.

\section{Background anomalies in the two-dimensional Riemannian case} \label{appendix_riemann}

This appendix provides the Riemannian counterpart of
Sections~\ref{section_internal_anomalies}--\ref{section_diff_anomalies},
which were concerned with the null case. Following the constructions
in \cite{Baulieu:1987jz,Baulieu:1989dg}, we explain
how the standard anomaly representatives are obtained and
related to one another. Our purpose is to illustrate the
mechanisms underlying this computation and to make explicit
the differences with the null analysis developed in the main
text.

Following the historical presentation of these constructions,
we regard the geometric fields as dynamical in this appendix,
so that their background symmetries become gauge symmetries.
For the local geometric anomaly representatives considered
here, however, the BRST consistency problem is the same
whether these fields are treated as dynamical variables or
external sources.

We consider two-dimensional conformal gravity on a generic Riemann surface with local complex coordinates $x^\alpha = (z,\bar{z})$. The Beltrami parametrization expresses the four components of the zweibein $e^\alpha$ as
\begin{equation}
\label{zweibein}
\begin{split}
    e^z &= \exp (\vp) \big( dz + \m d \bz \big) := \exp (\vp) E^z  \, ,
    \\
    e^\bz &= \exp(\vpb) \big( d\bz + \mb dz \big) := \exp(\vpb) E^\bz  \, . 
\end{split}
\end{equation}
This parametrization makes the distinction between
Weyl-invariant and Weyl-variant components explicit.
The one-forms $E^z$ and $E^\bz$ are determined by the
Weyl-invariant fields $\m$ and $\mb$, known as the
\emph{Beltrami differentials}, while $\vp$ and $\vpb$
contain the conformal factors. The dual frame takes the form 
\begin{equation}
    \begin{split}
        e_z &= \frac{\exp(-\vp)}{\mmb} \big( \pa_z - \mb \pa_\bz \big) := \exp(-\vp) \frac{D_z}{\mmb}  \, , 
        \\
        e_\bz &= \frac{\exp(-\vpb)}{\mmb} \big( \pa_\bz - \m \pa_z  \big) := \exp(-\vpb) \frac{D_\bz}{\mmb}   \, . 
    \end{split}
\end{equation}

To determine the BRST transformations and construct the
anomaly representatives, we will use the non-holonomy of
the Weyl-invariant coframe,
\begin{equation}
\label{non_holonomy}
    d E^z =  \frac{\pa_z \m}{\mmb} E^z \wedge E^\bz \, , \qquad d E^\bz = - \frac{\bp \mb}{\mmb} E^z \wedge E^\bz \, , 
\end{equation}
where $d=dz \pa_z + d\bz \bp =\tfrac{1}{\mmb} (E^z D_z + E^\bz D_\bz )$. Using the standard relation between the zweibein and the metric, the line element associated with \eqref{zweibein} reads
\begin{equation}
ds^2 = \exp (\vp + \vpb) \, ( dz + \m d\bz ) (d\bz + \mb dz ) = \exp (\vp + \vpb) \norm{ dz + \m d\bz }^2.
\end{equation}
This expression still involves four independent functions, while a general symmetric metric in two dimensions contains only three. This redundancy reflects the fact that we have not yet fixed the local Lorentz symmetry --- in this case, $\mathrm{SO}(2)$. A natural way to do so is to impose $\vp = \vpb = \tfrac{\Phi}{2}$, but this gauge choice must be implemented in a manner consistent with the full gauge invariance of two-dimensional conformal gravity, namely $\Diff_2 \ltimes \mathbb{R}_W$, where $\mathbb{R}_W$ corresponds to Weyl symmetry.

\subsubsection*{BRST transformations and factorization}

We now determine the BRST transformations of the zweibein under the full gauge symmetry consisting of general two-dimensional diffeomorphisms, local rotation and Weyl transformations $\Diff_2 \ltimes (  \mathrm{SO}(2) \times \mathbb{R}_W)$\,. This is achieved by imposing suitable horizontality conditions. We introduce the spin connection $\omega^{z\bz}$, its associated $\mathrm{SO}(2)$ ghost $\Omega^{z\bz}$, the Weyl gauge field $A$ and ghost $\sigma$,
as well as the diffeomorphism ghosts $\xi^\alpha$. 
The generalized $1$-forms in the BRST bicomplex $\tilde{d}=d+s$ are defined as 
\begin{equation}
\label{tilde_complex_2D_eucl}
    \begin{aligned}
    \tilde{\o}^{z\bz} &= \o^{z\bz} + \O^{z\bz} \, , &\qquad  \tilde{A} &=  A + \sigma \, , 
        \\
         \tilde{\o}^R &= \tilde{A}+\tilde{\o}^{z\bz} := \o^R + \O^R \, ,  &\qquad \tilde{\o}^L &= \tilde{A}-\tilde{\o}^{z\bz} := \o^L + \O^L \, . 
    \end{aligned}
\end{equation}
The superscripts $R$ and $L$ anticipate the right and left
sectors that will emerge from the factorization of the
Beltrami BRST transformations.

We begin with the torsion sector, from which the BRST
transformations of the zweibein and the diffeomorphism
ghosts can be extracted. We impose vanishing torsion,
which constrains the connections without changing the
underlying transformation law of the coframe. The
corresponding horizontality conditions take the form
\begin{equation}
\label{torsion_2D_gravity}
\tilde{e}^\alpha :=  \exp(\iota_\xi) \, e^\alpha \, ,
\qquad 
\tilde{T}^z = \tilde{d} \tilde{e}^z +   \tilde{\o}^R  \w  \tilde{e}^z  \stackrel{!}{=} 0 \,  ,
\qquad 
\tilde{T}^\bz = \tilde{d} \tilde{e}^\bz +   \tilde{\o}^L  \w  \tilde{e}^\bz  \stackrel{!}{=} 0 \, .
\end{equation} 
It is convenient to express these conditions in terms of the generalized one-forms
\begin{equation}
  \label{bigraded_one-form}
\tilde{E}^z = E^z + \iota_\xi E^z := E^z + c^z \, , \qquad 
\tilde{E}^\bz = E^\bz + \iota_\xi E^\bz := E^\bz + c^\bz  \, . 
\end{equation}
Substituting these expressions into the torsion constraints gives
\begin{equation}
\label{almost_factorized_horizontality}
    \tilde{T}^z = \exp \vp \, \left( \tilde{d}  \tilde{E}^z + \big( \tilde{d} \vp  +   \tilde{\o}^R  \big) \w  \tilde{E}^z  \right)  = 0 \,, \qquad 
\tilde{T}^\bz = \exp \vpb \, \left( \tilde{d}  \tilde{E}^\bz + \big( \tilde{d} \vpb  +   \tilde{\o}^L \big) \w  \tilde{E}^\bz  \right)  = 0 \, .
\end{equation}
These factorized forms make manifest the separation between conformal and Weyl-invariant structures in the theory, and they will make transparent the extraction of BRST transformations and diffeomorphism anomalies.

The BRST transformations of the conformal factors $\vp$ and $\vpb$ are obtained by extracting the ghost-number-one components proportional to $dz$ and $d\bz$, respectively:\footnote{These expressions are necessary to ensure the consistency of the local Lorentz gauge-fixing condition $\vp = \vpb = \tfrac{\Phi}{2}$. It amounts to require that $s(\vp - \vpb) = 0$, which fully determines $\O^{z\bz}$ in terms of the diffeomorphism ghosts $\xi^z$ and $\xi^\bz$, as
\begin{equation}
    \O^{z\bz}
    =
    \frac12
    \left(
        \pa_zc^z-\bp c^\bz
        +
        c^z\o^R_z-c^\bz\o^L_\bz
    \right)
    +
    \frac14
    \left(
        c^z\pa_z-c^\bz\pa_\bz
    \right)\Phi
    \, .
\end{equation}
We will not need to impose this gauge condition in the
following construction.} 
\begin{equation}
\label{s_weyl_2D_gravity}
    s \vp = - \O^R +  c^z \o^{R}_z  + c^z \pa_z \vp + \pa_z c^z \,  ,
        \qquad
      s \vpb = - \O^L +  c^\bz \o^{L}_\bz  + c^\bz \pa_\bz \vpb + \pa_\bz c^\bz  \, .
\end{equation}

The BRST transformations of the zweibein components $(E^z,E^\bz)$ and their associated  diffeomorphism ghosts are then obtained by multiplying the two lines of \eqref{almost_factorized_horizontality} by $\tilde{E}^z$ and $\tilde{E}^\bz$, respectively, and using the wedge-product identities $\tilde{E}^z \w \tilde{E}^z = 0 = \tilde{E}^\bz \w \tilde{E}^\bz$ for generalized forms. This yields
\begin{align}
\label{horizontality_factorized}
\tilde{E}^z \tilde{d} \tilde{E}^z = 0 \ \ \iff \ \ \tilde{d} \tilde{E}^z = \tilde{\theta}^R \w \tilde{E}^z  \, ,
 \qquad
\tilde{E}^\bz \tilde{d}\tilde{E}^\bz = 0 \ \  \iff \ \  \tilde{d}\tilde{E}^\bz = \tilde{\theta}^L \w \tilde{E}^\bz   \, ,
\end{align}
for suitable generalized one-forms $\tilde\theta^{R,L}$.

We now express these equations entirely in terms of the
Beltrami fields and diffeomorphism ghosts. At ghost number
zero, the non-holonomy relations \eqref{non_holonomy}
can be rewritten as
\begin{equation}
\label{simplified_non_holo}
    d E^z =  E^z \pa_z E^z   \, , \qquad d E^\bz =  E^\bz \bp E^\bz  \, . 
\end{equation}

To determine the ghost-number-one components, we first
need the connection components fixed by the torsion-free
conditions. Expanding the connections in the
Weyl-invariant coframe as
$\o^{R,L}=\o^{R,L}_ZE^z+\o^{R,L}_{\bar Z}E^\bz$,
equations \eqref{non_holonomy} and
\eqref{almost_factorized_horizontality} give
\begin{equation}
\label{spin_connection_solved}
    \o^{R}_{\bar{Z}} = \frac{1}{\mmb} \Big( \pa_z \m -  D_\bz \vp \Big) \, , 
    \qquad
    \o^{L}_{Z} = \frac{1}{\mmb} \Big( \bp \mb -   D_z \vpb \Big) \,  . 
\end{equation}
Substituting these expressions and
\eqref{s_weyl_2D_gravity} into the ghost-number-one
components of \eqref{almost_factorized_horizontality}
then yields
\begin{equation}
\label{s_beltrami}
        s \m = \bp c^z + c^z \pa_z \m - \m \pa_z c^z \, , 
        \qquad
        s \mb = \pa_z c^\bz + c^\bz \bp \mb - \mb \bp c^\bz \, . 
\end{equation}  
The absence of Weyl and Lorentz ghosts makes explicit
the invariance of the Beltrami differentials under both
internal symmetries.

Finally, the ghost-number-two components of
\eqref{almost_factorized_horizontality}, together with
\eqref{s_weyl_2D_gravity}, determine the transformations
of the diffeomorphism ghosts,
\begin{equation}
\label{s_ghost_2d_diff}
    s c^z = c^z \pa_z c^z \, , \qquad s c^\bz = c^\bz \bp c^\bz \, . 
\end{equation}

Combining \eqref{simplified_non_holo},
\eqref{s_beltrami} and \eqref{s_ghost_2d_diff}, we can
therefore encode the pure diffeomorphism sector of the
horizontality conditions in the compact form
\begin{equation}
\label{factorized_diff_algebra}
        \boxed{\tilde{d} \tilde{E}^z = \tilde{E}^z \pa_z \tilde{E}^z \, ,   \quad \tilde{d} \tilde{E}^\bz = \tilde{E}^\bz \bp \tilde{E}^\bz \, . } 
\end{equation}
In particular, these equations determine the expression of $\tilde{\theta}^{R,L}$ in
\eqref{horizontality_factorized}.

The Beltrami BRST transformations thus split into two
independently closed differential algebras, associated
with the holomorphic and anti-holomorphic sectors. This
factorization already holds before imposing conformal
gauge. We will consequently focus on the holomorphic
sector, since the corresponding construction in the
anti-holomorphic sector follows by exchanging
$z\leftrightarrow\bz$ and the associated fields.

\subsubsection*{Pure diffeomorphism anomalies}

Having determined the nilpotent BRST differential in the
Beltrami sector, we can now construct the standard
diffeomorphism anomaly representative. In the holomorphic
sector, we look for a generalized three-form of vanishing
Weyl weight, built from $\tilde E^z$ and its derivatives,
which satisfies the BRST consistency condition
\begin{equation}
\label{diff_2_cocycle}
    \tilde{d} \tilde{\Delta}_3 = 0 \, .
\end{equation}
Equation \eqref{factorized_diff_algebra}, together with
the graded anti-symmetry of generalized one-forms, allows
us to verify that the standard cubic cocycle
\begin{equation}
\label{delta_3}
\tilde{\Delta}_3^{(z)} = \tilde{E}^z \pa_z \tilde{E}^z \pa_z^2 \tilde{E}^z \, 
\end{equation} 
satisfies \eqref{diff_2_cocycle}. Its ghost-number-one, form-degree-two component gives
the consistent anomaly representative 
\begin{equation}
\label{left_conformal_anomaly}
    \Delta^1_{2 \, (z)} = d \bz \w d z \ \pa_z c^z \pa_z^2 \m \, . 
\end{equation}
This expression reproduces the familiar holomorphic conformal anomaly of string theory, up to the overall anomaly coefficient.

The corresponding central extension is determined by the BRST $2$-cocycle descending from \eqref{left_conformal_anomaly}. Explicitly, we find 
\begin{equation}
\label{diff_2_central_extension}
    \Delta^2_{1 \, (z)} = dz \, \pa_z c^z \pa^2_z c^z + 2 d \bz \, c^z \pa_z c^z \pa^2_z \m \, .
\end{equation}

In the conformal gauge $\m=0=\mb$, preservation of the gauge
conditions requires $\bp c^z=0$ and $\pa_zc^\bz=0$.
Consequently, $c^z=\xi^z=\xi(z)$ and
$c^\bz=\xi^\bz=\bar\xi(\bz)$, and the descendant
\eqref{diff_2_central_extension} reduces to the Virasoro
 cocycle
\begin{equation}
\label{Virasoro_2_cocycle}
\Delta^2_{1,\text{Vir}} = dz \, \pa_z \xi^z \pa^2_z \xi^z \, . 
\end{equation}
The familiar mode expression of the Virasoro central extension follows by expanding the
holomorphic vector ghost $\xi^z$ in Laurent modes. We will do this explicitly in
Appendix~\ref{appendix_cocycles}.

Notice that although the anomaly representative
\eqref{left_conformal_anomaly} vanishes in conformal
gauge, where its Beltrami source is set to zero, the
descendant cocycle  \eqref{Virasoro_2_cocycle} survives.
Thus, the vanishing of an anomaly density on a particular
background does not imply the disappearance of the
associated central extension. The same mechanism appears
in the reduction to the BMS$_3$ central extensions in
the main text. In both cases, the coefficient of the
central extension depends on the theory under
consideration.

\subsubsection*{Weyl--Lorentz anomalies}

We now turn to the Weyl--Lorentz sector and construct
the corresponding anomaly representatives. Using the
right and left combinations introduced in
\eqref{tilde_complex_2D_eucl}, we define the generalized
curvatures
\begin{equation}
    \tilde{F}^R = \tilde{d} \tilde{\o}^R \, , \quad \tilde{F}^L = \tilde{d} \tilde{\o}^L \, . 
\end{equation}
The internal BRST transformations are most easily
obtained in the $\hat d=d+\hat s$ bicomplex, where the
horizontality conditions take the form
\begin{equation}
        \hat{F}^{R} = \hat{d} \hat{\o}^{R} \stackrel{!}{=} F^{R} \, , 
        \qquad
        \hat{F}^L = \hat{d} \hat{\o}^L \stackrel{!}{=} F^L \, ,  
\end{equation}
where  
\begin{equation}
    \hat{\o}^{R} = \o^{R} + \hat{\O}^{R} = \o^{R} + \O^{R} - \iota_\xi \o^{R} \, , \qquad \hat{\o}^L = \o^L + \hat{\O}^L = \o^L + \O^L - \iota_\xi \o^L \, . 
\end{equation}
Expanding these conditions by ghost number gives 
\begin{equation}
    \begin{aligned}
        \hat{s} \o^{R} &= - d \hat{\O}^{R} \, , &\qquad \hat{s} \o^L &= - d \hat{\O}^L \, , 
        \\
        \hat{s} \hat{\O}^{R} &= 0 \, , &\qquad \hat{s} \hat{\O}^L &= 0 \, . 
    \end{aligned}
\end{equation}
The equivalent horizontality conditions in the
$\tilde d$-bicomplex follow by 
diffeomorphism dressing,
\begin{equation}
    \tilde{F}^{R,L} = \tilde{d} \tilde{\o}^{R,L} = \exp (\iota_\xi )\hat{F}^{R,L} \stackrel{!}{=} F^{R,L}_{z\bz} \, \tilde{E}^z \w \tilde{E}^\bz \, . 
\end{equation}

To illustrate the construction of the standard right and
left anomaly representatives, we consider the diagonal
quadratic invariant polynomials\footnote{The mixed invariant polynomial
$\tilde F^R\w\tilde F^L$ is also allowed algebraically.
We however restrict our attention to the diagonal polynomials as it
suffices to illustrate the construction and comparison
of the standard chiral representatives. Note also that the central extension associated with the mixed polynomial identically vanishes when evaluated on the residual holomorphic and antiholomorphic ghosts $c^z=\xi(z)$ and $c^\bz = \bar{\xi}(\bz)$ of conformal gauge. This is reminiscent of what happens in the main text to the central extension associated with the pure Carroll anomaly after going to the BMS frame.}
\begin{equation}
\label{inv_polynomial_Weyl_lorentz}
    \tilde{\Delta}_4 = a_R \tilde{F}^R \w \tilde{F}^R + a_L \tilde{F}^{L} \w \tilde{F}^{L}  := a_R \tilde{\Delta}_4^R +  a_L \tilde{\Delta}_4^L  \, .
\end{equation}
Focusing on the right sector and using the horizontality
condition, we obtain
\begin{equation}
    0 = \big( F^{R}_{z\bz} \tilde{E}^z \w  \tilde{E}^\bz \big)^2  \stackrel{!}{=} \tilde{\Delta}_4^R = \tilde{d} ( \tilde{\o}^R \tilde{d} \tilde{\o}^R ) \, . 
\end{equation}
The vanishing follows from the graded anti-symmetry of the
generalized one-forms. We have therefore obtained another
solution of the total cocycle condition
\eqref{diff_2_cocycle}, namely 
\begin{equation}
\label{Weyl_Lorentz_cocycle}
    \tilde{\Delta}_3^R = \tilde{\o}^R \tilde{d} \tilde{\o}^R \, . 
\end{equation}
Its ghost-number-one component is an anomaly representative in the right
Weyl--Lorentz sector. The left-sector construction is
obtained in the same way.

\subsubsection*{Cohomological equivalence between the two anomaly channels}

As is well known, the standard gravitational anomaly representatives can
be transferred between the Weyl--Lorentz and
diffeomorphism sectors by adding suitable local
counterterms
\cite{Baulieu:1984pf,Bonora:1985cq,Baulieu:1989dg}.
We now have all the ingredients needed to exhibit this
mechanism explicitly for the two representatives
constructed above.

More precisely, we seek a generalized two-form
$\tilde \eta_2$ relating the holomorphic diffeomorphism
cocycle~\eqref{delta_3} to the right Weyl--Lorentz
cocycle~\eqref{Weyl_Lorentz_cocycle} through
\begin{equation}
\label{coho_eq}
    \tilde{\Delta}_3^R = -\tilde{\Delta}_3^{(z)} + \tilde{d} \tilde{\eta}_2 \, . 
\end{equation}
To establish this relation, we first substitute
\eqref{factorized_diff_algebra} into
\eqref{almost_factorized_horizontality}, which gives
\begin{equation}
    \left( - \pa_z \tilde{E}^z + \tilde{d} \vp + \tilde{\o}^R \right) \w \tilde{E}^z = 0 \, . 
\end{equation}
The generalized connection can consequently be written as
\begin{equation}
\label{explicit_generalized_sc}
    \tilde{\o}^R  = \pa_z \tilde{E}^z - \tilde{d} \vp + \tilde{E}^z (\pa_z \vp + \o^R_z) \, ,
\end{equation}
as can also be checked directly using the connection
components in \eqref{spin_connection_solved} and the
BRST transformations~\eqref{s_weyl_2D_gravity}.

Combining \eqref{factorized_diff_algebra} and
\eqref{explicit_generalized_sc}, we can compute
\begin{equation}
\label{coho_eq_Lorentz_diff}
    \tilde{\o}^R \tilde{d} \tilde{\o}^R = \pa_z \tilde{E}^z \tilde{d} (\pa_z \tilde{E}^z) - \tilde{d} \left(  \tilde{\o}^R \tilde{d} \vp - \tilde{E}^z \pa_z \tilde{E}^z (\pa_z \vp + \o^R_z)\right) \, . 
\end{equation}
Finally, rewriting  $
    \tilde{\Delta}_3^{(z)} = \tilde{E}^z \pa_z \tilde{E}^z \pa_z^2 \tilde{E}^z = - \pa_z \tilde{E}^z \tilde{d} (\pa_z \tilde{E}^z) 
$
proves the desired equivalence \eqref{coho_eq}. Thus, 
the diffeomorphism and Weyl--Lorentz representatives
describe the same anomaly channel, with the change of
representative implemented by a local counterterm.

\section{Cocycles and central charges}
\label{appendix_cocycles}

In this Appendix, closely following a Section of
\cite{Wetzstein:2025tqv}, we make explicit the connection
between ghost-number-two BRST cocycles and Lie algebra
$2$-cocycles. To illustrate this correspondence, we
derive the Virasoro central extension in both languages
and compare the resulting expressions. This comparison
also fixes the precise relation between the anomaly
coefficient and the central charge, providing a familiar
example of the identification used throughout the
main text.

\subsubsection*{In the Lie algebra language}

Let us begin with the standard treatment of the Virasoro algebra in the context of two-dimensional conformal field theory.

We work on the Riemann sphere, with complex coordinates $A=(z,\bz)$, and we focus exclusively on the holomorphic sector. The conserved current associated with an infinitesimal conformal transformation parametrized by $\epsilon(z)$ is $T(z) \epsilon(z)$, where $T(z)$ is the stress tensor. The correctly normalized operators generating the transformation $z \to z' = z - z^{n+1}$ are given by 
\begin{equation}
\label{def_Ln}
L_n = \frac{1}{2\pi i } \oint dz \, z^{n+1} T(z) \, . 
\end{equation}
The stress tensor then admits the Laurent expansion 
\begin{equation}
T(z) = \sum_n z^{-n-2} L_n \, .
\end{equation}

The conformal anomaly manifests itself in the operator product expansion of two stress tensors:
\begin{equation}
\label{stress_tensor_OPE}
T(z) T(w) = \frac{c/2}{(z-w)^4} + \frac{2}{(z-w)^2} T(w) + \frac{1}{(z-w)} \pa_w T(w) \,  .
\end{equation}
If $c \neq 0$,  the first term indicates that the stress tensor is no longer a conformal field of weight $2$, as it is classically. This means that quantum effects render its conformal transformation anomalous.
This conformal anomaly is characterized  by the central charge $c$.

We refer to this $c$ as a central charge because it appears in the central extension of the Witt algebra (the Lie algebra of vector fields on the circle), yielding the Virasoro algebra:
\begin{equation}
\label{virasoro_algebra}
[L_n , L_m ] = (n - m) L_{n+m} + \frac{c}{12} n (n^2 - 1 ) \delta_{n,-m} \, . 
\end{equation}
This commutation relation follows from combining \eqref{def_Ln} with the OPE \eqref{stress_tensor_OPE}. One can verify that this central extension is cohomologically non-trivial. In fact, central extensions of the Lie algebra $\text{Vect}(S^1)$ of smooth vector fields on the circle --- spanned by $v_n = - z^{n+1} \partial_z$ for $n \in \mathbb{Z}$ --- are classified by the cohomology group $H^2(\text{Vect}(S^1), \mathbb{C})$, which is generated by the Gelfand--Fuks $2$-cocycle. Let us make this more precise.

Let $K: \, \text{Vect}(S^1) \times \text{Vect}(S^1) \to \mathbb{C}$ be a bilinear antisymmetric map,  i.e. a $2$-cochain. Let $\gamma$ be the Lie algebra cohomology differential  which maps a $2$-cochain to a $3$-cochain as follows:
\begin{align}
\begin{split}
(\gamma K) (v_1,v_2,v_3) =& \  v_1 K (v_2,v_3) - v_2 K(v_1,v_3) + v_3 K(v_1,v_2) 
 \\
&- K ([v_1,v_2],v_3) +  K ([v_1,v_3],v_2) -  K ([v_2,v_3],v_1) \, .
\end{split}
\end{align}
Cohomologically non-trivial central extensions correspond to $2$-cochains $K$ that are $\gamma$-closed but not $\gamma$-exact. Let us now consider $K(v_n,v_m)= \delta_{n,-m}   n (n^2 - 1 )$, which is not $\gamma$-exact,  and compute: 
\begin{align}
\label{Lie_algebra_cocycle}
(\gamma K) (v_n,v_m,v_p) =& \  - z^{n+1} \pa_z \delta_{m,-p}   m (m^2 - 1 ) +  z^{m+1} \pa_z \delta_{n,-p}   n (n^2 - 1 ) - z^{p+1} \pa_z \delta_{n,-m}   n (n^2 - 1 ) 
\nn \\
&- K ([v_n,v_m],v_p) +  K ([v_n,v_p],v_m) -  K ([v_m,v_p],v_n)  
\nn \\
=& \    \delta_{n+m+p,0} \big(  -  (n - m)(n+m) ((n+m)^2 - 1 ) +  (n - p)(n+p) ((n+p)^2 - 1 )  
\nn \\
&- (m - p)(m + p) ((m + p)^2 - 1 ) \big) = 0 \, .
\end{align}
Here we have used the Lie bracket of the Witt algebra,  $[v_n,v_m] = (n-m) v_{n+m}$. 
This computation shows that $K=n (n^2 - 1 ) \delta_{n,-m} $ is indeed a non-trivial central extension of the Witt algebra. 

The factor $c/12$ in \eqref{virasoro_algebra} does not affect the cohomological argument, as it trivially commutes with all generators. The coefficient $1/12$ arises from the normalization in \eqref{def_Ln},  and the value of $c$ depends on the field content of the theory.
To state it clearly, a central extension is the \emph{product} of a central charge with a cocycle. This definition is unmodified for field-dependent cocycles, even though checking the Jacobi identity~\eqref{Lie_algebra_cocycle} is of course more intricate in this case. 

\subsubsection*{In the BRST language}
\label{appendix_B.2}

Let us now rederive the Virasoro central extension using
BRST techniques. In Appendix~\ref{appendix_riemann},
we obtained the nilpotent BRST operator governing the
residual conformal transformations by restricting the
BRST differential of two-dimensional conformal gravity
to the conformal gauge,
$\vp=\vpb=\tfrac{\Phi}{2}$ and $\m=0=\mb$.\footnote{
To connect with the preceding section where we
worked on the Riemann sphere, we can choose
$\exp\Phi=\frac{4}{(1+z\bar z)^2}$.}
In this gauge, the holomorphic and anti-holomorphic
ghosts reduce to $c^z=\xi^z=\xi(z)$ and
$c^\bz=\xi^\bz=\bar\xi(\bz)$, respectively.
Their BRST transformations follow by restricting
\eqref{s_ghost_2d_diff} to conformal gauge and are
given by
\begin{equation}
    s \xi^z = \xi^z \pa_z \xi^z \, , \qquad s \xi^\bz = \xi^\bz \bp \xi^\bz \, . 
\end{equation}
Allowing for locally well-defined vector fields on the sphere,  we conclude that $\xi^z(z)$ and $\xi^\bz(\bz)$ generate two copies of the Witt algebra. 

To see this explicitly, we expand the holomorphic vector ghost as
\begin{equation}
\label{ghost_mode_expansion}
\xi^z(z) = - \sum_n z^{n+1} \xi_n \, .
\end{equation}
The ghost modes $\xi_n$ thus multiply the circle vector fields $v_n = - z^{n+1} \pa_z$.
We can then use this expansion to compute
\begin{equation}
\begin{split}
\label{modes_BRST_transf}
s \xi^z = \xi^z  \pa_z \xi^z &= - \sum_{n,m} (m+1) \xi_n \xi_m z^{n+m+1} = - \sum_k \Big( \sum_{n+m=k} (m+1) \xi_n \xi_m \Big) z^{k+1} 
\nn \\
&\Longrightarrow \quad s \xi_k =  - \sum_{n+m=k} (m+1) \xi_n \xi_m \, .
\end{split}
\end{equation}
Using the anti-commuting nature of the $\xi_n$, we can split the sum symmetrically and write
\begin{equation}
\label{witt_structure_constants}
s \xi_k = \frac{1}{2}  \sum_{n+m=k} (n-m) \xi_n \xi_m := \frac{1}{2} \sum_{n,m} f_{knm} \xi_n \xi_m \,  .
\end{equation}
The structure constants  $f_{knm} = (n-m) \delta_{k,n+m}$ reproduce the Witt algebra $[v_n,v_m] = f_{knm} v_k = (n-m) v_{n+m}$.  An identical computation holds for the $\bar{\xi}_n$ modes,  yielding
\begin{equation}
\label{Witt_2-copies}
[v_n,v_m]   = (n-m) v_{n+m} \, , \qquad  [v_n, \bar{v}_m] = 0 \, ,   \qquad  [\bar{v}_n,\bar{v}_m]   = (n-m) \bar{v}_{n+m} \, . 
\end{equation}
This expresses the factorization between left- and right-moving sectors and we now exclusively focus on the right holomorphic sector.

To derive the Virasoro central extension in that sector, we need the BRST $2$-cocycle structure, which we claim encodes the same algebraic structure as the Lie algebra $2$-cocycle discussed in the previous section.  
The Virasoro BRST $2$-cocycle was derived in \eqref{Virasoro_2_cocycle} and takes the form   
\begin{equation}
\label{BRST-2-cocycle_Vir}
\Delta^2_{1,\text{Vir}} = dz \, \pa_z \xi^z \pa^2_z \xi^z \quad \text{with} \quad s \Delta^2_{1,\text{Vir}} = - d (\xi^z \pa_z \xi^z \pa_z^2 \xi^z) \, . 
\end{equation}
The generalized cocycle \eqref{delta_3} from which it originates is defined up to an overall multiplicative anomaly coefficient $\mathfrak{c}$, which reflects the model-dependent normalization of the anomaly. The relevant quantity to be compared with a central extension is therefore the integral of $\Delta^2_{1,\text{Vir}}$ over a circle, multiplied by $\mathfrak{c}$.

Using the normalized contour integral
$\oint dz/(2\pi i)$ and defining $\mathfrak c$
with respect to this normalization, we thus consider
\begin{equation}
\label{cohomology_homomorphism}
\begin{aligned}
    \frac{\mathfrak c}{2\pi i}
    \oint dz\,\pa_z\xi^z\,\pa_z^2\xi^z
    &=
    \mathfrak c\sum_{n,m}
    (n+1)m(m+1)\,\xi_n\xi_m
    \oint\frac{dz}{2\pi i}\,z^{n+m-1}
    \\
    &=
    \mathfrak c\sum_{n,m}
    (n+1)m(m+1)\,\xi_n\xi_m
    \delta_{n+m,0}
    \\
    &=
    \mathfrak c\sum_n
    n(n^2-1)\,\xi_n\xi_{-n}
    \, .
\end{aligned}
\end{equation}
This equation reproduces the
characteristic factor $n(n^2-1)$ of the non-trivial
Virasoro central extension. To identify its coefficient,
we use the same ghost encoding as in the main text.
The central term in \eqref{virasoro_algebra} is encoded by
\begin{equation}
    K_{\mathrm{Vir}}
    =
    \frac12\sum_{n,m}
    \frac{c}{12}\,
    n(n^2-1)\delta_{n+m,0}\,\xi_n\xi_m
    =
    \frac{c}{24}\sum_n
    n(n^2-1)\,\xi_n\xi_{-n}
    \, .
\end{equation}
Comparing this expression with
\eqref{cohomology_homomorphism} therefore gives
\begin{equation}
    \boxed{c=24\,\mathfrak c\, .}
\end{equation}
Thus, with the chosen normalization of the cocycle and
contour integral, the anomaly coefficient $\mathfrak c$
directly determines the Virasoro central charge.

Furthermore, the link between the local BRST consistency condition in \eqref{BRST-2-cocycle_Vir} and the Lie algebra cocycle condition  \eqref{Lie_algebra_cocycle} is revealed by noting that
\begin{equation}
\begin{split}
    s \Delta^2_{1,\text{Vir}} = d \Delta_{0,\text{Vir}}^3 \qquad &\iff \qquad s \sum_{n} \xi_n \xi_{-n} n (n^2-1) = 0 \, .
    \end{split}
\end{equation}
Then, using \eqref{modes_BRST_transf}, we can compute the sum explicitly, 
\begin{equation}
    \begin{aligned}
        s \sum_{n} \xi_n &\xi_{-n} n (n^2-1) = \frac{1}{2}  \sum_n \Big( \sum_{k+r=n} (k-r) \xi_k \xi_r \xi_{-n} - \sum_{k+r=-n}(k-r) \xi_k \xi_r \xi_{n} \Big) n(n^2-1) 
        \nn \\
        &= \sum_{k,r,n} (r-k) n (n^2-1)\;\xi_k\xi_r\xi_n\;\delta_{k+r+n,0}
        \nn \\
        &= \frac{1}{3} \sum_{k,r,n} \Big( (r-k) n (n^2-1) - (n-k) r (r^2-1) - (r-n) k (k^2-1) \Big) \;\xi_k\xi_r\xi_n\;\delta_{k+r+n,0}
        \nn \\
        &=0 \, .
    \end{aligned}
\end{equation}
This expression vanishes by the same polynomial identity
that ensures $\gamma K=0$ in
\eqref{Lie_algebra_cocycle}. The BRST consistency
condition thus encodes precisely the Lie algebra
$2$-cocycle condition for
$K(v_n,v_m)=n(n^2-1)\delta_{n,-m}$, making explicit
the connection between the local BRST cohomology
$H^2_1(s\mid d)$ at ghost number two and the Lie algebra
cohomology $H^2(\mathrm{Vect}(S^1),\mathbb C)$.

\section{Completeness of the anomaly classification} \label{Appendix_exhaustive}

We establish the exhaustivity of the classification in
two steps, corresponding to the maps
\begin{equation}
    H^1_2(\hat s\mid d;\mathcal A_{\mathrm{cov,small}})
    \longrightarrow
    H^1_2(\hat s\mid d;\mathcal A_{\mathrm{cov}})
    \longrightarrow
    H^1_2(s\mid d;\mathcal A)
    \, .
\end{equation}
We first prove that the first map is an isomorphism by
a finite calculation in the covariant algebra. We then
establish the second isomorphism by reducing the full
total differential to generalized connections and
curvature tensors. This second step requires a separate
argument as neither the first isomorphism nor the relation
$\hat s=s-\mathcal L_\xi$ is sufficient to establish it.

The choice of coefficient algebras is essential to both
steps. In particular, the proof for the full complex is
local in spacetime and in the space of invertible
coframes, and allows smooth dependence on the
undifferentiated coframe components.

\subsubsection*{Reduction to the covariant small algebra}

We begin by determining the most general field and
derivative dependence of a diffeomorphism-covariant
local form
$a^1_2\in\mathcal A_{\mathrm{cov}}^{1,2}$
that can represent a non-trivial cohomology class.

Any such two-form can be written as
\begin{equation}
\label{D2}
    a^1_2
    =
    a_{01}\,e^0\w e^1
    =
    a_{01}\,\vol
    \, .
\end{equation}
Its coefficient $a_{01}$ must be a diffeomorphism
scalar, so all world indices must be contracted.
Moreover, ghost number one requires it to be linear
in $\hat\sigma$, $\hat\lambda$, or their derivatives.

We first remove derivatives of the ghosts by integration
by parts. The required identities follow from the
non-holonomy relations \eqref{non_holo} and their
expression in terms of the Weyl and boost connections.
For an even scalar $f$, we have
\begin{equation}
    d(fe^1)
    =
    (\pa_0f-A_0f)\vol
    \, ,
    \qquad
    d(fe^0)
    =
    \bigl(-\pa_1f+(A_1-\o_0)f\bigr)\vol
    \, ,
\end{equation}
where in this section $\pa_M=e_M$ denotes a frame derivative.
The corresponding identities for an odd scalar follow
by accounting for the total-degree signs in the action
of $d$. Modulo total derivatives, these relations give
the integration-by-parts rules
\begin{equation}
\label{ibp}
    (\pa_0f)\vol
    \simeq
    A_0f\vol
    \, ,
    \qquad
    (\pa_1f)\vol
    \simeq
    (A_1-\o_0)f\vol
    \, .
\end{equation}
Repeated integration by parts therefore allows us to
choose a representative with undifferentiated ghosts,
\begin{equation}
\label{ansatz1}
    a^1_2
    =
    \bigl(\hat\sigma P+\hat\lambda Q\bigr)\vol
    \, .
\end{equation}

We next determine the possible coframe dependence of
the ghost-number-zero scalars $P$ and $Q$. First, the
undifferentiated coframe supplies no independent
diffeomorphism scalar, since its world indices must be
contracted. For example,
\begin{equation}
    e_M{}^a e_N{}^b A_a\omega_b
    =
    A_M\omega_N
    \, ,
\end{equation}
whereas $e_M{}^a e_N{}^b$ alone is not a scalar
coefficient.

Then, the covariant information carried by derivatives of the
coframe is contained in its non-holonomy and iterated
frame derivatives. To see this, consider the jets of
the coframe components $e^M=e^M{}_a dx^a$. They admit
the decomposition
\begin{equation}
\label{jetdecomposition}
\begin{aligned}
    \partial_{a_1}\cdots\partial_{a_k}e^M{}_b
=\partial_{(a_1}\cdots\partial_{a_k}e^M{}_{b)}+
    \frac{1}{k+1}\sum_{j=1}^k
    \partial_{a_1}\cdots
    \widehat{\partial_{a_j}}
    \cdots\partial_{a_k}
    (de^M)_{a_jb}
    \, .
\end{aligned}
\end{equation}
Here the hat denotes omission, and the parentheses
symmetrize all $k+1$ world indices. At a point,
coordinate transformations whose Jacobian is the
identity can be used, recursively in derivative order,
to remove the completely symmetric coframe jets.
The remaining covariant data are therefore contained
in the second term of \eqref{jetdecomposition}, which
can be entirely expressed through the non-holonomy and its
iterated frame derivatives.

Using the torsion-free relations, we can consequently
express $P$ and $Q$ as polynomials in
\begin{equation}
    A_M,\qquad \omega_M,\qquad
    \partial_NA_M,\qquad \partial_N\omega_M,\qquad
    \partial_P\partial_NA_M,\qquad\ldots
    \, .
\end{equation}
Each monomial in these variables has a definite Weyl
weight, and the polynomial assumption ensures that
$P$ and $Q$ are finite sums of homogeneous terms.

We can now use a Weyl-weight argument to further
restrict the terms that contribute to the cohomology.
Let $W$ denote the generator of constant Weyl
rescalings, whose eigenvalues are the Weyl weights
$w$. The weights relevant here are
\begin{equation}
    w(e^M)=-1
    \, ,
    \qquad
    w(\pa_M)=w(A_M)=w(\o_M)=1
    \, ,
    \qquad
    w(\hat\sigma)=w(\hat\lambda)=0
    \, .
\end{equation}
For either $q=s$ or $q=\hat s$, the Weyl-weight
operator satisfies
\begin{equation}
\label{Weyl_operator}
    W=\{q,h_W\}
    \, ,
\end{equation}
where
$h_W=\frac{\pa}{\pa\hat\sigma}$
is an odd derivative acting only on the
undifferentiated Weyl ghost, with its derivatives
treated as independent jet variables. It thus also satisfies
$\{d,h_W\}=0$. Since $[W,q]=[W,d]=0$, the consistency
equation decomposes into independent equations at
each Weyl weight.

Consider a homogeneous local form $\Delta^1_2$ of
weight $w$ satisfying
$q\Delta^1_2=d\Delta^2_1$. The above identities give
\begin{equation}
\begin{aligned}
    w\Delta^1_2
    &=
    q(h_W\Delta^1_2)+h_W(q\Delta^1_2)
    \\
    &=
    q(h_W\Delta^1_2)-d(h_W\Delta^2_1)
    \, .
\end{aligned}
\end{equation}
For $w\neq0$, this expresses $\Delta^1_2$ as a BRST
coboundary modulo $d$, with primitives in the same
allowed local algebra. Only homogeneous cocycles of
vanishing Weyl weight can therefore contribute
non-trivially to
$H^1_2(\hat s\mid d;\mathcal A_{\mathrm{cov}})$.

Combining the above reductions, we can choose a
representative of the form
\begin{equation}
\label{ansatz2}
    a^1_2
    =
    \bigl(\hat\sigma P+\hat\lambda Q\bigr)\vol
    \, ,
\end{equation}
where $P$ and $Q$ are polynomials of Weyl weight two.
Their complete basis consists of
\begin{itemize}[nosep]
    \item the ten quadratic monomials in
    $A_M,\omega_M$;
    \item the eight first frame derivatives
    $\partial_MA_N$ and $\partial_M\omega_N$.
\end{itemize}
The general Ansatz thus contains $36$ coefficients
before imposing the BRST consistency condition.

Likewise, every weight-zero covariant counterterm can
be written, modulo $d$, as
\begin{equation}
\label{ct}
    b^0_2
    =
    B(A_M,\omega_M)\vol
    \, ,
\end{equation}
with $B$ a homogeneous quadratic polynomial. Indeed,
terms linear in a first frame derivative reduce to
quadratic terms by \eqref{ibp}. There are therefore
ten independent counterterm coefficients.

To impose the consistency condition
$\hat s a^1_2=0$ modulo $d$, we need the component
transformations following from
\eqref{s_internal_fields},
\begin{equation}
\label{fourbrst}
\begin{aligned}
    \hat s A_0
    &=
    (\partial_0+A_0)\hat\sigma
    \, ,
    &\qquad
    \hat s A_1
    &=
    (\partial_1+A_1)\hat\sigma
    +A_0\hat\lambda
    \, ,
    \\
    \hat s\omega_0
    &=
    \partial_0\hat\lambda+\omega_0\hat\sigma
    \, ,
    &\qquad
    \hat s\omega_1
    &=
    \partial_1\hat\lambda+\omega_1\hat\sigma
    +\omega_0\hat\lambda \,,
\end{aligned}
\end{equation}
and $\hat s\vol=-2\hat\sigma\vol$. For a scalar local function $X$, the transformation of
its frame derivative is given by
\begin{equation}
\label{derivativebrst}
    \hat s(\partial_MX)
    =
    \hat\sigma\,\partial_MX
    +
    \hat\lambda\,\delta_M^1\partial_0X
    +
    \partial_M(\hat sX)
    \, .
\end{equation}

Before solving the consistency condition, we can use the transformations \eqref{fourbrst} on the
counterterms~\eqref{ct} to eliminate ten combinations of the
derivative terms in $a^1_2$, at the cost of shifting its
quadratic coefficients. For example, the term
$\hat\sigma\,\pa_0 A_0\,\vol$ can be transferred to
$\hat\sigma A_0^2\,\vol$ using
\begin{equation}
    \frac12\hat s(A_0^2\vol) =
    (\pa_0\hat\sigma)A_0\vol =
    \bigl(
        -\hat\sigma\,\pa_0A_0
        +\hat\sigma A_0^2
    \bigr)\vol
    -
    d(\hat\sigma A_0e^1)
    \, .
\end{equation}
The same procedure applies to the ten derivative
combinations listed in
Table~\ref{tab:covariant-counterterms}. Each term
$\mathcal T\,\vol$ can be eliminated by adding the
variation of the corresponding counterterm $B\,\vol$,
while retaining the resulting quadratic terms in
the Ansatz.

\begin{table}[htbp]
    \centering
    \renewcommand{\arraystretch}{1.4}
    \begin{tabular}{c|l}
        $B$ & $\mathcal T$ \\ \hline
        $\frac12 A_0^2$
        & $\hat\sigma\,\partial_0A_0$ \\
        $\frac12 A_1^2$
        & $\hat\sigma\,\partial_1A_1$ \\
        $\frac12\omega_0^2$
        & $\hat\lambda\,\partial_0\omega_0$ \\
        $\frac12\omega_1^2$
        & $\hat\lambda\,\partial_1\omega_1$ \\
        $A_0A_1$
        & $\hat\sigma(\partial_0A_1+\partial_1A_0)$ \\
        $\omega_0\omega_1$
        & $\hat\lambda
           (\partial_0\omega_1+\partial_1\omega_0)$ \\
        $A_0\omega_0$
        & $\hat\sigma\,\partial_0\omega_0
           +\hat\lambda\,\partial_0A_0$ \\
        $A_0\omega_1$
        & $\hat\sigma\,\partial_0\omega_1
           +\hat\lambda\,\partial_1A_0$ \\
        $A_1\omega_0$
        & $\hat\sigma\,\partial_1\omega_0
           +\hat\lambda\,\partial_0A_1$ \\
        $A_1\omega_1$
        & $\hat\sigma\,\partial_1\omega_1
           +\hat\lambda\,\partial_1A_1$
    \end{tabular}
    \caption{Derivative combinations eliminated by
    quadratic covariant counterterms. Each row satisfies
    $\hat s(B\vol)\equiv-\mathcal T\vol
    +\text{terms quadratic in }A_M,\omega_M$
    modulo $d$.}
    \label{tab:covariant-counterterms}
\end{table}

These ten combinations are linearly independent among
the sixteen derivative terms, leaving six independent
derivative structures.

The consistency condition further restricts these
remaining structures. For example, using
\eqref{fourbrst}, \eqref{derivativebrst} and integration
by parts, we can isolate the terms containing second
frame derivatives of the ghosts in the variation of
$(\hat\sigma\,\pa_0\o_0
-\hat\lambda\,\pa_0A_0)\vol$.
This gives
\begin{equation}
\label{D17}
\begin{aligned}
    \hat s\left[
        \bigl(
            \hat\sigma\,\pa_0\o_0
            -
            \hat\lambda\,\pa_0A_0
        \bigr)\vol
    \right]
    ={}&
    -2\hat\sigma\,\pa_0^2\hat\lambda\,\vol + (\dots)
    \, ,
\end{aligned}
\end{equation}
where $(\dots)$ represents terms with at most one derivative on the ghosts, modulo $d$.
The Euler derivative of this expression with respect
to $\hat\sigma$, $\delta/\delta \hat{\sigma}$, contains a term proportional to
$\partial_0^2\hat\lambda$. This term cannot be canceled
by the lower-derivative contributions or by the
variation of quadratic polynomials. Since Euler
derivatives annihilate total derivatives, consistency
requires the coefficient of this structure in
$a^1_2$ to vanish.

The same reasoning excludes the two combinations
\begin{equation}
    \bigl(
        \hat\sigma\,\partial_1\omega_1
        -
        \hat\lambda\,\partial_1A_1
    \bigr)\,\vol
    \, ,
    \qquad \bigl(
        \hat\sigma
        (\partial_0\omega_1+\partial_1\omega_0)
        -
        \hat\lambda
        (\partial_0A_1+\partial_1A_0)
    \bigr)\,\vol
    \, .
\end{equation}

The derivative dependence of a consistent
representative can therefore be chosen as a linear
combination of the three structures
\begin{equation}
\label{threederivatives}
\begin{aligned}
    &\hat\sigma
    (\partial_0A_1-\partial_1A_0)\,\vol
    \, ,
    \\
    &\hat\lambda
    (\partial_0\omega_1-\partial_1\omega_0)\,\vol
    \, ,
    \\
    &\bigl(
        \hat\sigma
        (\partial_0\omega_1-\partial_1\omega_0)
        +
        \hat\lambda
        (\partial_0A_1-\partial_1A_0)
    \bigr)\,\vol
    \, .
\end{aligned}
\end{equation}
These admit the consistent completions
\begin{equation}
\label{completions}
    \hat\sigma F
    \, ,
    \qquad
    \hat\lambda R
    \, ,
    \qquad
    \hat\sigma R+\hat\lambda F
    \, ,
\end{equation}
which represent the three anomaly classes already
obtained in
$H^1_2(\hat s\mid d;\mathcal A_{\mathrm{cov,small}})$
in Section~\ref{section_internal_anomalies}.
The completions include quadratic connection terms
because, for example,
$F = \bigl( \partial_0A_1-\partial_1A_0-A_0\omega_0 \bigr)\,\vol$\,.

It remains to establish that these consistent
completions are unique. Any other consistent
expression with the same derivative terms would
differ from \eqref{completions} by a purely quadratic
cocycle. We must therefore show that an expression
of the form
\begin{equation}
\label{quadratic_a12}
    \bigl(\hat\sigma P+\hat\lambda Q\bigr)\,\vol
\end{equation}
can satisfy the consistency condition only if
$P=Q=0$, where $P$ and $Q$ are homogeneous quadratic
polynomials in $A_M,\omega_M$\,,. Here they describe
possible additions to the curvature completions,
beyond the quadratic terms already contained in
$F$ and $R$\,.

The BRST variation of \eqref{quadratic_a12} contains
three types of terms involving first frame derivatives
of the ghosts. After integration by parts, and up to terms without derivatives
of the ghosts, these contributions take the form
\begin{equation}
\label{BRST_var_quadratic}
    \sum_{M=0,1}\Big(
        P_{A_M}\,
        \hat\sigma\,\partial_M\hat\sigma
        +
        \bigl(P_{\omega_M}+Q_{A_M}\bigr)
        \hat\sigma\,\partial_M\hat\lambda
        +
        Q_{\omega_M}\,
        \hat\lambda\,\partial_M\hat\lambda
    \Big)\,\vol
    \, ,
\end{equation}
where
\begin{equation}
    P_{A_M}:=\frac{\pa P}{\pa A_M}
    \, ,
    \qquad
    P_{\omega_M}:=\frac{\pa P}{\pa\omega_M}
    \, ,
\end{equation}
and analogously for $Q$.

These independent ghost-derivative structures cannot
be absorbed into a total derivative or canceled by
the remaining contributions. Their coefficients must
therefore vanish, giving, for $M=0,1$,
\begin{equation}
\label{quadraticconstraints}
    P_{A_M}=0
    \, ,
    \qquad
    Q_{\omega_M}=0
    \, ,
    \qquad
    P_{\omega_M}+Q_{A_M}=0
    \, .
\end{equation}
The first two conditions imply
$P=P(\omega_M)$ and $Q=Q(A_M)$.
The last condition then equates a homogeneous linear
function of the $\omega$ variables to one of the
independent $A$ variables. Both must therefore
vanish, and homogeneity implies $P=Q=0$\,.

Every class in
$H^1_2(\hat s\mid d;\mathcal A_{\mathrm{cov}})$
thus admits a representative of the form
\begin{equation}
\label{ansatz3}
    \Delta^1_2
    =
    a_1\,\hat\lambda R
    +
    a_2\,\hat\sigma F
    +
    \frac{a_3}{2}
    \bigl(\hat\sigma R+\hat\lambda F\bigr)
    \, ,
\end{equation}
where $a_1,a_2,a_3$ are undetermined anomaly
coefficients. The factor of $1/2$ in the mixed term
preserves the normalization used in the main text,
since $\hat\sigma R$ and $\hat\lambda F$ are
cohomologically equivalent.

To establish the nontriviality and independence of
these representatives, suppose that there exists a $B$ such that
\eqref{ansatz3} equals $\hat s(B\,\vol)$ modulo $d$.
After integration by parts, both sides contain only
undifferentiated ghosts, so their coefficients can be
compared directly.
Table~\ref{tab:covariant-counterterms} shows that the
counterterms produce equal coefficients for the
paired derivative structures, whereas the three
combinations in \eqref{threederivatives} require
opposite coefficients. Consequently,
\eqref{ansatz3} is a trivial cocycle only when all
three anomaly coefficients vanish.

Finally, using \eqref{equivalent_anomaly} to compare
\eqref{ansatz3} with \eqref{span_small} establishes
the announced isomorphism. This proves \eqref{full_covariant_span} of the main text,
\begin{equation}
\label{cov_calculation}
    H^1_2(\hat s\mid d;\mathcal A_{\mathrm{cov}})
    =
    \operatorname{span}_{\mathbb R} \left\{
        [\hat\lambda F],\
        [\hat\sigma F],\
        [\hat\lambda R]
    \right\}
    \, .
\end{equation}

\subsubsection*{Comparison with the full BRST complex}

Having established the classification in the covariant
internal complex, we now prove that it also exhausts
the full cohomology
$H^1_2(s\mid d;\mathcal A)$.
This requires controlling both possible additional
cocycles involving diffeomorphism ghosts and possible
additional counterterms in the full local algebra.

We first recall how the map between the two
cohomologies is defined. On diffeomorphism-covariant
forms, with the internal ghosts transforming as
scalars under diffeomorphisms, we have
$s=\hat s+\mathcal L_\xi$.
Since the Lie derivative of a spacetime two-form is
a total derivative, an internal consistency condition
implies a full one,
\begin{equation}
    \hat s a^1_2=d a^2_1
    \qquad\Longrightarrow\qquad
    s a^1_2
    =
    d\bigl(a^2_1-\iota_\xi a^1_2\bigr)
    \, .
\end{equation}
Likewise, for a covariant counterterm $\eta^0_2$,
\begin{equation}
    \hat s\eta^0_2+d\eta^1_1
    =
    s\eta^0_2
    +
    d\bigl(\eta^1_1+\iota_\xi\eta^0_2\bigr)
    \, .
\end{equation}
The map
\begin{equation}
\label{map}
    f:
    H^1_2(\hat s\mid d;\mathcal A_{\mathrm{cov}})
    \longrightarrow
    H^1_2(s\mid d;\mathcal A)
\end{equation}
is therefore well defined.

To establish that this map is an isomorphism, we
must prove two further statements. Every full
cohomology class must admit a representative coming
from the covariant internal complex, and no
non-trivial internal class may become trivial through
a counterterm admitted only in the full algebra.
We establish both statements by reducing the full
complex to a smaller set of generalized connections
and curvature tensors.

\subsubsection*{Descent and the total differential}

It is convenient to perform this reduction using the
total differential $\tilde d=d+s$, whose cohomology
keeps track of the complete descent. Locally, the
algebraic Poincaré lemma gives
\begin{equation}
\label{descentiso}
    H^1_2(s\mid d;\mathcal A)
    \simeq
    H^3(\tilde d;\tilde{\mathcal A})
    \, ,
\end{equation}
where $\tilde{\mathcal A}$ denotes the corresponding
algebra of local generalized forms.

Indeed, a relative cocycle can be completed to a
descent satisfying
\begin{equation}
    s a^1_2 + d a^2_1 = 0
    \, ,
    \qquad
    s a^2_1 + d a^3_0 = 0 
    \, ,
    \qquad
    s a^3_0=0
    \, .
\end{equation}
So the generalized three-form $\tilde a_3 = a^1_2+a^2_1+a^3_0$
is $\tilde d$-closed. Conversely, its
ghost-number-one, form-degree-two component gives a
relative cocycle. 

To apply this local descent argument in the presence
of the torsion constraints \eqref{cl_torsionless}, we first express the
constrained sources through unconstrained local
fields. In the Beltrami parametrization \eqref{Carroll_beltrami}, 
\begin{equation}
    e^0=N(du+\kappa\,d\phi)
    \, ,
    \qquad
    e^1=\rho(d\phi+\mu\,du)
    \, ,
\end{equation}
we can take
$N,\rho,\kappa,\mu,A_\phi,\omega_\phi$
as independent fields on a patch where
$N\rho(1-\kappa\mu)\neq0$.
Indeed, the torsion-free conditions determine the remaining
connection components, as in \eqref{Weyl_connection_torsion_free} and \eqref{boost_connexion_torsion_free}.
The algebraic Poincaré lemma is applied in this
unconstrained parametrization, on a sufficiently
small spacetime and coframe-space patch and within
the coefficient algebra specified above.
The general descent and contractible-pair results
used in the following construction can be found in Lemmas~3.1 and~5.1 of \cite{Brandt}.

\subsubsection*{Generalized connections and covariant tensors}

We now identify the variables that will remain after
the reduction. The relevant generalized one-forms are $\tilde e^M$, $\tilde A$ and $\tilde\omega$ as given in \eqref{tilded_gen_forms}.
The horizontality conditions for their generalized curvatures take the form~\eqref{tilde_horizontaly}, that is 
\begin{equation}
    \begin{aligned}
    \tilde{T}^0 &= \tilde d \tilde e^0 + \tilde \omega \w \tilde e^1 + \tilde A \w \tilde e^0 = 0  \, , &\qquad \tilde T^1 &= \tilde d \tilde e^1 + \tilde A \w \tilde e^1  = 0  \, ,
    \\
        \tilde F
    &=
    \exp(\iota_\xi)F
    =
    -\mathcal F\,\tilde e^0 \w \tilde e^1
    \, ,
    &\qquad 
    \tilde R
    &=
    \exp(\iota_\xi)R
    =
    -\mathcal R\,\tilde e^0 \w \tilde e^1
    \, ,
    \end{aligned}
\end{equation}
where $F=-\mathcal F\,e^0\wedge e^1$ and $R=-\mathcal R\,e^0\wedge e^1$\,.
These yield the closed system
\begin{equation}
\label{reducedstructure}
\begin{aligned}
    \tilde d\tilde e^0
    &=
    -\tilde A \w \tilde e^0-\tilde\omega \w \tilde e^1
    \, ,
    &\qquad
    \tilde d\tilde e^1
    &=
    -\tilde A \w \tilde e^1
    \, ,
    \\
    \tilde d\tilde A
    &=
    \tilde F
    =-\mathcal F\,\tilde e^0 \w \tilde e^1 \, ,
    &\qquad
    \tilde d\tilde\omega
    &=
    \tilde R =
    -\mathcal R\,\tilde e^0 \w \tilde e^1
    \, .
\end{aligned}
\end{equation}
All four generalized one-forms have odd total degree
and square to zero. In particular, by the horizontality conditions, 
\begin{equation}
\label{squared_curv}
    \tilde F^2
    =
    \tilde F\tilde R
    =
    \tilde R^2
    =
    0
    \, .
\end{equation}

Besides these one-forms, we retain the curvature
scalars $\mathcal F,\mathcal R$ and their independent
iterated covariant derivatives. We now specify these
derivatives and explain why the retained variables
close under $\tilde d$.

Let $W$ denote the Weyl-weight operator \eqref{Weyl_operator} and $\mathcal B$ the operator describing the Carroll
boost action on the frame indices of a covariant
tensor $T$. Its internal BRST transformation can
then be written as 
\begin{equation}
    \hat sT
    =
    \hat\sigma\,WT+\hat\lambda\,\mathcal BT
    \, .
\end{equation}
The corresponding frame covariant derivative is
\begin{equation}
\label{covderivative}
    \mathscr D_M T
    :=
    \partial_MT-A_MWT-\omega_M\mathcal BT
    \, .
\end{equation}
For instance, both curvature scalars have Weyl weight two and are
boost invariant, thus 
\begin{equation}
    \mathscr D_M\mathcal F
    =
    \partial_M\mathcal F-2A_M\mathcal F
    \, , \qquad \mathscr D_M\mathcal R
    =
    \partial_M\mathcal R-2A_M\mathcal R \, . 
\end{equation}

At higher derivative order, the operators also act
on the frame indices carried by the derivatives.
For example, \eqref{derivativebrst} gives
\begin{equation}
\begin{aligned}
    \hat s(\mathscr D_0\mathcal F)
    &=
    3\hat\sigma\,\mathscr D_0\mathcal F
    \, ,
    \\
    \hat s(\mathscr D_1\mathcal F)
    &=
    3\hat\sigma\,\mathscr D_1\mathcal F
    +
    \hat\lambda\,\mathscr D_0\mathcal F
    \, .
\end{aligned}
\end{equation}
More generally, a tensor obtained by applying $k$
covariant derivatives to either curvature scalar has
Weyl weight $2+k$. The boost operator acts by
replacing each derivative index equal to $1$ by $0$,
one at a time, with coefficient $+1$. 

Since antisymmetrized
derivatives reduce to lower-order expressions through
the torsion-free identity\footnote{This identity only concerns covariant derivatives as
the ordinary frame derivatives instead satisfy the
non-holonomy relation~\eqref{non_holo}.}
\begin{equation}
\label{comm}
    [\mathscr D_0,\mathscr D_1]T
    =
    \mathcal F\,WT + \mathcal R\,\mathcal BT
    \, ,
\end{equation}
where the connection acts on derivative indices as
well, we can choose symmetrized covariant derivatives as
the independent tensor variables.

For every retained tensor, the full total differential
takes the form
\begin{equation}
\label{DT}
    \tilde dT
    =
    \tilde e^M\mathscr D_MT
    +
    \tilde A\,WT
    +
    \tilde\omega\,\mathcal BT
    \, ,
\end{equation}
where any nonsymmetrized derivatives on the
right-hand side can be removed using the commutator \eqref{comm}.
Indeed, one has $
    sT
    =
    \xi^a\partial_aT
    +
    \hat\sigma\,WT
    +
    \hat\lambda\,\mathcal BT$\,, 
 so substituting \eqref{tilded_gen_forms} and
\eqref{covderivative} into \eqref{DT} reproduces
$dT+sT$\,. 

By \eqref{reducedstructure} and \eqref{DT}, the differential $\tilde{d}$ closes on the four
generalized one-forms and the independent curvature
tensors.\footnote{Note that in two dimensions,
the three-form Bianchi identities impose no
additional constraints on these curvature variables.} We denote this complete set of retained
variables by $\mathscr Z$. This closure is essential for
eliminating the remaining jet variables. 

\subsubsection*{Reconstruction of the local jet coordinates}

We next organize the remaining variables into pairs.
This construction specializes the change of jet
coordinates described in Section~3 of \cite{BBHEYM}
to the present torsion-free Carrollian complex.

Let $\mathscr U^\alpha$ collect the completely symmetric source
jets,
\begin{equation}
\label{U}
    \{\mathscr U^\alpha\} = \Bigl\{
        \partial_{(a_1}\cdots\partial_{a_k}
        e^M{}_{b)},
        \ \partial_{(a_1}\cdots\partial_{a_k}
        A_{b)},
        \ \partial_{(a_1}\cdots\partial_{a_k}
        \omega_{b)}
        \ ;\ k=0,1,\ldots
    \Bigr\} \, . 
\end{equation}
At $k=0$, these include the undifferentiated source
components. We then define
\begin{equation}
\label{explicit_V}
    \{\mathscr V^\alpha\} = \Bigl\{
        \partial_{(a_1}\cdots\partial_{a_k}
        \tilde{d} e^M{}_{b)},
        \ \partial_{(a_1}\cdots\partial_{a_k}
        \tilde{d} A_{b)},
        \ \partial_{(a_1}\cdots\partial_{a_k}
        \tilde{d} \omega_{b)}
        \ ;\ k=0,1,\ldots
    \Bigr\} \, ,  
\end{equation}
such that 
\begin{equation}
\label{V}
    \mathscr V^\alpha=\tilde d\mathscr U^\alpha
    \, .
\end{equation}
Nilpotency immediately gives
$\tilde d\mathscr V^\alpha=0$.
To use these as contractible pairs, we must verify that $(\mathscr U,\mathscr V,\mathscr Z)$ form independent local
coordinates. We do this by reconstructing the
original source and ghost jets from them.
Together with the closure of $\tilde{d}$ on $\mathscr Z$
established above, this will verify the hypotheses
of Lemma~5.1 of \cite{Brandt}. The lemma then ensures
that every class in
$H^3(\tilde d;\tilde{\mathcal A})$
admits a representative depending only on $\mathscr Z$\,,
with its dependence on $\mathscr U^\alpha$ and $\mathscr V^\alpha$
removable by a $\tilde d$-exact term.

For the even source variables, the construction is
already apparent at first derivative order. We have
\begin{equation}
\begin{aligned}
    \partial_ae^M{}_b
    &=
    \partial_{(a}e^M{}_{b)}
    +
    \frac12(de^M)_{ab}
    \, ,
    \\
    \partial_aA_b
    &=
    \partial_{(a}A_{b)}
    +
    \frac12F_{ab}
    \, ,
    \\
    \partial_a\omega_b
    &=
    \partial_{(a}\omega_{b)}
    +
    \frac12R_{ab}
    \, .
\end{aligned}
\end{equation}
The symmetric parts belong to $\mathscr U$\,. The antisymmetric
parts of the coframe derivatives are fixed by the
torsion-free conditions, and those of the connection
derivatives are determined by the curvature scalars
in~$\mathscr Z$\,. Thus all first derivatives of the sources
can be reconstructed from the symmetric jets,
the undifferentiated sources and the curvature
scalars.

At higher orders, we apply
\eqref{jetdecomposition} recursively, expressing
the antisymmetric parts of the coframe and connection
derivatives through the torsion-free conditions
and the curvatures, respectively. Derivatives of
the curvature components are then expressed in
terms of frame covariant derivatives, with corrections
involving only lower-order expressions already
reconstructed. This procedure recovers all source
jets from $\mathscr U$\,, the inverse coframe and the retained
tensors in $\mathscr Z$\,. This construction also establishes the independence
of the chosen source variables. Indeed, at each derivative
order, the decomposition into symmetric and
antisymmetric parts is invertible, with the torsion
constraints determining the antisymmetric coframe
derivatives in terms of the connection data.

The undifferentiated ghosts are recovered directly
from the generalized one-forms \eqref{tilded_gen_forms},
\begin{equation}
    \xi^a
    =
    e_M{}^a\tilde e^M-dx^a
    \, ,
    \qquad
    \hat\sigma
    =
    \tilde A-A_a(dx^a+\xi^a)
    \, ,
    \qquad
    \hat\lambda
    =
    \tilde\omega-\omega_a(dx^a+\xi^a)
    \, .
\end{equation}

To reconstruct ghost derivatives, it is convenient
to use the connection matrices
\begin{equation}
    \Omega_a
    =
    \begin{pmatrix}
        A_a&\omega_a\\
        0&A_a
    \end{pmatrix}
    \, ,
    \qquad
    \tilde\Omega
    =
    \begin{pmatrix}
        \tilde A&\tilde\omega\\
        0&\tilde A
    \end{pmatrix}
    \, , \qquad 
    \hat\Omega
    =
    \begin{pmatrix}
        \hat\sigma&\hat\lambda\\
        0&\hat\sigma
    \end{pmatrix}
    \, .
\end{equation}
The component BRST transformations derived from \eqref{s_internal_fields}, together with  the torsion-free condition, then 
imply
\begin{subequations}
\begin{align}
    \tilde de^M{}_a
    &=
    \partial_a\tilde e^M
    +
    \Omega^M_{a\ N}\tilde e^N
    -
    \tilde\Omega^M{}_Ne^N{}_a
    \, ,
    \label{Decomponent}
    \\
    \tilde dA_a
    &=
    \partial_a\tilde A
    +
    (dx^b+\xi^b)F_{ba}
    \, ,
    \label{DAcomponent}
    \\
    \tilde d\omega_a
    &=
    \partial_a\tilde\omega
    +
    (dx^b+\xi^b)R_{ba}
    \, .
    \label{Dowcomponent}
\end{align}
\end{subequations}
For example, \eqref{Decomponent} is a rewriting of
\begin{equation}
    \tilde de^M{}_a
    =
    (dx^b+\xi^b)\partial_be^M{}_a
    +
    e^M{}_b\partial_a\xi^b
    -
    \hat\Omega^M{}_Ne^N{}_a
    \, .
\end{equation}
Since the coframe is invertible, this equation solves
for the first derivatives $\partial_a\xi^b$.
Equations \eqref{DAcomponent} and
\eqref{Dowcomponent} then solve for
$\partial_a\hat\sigma$ and
$\partial_a\hat\lambda$\,.

The higher-order reconstruction follows the same
sequence. The $\mathscr V$ variable associated with a symmetric
$k$th coframe derivative in \eqref{explicit_V} contains the highest ghost
derivative
\begin{equation}
    e^M{}_b\,
    \partial_{a_1}\cdots\partial_{a_{k+1}}\xi^b
\end{equation}
with an invertible coframe coefficient. Internal-ghost
derivatives appearing in the same equation have order
at most $k$ and have already been recovered at the
preceding stage. Once the diffeomorphism-ghost
derivatives of order $k+1$ are known, the $\mathscr V$
variables associated with symmetric $k$th connection
derivatives determine
\begin{equation}
    \partial_{a_1}\cdots\partial_{a_{k+1}}\hat\sigma
    \, ,
    \qquad
    \partial_{a_1}\cdots\partial_{a_{k+1}}\hat\lambda
    \, ,
\end{equation}
whose coefficients are one. The reconstruction is therefore unique at every
derivative order, establishing the local invertibility
of the change of jet coordinates.

We have thus obtained a complete set of independent local coordinates
$(\mathscr U,\mathscr V,\mathscr Z)$ in which the total differential splits as
\begin{equation}
\label{split}
    \tilde d
    =
    \mathscr V^\alpha\frac{\partial}{\partial \mathscr U^\alpha}
    +
    \tilde d_{\mathrm{red}}
    \, ,
    \qquad
    \tilde d_{\mathrm{red}}\mathscr Z
    =
    \tilde d\mathscr Z \, ,
\end{equation}
with $\tilde d_{\mathrm{red}}\mathscr Z$ depending only on $\mathscr Z$\,.
When explicit coordinate dependence is allowed,
$(x^a,dx^a)$ can also be included among the pairs,
since $\tilde dx^a=dx^a$ and the reduced differential
has no explicit dependence on $x^a$ or~$dx^a$\,.
Every allowed local
form in $\tilde{\mathcal{A}}$ can be expressed in terms of these variables,
within the smoothness and polynomiality assumptions
specified above.

\subsubsection*{Eliminating the contractible pairs}

The previous construction verifies the hypotheses
of Lemma~5.1 of~\cite{Brandt}. Let
$\mathcal A_{\mathrm{red}}$ denote the algebra
generated by $\mathscr Z$\,, equipped with the restricted
differential $\tilde d_{\mathrm{red}}$\,.
The lemma then gives the local isomorphism
\begin{equation}
\label{cohomology_local_contraction}
    H^3(\tilde d;\tilde{\mathcal A})
    \simeq
    H^3(\tilde d_{\mathrm{red}};
        \mathcal A_{\mathrm{red}})
    \, .
\end{equation}
Every full cohomology class therefore admits a
representative depending only on $\mathscr Z$\,. Moreover,
a reduced cocycle is exact in the full algebra
if and only if it is already exact in the reduced
algebra. Thus the reduction controls both the
anomaly representatives and their possible
counterterms.

\subsubsection*{Computation of the reduced cohomology}

After eliminating the pairs, the remaining
calculation is polynomial in the generalized
one-forms and curvature tensors. The Weyl weights
of these generators are
\begin{equation}
\begin{aligned}
    w(\tilde e^M)&=-1 \, ,
    &\qquad
    w(\tilde A)=w(\tilde\omega)&=0 \, ,
    \\
    w\bigl(
        \mathscr D_{(M_1}\cdots
        \mathscr D_{M_k)}\mathcal F
    \bigr)
    &=
    2+k \, ,
    &\qquad
    w\bigl(
        \mathscr D_{(M_1}\cdots
        \mathscr D_{M_k)}\mathcal R
    \bigr)
    &=
    2+k \, .
\end{aligned}
\end{equation}
There is no retained tensor of weight one, since
torsion vanishes.

The reduced version of the Weyl homotopy constructed at the beginning of this appendix is
particularly simple. With
$h_A=\partial/\partial\tilde A$\,, equations
\eqref{reducedstructure} and \eqref{DT} imply
\begin{equation}
    W = \{\tilde d_{\mathrm{red}},h_A\}
    \, .
\end{equation}
A closed homogeneous polynomial $C$ of nonzero
weight $w$ is therefore exact,
\begin{equation}
    C
    =
    \tilde d_{\mathrm{red}}
    \left(\frac1w h_AC\right)
    \, .
\end{equation}
We can consequently restrict the reduced calculation
to weight zero. 
Note that this restriction is made only after
eliminating the contractible pairs from the full
algebra $\tilde{\mathcal A}$\,; no homogeneous-weight
decomposition of its smooth coefficient functions
was assumed beforehand.

At total degree three, the possible products of the
four odd generators are
\begin{equation}
    \tilde A \w \tilde\omega \w \tilde e^M
    \, ,
    \qquad
    \tilde A \w \tilde e^0 \w \tilde e^1
    \, ,
    \qquad
    \tilde\omega \w \tilde e^0 \w \tilde e^1
    \, .
\end{equation}
The first type has weight $-1$ and would require a
weight-one tensor coefficient, which is absent.
The remaining two types have weight $-2$ and require
weight-two coefficients. These can only be constant
linear combinations of $\mathcal F$ and
$\mathcal R$\,. The complete degree-three,
weight-zero space is therefore
\begin{equation}
\label{degree3}
    \operatorname{span}_{\mathbb R}
    \left\{
        \tilde A \w \tilde F,\,
        \tilde A \w \tilde R,\,
        \tilde\omega \w \tilde F,\,
        \tilde\omega \w \tilde R
    \right\}
    \, .
\end{equation}
All four generators are closed under $\tilde{d}_{\mathrm{red}}$ because of \eqref{reducedstructure} and  \eqref{squared_curv}.

To determine the cohomology, we must also identify
all possible counterterms. The same degree
and weight counting gives
\begin{equation}
\label{degree2}
    \operatorname{span}_{\mathbb R}
    \left\{
        \tilde A \w \tilde\omega,\,
        \tilde F,\,
        \tilde R
    \right\}
\end{equation}
as the complete degree-two, weight-zero space. The last two generators are closed because exact, while the first one satisfies
\begin{equation}
    \tilde d_{\mathrm{red}}
    (\tilde A \w \tilde\omega)
    =
    \tilde\omega \w \tilde F-\tilde A \w \tilde R
    \, .
\end{equation}
There is thus exactly one independent $\tilde d_{\mathrm{red}}$-exact combination in
the four-dimensional space \eqref{degree3}, and we obtain
\begin{equation}
\label{Hred}
        H^3(\tilde d_{\mathrm{red}};
            \mathcal A_{\mathrm{red}})
        =
        \operatorname{span}_{\mathbb R}
        \left\{
            [\tilde A \w \tilde F],\,
            [\tilde\omega \w \tilde F],\,
            [\tilde\omega \w \tilde R]
        \right\} . 
\end{equation}

Combining the diffeomorphism dressing \eqref{cocycle_dressing},  the descent isomorphism \eqref{descentiso}, the contraction isomorphism \eqref{cohomology_local_contraction}
and \eqref{Hred}, we conclude
\begin{equation}
\label{fullresult}
    \boxed{
        H^1_2(s\mid d;\mathcal A)
        =
        \operatorname{span}_{\mathbb R}
        \left\{
            [\hat\lambda F],\,
            [\hat\sigma F],\,
            [\hat\lambda R]
        \right\}.
    }
\end{equation}
The map $f$ in \eqref{map} thus sends the three independent
classes established by the covariant calculation
\eqref{cov_calculation} to the above basis of the
full cohomology, and is therefore an isomorphism.
This completes the proof that our anomaly
classification is exhaustive. The corresponding
diffeomorphism representatives were constructed
in Section~\ref{section_diff_anomalies}.

\bibliographystyle{utphys}
\bibliography{megabib.bib}

\providecommand{\href}[2]{#2}\begingroup\raggedright\begin{thebibliography}{100}

\bibitem{Brown:1986nw}
J.~D. Brown and M.~Henneaux, ``{Central Charges in the Canonical Realization of
  Asymptotic Symmetries: An Example from Three-Dimensional Gravity},''
  \href{http://dx.doi.org/10.1007/BF01211590}{{\em Commun. Math. Phys.} {\bf
  104} (1986)  207--226}.

\bibitem{Henningson:1998gx}
M.~Henningson and K.~Skenderis, ``{The Holographic Weyl anomaly},''
  \href{http://dx.doi.org/10.1088/1126-6708/1998/07/023}{{\em JHEP} {\bf 07}
  (1998)  023}, \href{http://arxiv.org/abs/hep-th/9806087}{{\tt
  arXiv:hep-th/9806087}}.

\bibitem{Skenderis:1999nb}
K.~Skenderis and S.~N. Solodukhin, ``{Quantum effective action from the AdS /
  CFT correspondence},''
  \href{http://dx.doi.org/10.1016/S0370-2693(99)01467-7}{{\em Phys. Lett. B}
  {\bf 472} (2000)  316--322}, \href{http://arxiv.org/abs/hep-th/9910023}{{\tt
  arXiv:hep-th/9910023}}.

\bibitem{deHaro:2000vlm}
S.~de~Haro, S.~N. Solodukhin, and K.~Skenderis, ``{Holographic reconstruction
  of space-time and renormalization in the AdS / CFT correspondence},''
  \href{http://dx.doi.org/10.1007/s002200100381}{{\em Commun. Math. Phys.} {\bf
  217} (2001)  595--622},
\href{http://arxiv.org/abs/hep-th/0002230}{{\tt arXiv:hep-th/0002230
  [hep-th]}}.

\bibitem{Bonora:1985cq}
L.~Bonora, P.~Pasti, and M.~Bregola, ``{WEYL COCYCLES},''
  \href{http://dx.doi.org/10.1088/0264-9381/3/4/018}{{\em Class. Quant. Grav.}
  {\bf 3} (1986)  635}.

\bibitem{Deser:1993yx}
S.~Deser and A.~Schwimmer, ``{Geometric classification of conformal anomalies
  in arbitrary dimensions},''
  \href{http://dx.doi.org/10.1016/0370-2693(93)90934-A}{{\em Phys. Lett. B}
  {\bf 309} (1993)  279--284}, \href{http://arxiv.org/abs/hep-th/9302047}{{\tt
  arXiv:hep-th/9302047}}.

\bibitem{Boulanger:2007st}
N.~Boulanger, ``{General solutions of the Wess-Zumino consistency condition for
  the Weyl anomalies},''
  \href{http://dx.doi.org/10.1088/1126-6708/2007/07/069}{{\em JHEP} {\bf 07}
  (2007)  069}, \href{http://arxiv.org/abs/0704.2472}{{\tt arXiv:0704.2472
  [hep-th]}}.

\bibitem{Boulanger:2007ab}
N.~Boulanger, ``{Algebraic Classification of Weyl Anomalies in Arbitrary
  Dimensions},'' \href{http://dx.doi.org/10.1103/PhysRevLett.98.261302}{{\em
  Phys. Rev. Lett.} {\bf 98} (2007)  261302},
  \href{http://arxiv.org/abs/0706.0340}{{\tt arXiv:0706.0340 [hep-th]}}.

\bibitem{Skenderis:2002wp}
K.~Skenderis, ``{Lecture notes on holographic renormalization},''
  \href{http://dx.doi.org/10.1088/0264-9381/19/22/306}{{\em Class. Quant.
  Grav.} {\bf 19} (2002)  5849--5876},
  \href{http://arxiv.org/abs/hep-th/0209067}{{\tt arXiv:hep-th/0209067}}.

\bibitem{Bonora:1982ve}
L.~Bonora and P.~Cotta-Ramusino, ``{Some Remarks on BRS Transformations,
  Anomalies and the Cohomology of the Lie Algebra of the Group of Gauge
  Transformations},'' \href{http://dx.doi.org/10.1007/BF01208267}{{\em Commun.
  Math. Phys.} {\bf 87} (1983)  589}.

\bibitem{Baulieu:1984iw}
L.~Baulieu, ``{Anomalies and Gauge Symmetry},''
  \href{http://dx.doi.org/10.1016/0550-3213(84)90060-9}{{\em Nucl. Phys. B}
  {\bf 241} (1984)  557--588}.

\bibitem{Barnich:2000zw}
G.~Barnich, F.~Brandt, and M.~Henneaux, ``{Local BRST cohomology in gauge
  theories},'' \href{http://dx.doi.org/10.1016/S0370-1573(00)00049-1}{{\em
  Phys. Rept.} {\bf 338} (2000)  439--569},
  \href{http://arxiv.org/abs/hep-th/0002245}{{\tt arXiv:hep-th/0002245}}.

\bibitem{Bardeen:1984pm}
W.~A. Bardeen and B.~Zumino, ``{Consistent and Covariant Anomalies in Gauge and
  Gravitational Theories},''
  \href{http://dx.doi.org/10.1016/0550-3213(84)90322-5}{{\em Nucl. Phys. B}
  {\bf 244} (1984)  421--453}.

\bibitem{Baulieu:1984pf}
L.~Baulieu and J.~Thierry-Mieg, ``{Algebraic Structure of Quantum Gravity and
  the Classification of the Gravitational Anomalies},''
  \href{http://dx.doi.org/10.1016/0370-2693(84)90946-8}{{\em Phys. Lett. B}
  {\bf 145} (1984)  53--60}.

\bibitem{Baulieu:1989dg}
L.~Baulieu, M.~P. Bellon, and R.~Grimm, ``{LEFT-RIGHT ASYMMETRIC CONFORMAL
  ANOMALIES},'' \href{http://dx.doi.org/10.1016/0370-2693(89)91553-0}{{\em
  Phys. Lett. B} {\bf 228} (1989)  325--331}.

\bibitem{Bagchi:2025vri}
A.~Bagchi, A.~Banerjee, P.~Dhivakar, S.~Mondal, and A.~Shukla, ``{The
  Carrollian kaleidoscope},''
  \href{http://dx.doi.org/10.1140/epjc/s10052-026-15437-1}{{\em Eur. Phys. J.
  C} {\bf 86} (2026) no.~4, 429}, \href{http://arxiv.org/abs/2506.16164}{{\tt
  arXiv:2506.16164 [hep-th]}}.

\bibitem{Ruzziconi:2026bix}
R.~Ruzziconi, ``{Carrollian physics and holography},''
  \href{http://dx.doi.org/10.1016/j.physrep.2026.03.005}{{\em Phys. Rept.} {\bf
  1182} (2026)  1--87}, \href{http://arxiv.org/abs/2602.02644}{{\tt
  arXiv:2602.02644 [hep-th]}}.

\bibitem{Duval:2014uva}
C.~Duval, G.~W. Gibbons, and P.~A. Horvathy, ``{Conformal Carroll groups and
  BMS symmetry},'' \href{http://dx.doi.org/10.1088/0264-9381/31/9/092001}{{\em
  Class. Quant. Grav.} {\bf 31} (2014)  092001},
  \href{http://arxiv.org/abs/1402.5894}{{\tt arXiv:1402.5894 [gr-qc]}}.

\bibitem{Leblond}
J.-M. L\'evy-Leblond, ``{Une nouvelle limite non-relativiste du groupe de
  Poincar\'e},'' {\em A. Inst. Henri Poincar\'e III 1} (1965)  .

\bibitem{Ciambelli:2025unn}
L.~Ciambelli and P.~Jai-akson, ``{Foundations of Carrollian geometry},''
  \href{http://dx.doi.org/10.1016/j.physrep.2026.05.005}{{\em Phys. Rept.} {\bf
  1188} (2026)  1--51}, \href{http://arxiv.org/abs/2510.21651}{{\tt
  arXiv:2510.21651 [hep-th]}}.

\bibitem{Bagchi:2010zz}
A.~Bagchi, ``{Correspondence between Asymptotically Flat Spacetimes and
  Nonrelativistic Conformal Field Theories},''
  \href{http://dx.doi.org/10.1103/PhysRevLett.105.171601}{{\em Phys. Rev.
  Lett.} {\bf 105} (2010)  171601}, \href{http://arxiv.org/abs/1006.3354}{{\tt
  arXiv:1006.3354 [hep-th]}}.

\bibitem{Barnich:2012aw}
G.~Barnich, A.~Gomberoff, and H.~A. Gonzalez, ``{The Flat limit of three
  dimensional asymptotically anti-de Sitter spacetimes},''
  \href{http://dx.doi.org/10.1103/PhysRevD.86.024020}{{\em Phys. Rev. D} {\bf
  86} (2012)  024020}, \href{http://arxiv.org/abs/1204.3288}{{\tt
  arXiv:1204.3288 [gr-qc]}}.

\bibitem{Barnich:2012rz}
G.~Barnich, A.~Gomberoff, and H.~A. Gonz{\'a}lez, ``{Three-dimensional
  Bondi-Metzner-Sachs invariant two-dimensional field theories as the flat
  limit of Liouville theory},''
  \href{http://dx.doi.org/10.1103/PhysRevD.87.124032}{{\em Phys. Rev. D} {\bf
  87} (2013) no.~12, 124032}, \href{http://arxiv.org/abs/1210.0731}{{\tt
  arXiv:1210.0731 [hep-th]}}.

\bibitem{Bagchi:2012xr}
A.~Bagchi, S.~Detournay, R.~Fareghbal, and J.~Sim\'on, ``{Holography of 3D Flat
  Cosmological Horizons},''
  \href{http://dx.doi.org/10.1103/PhysRevLett.110.141302}{{\em Phys. Rev.
  Lett.} {\bf 110} (2013) no.~14, 141302},
  \href{http://arxiv.org/abs/1208.4372}{{\tt arXiv:1208.4372 [hep-th]}}.

\bibitem{Barnich:2013yka}
G.~Barnich and H.~A. Gonzalez, ``{Dual dynamics of three dimensional
  asymptotically flat Einstein gravity at null infinity},''
  \href{http://dx.doi.org/10.1007/JHEP05(2013)016}{{\em JHEP} {\bf 05} (2013)
  016},
\href{http://arxiv.org/abs/1303.1075}{{\tt arXiv:1303.1075 [hep-th]}}.

\bibitem{Ciambelli:2018wre}
L.~Ciambelli, C.~Marteau, A.~C. Petkou, P.~M. Petropoulos, and K.~Siampos,
  ``{Flat holography and Carrollian fluids},''
  \href{http://dx.doi.org/10.1007/JHEP07(2018)165}{{\em JHEP} {\bf 07} (2018)
  165}, \href{http://arxiv.org/abs/1802.06809}{{\tt arXiv:1802.06809
  [hep-th]}}.

\bibitem{Donnay:2022aba}
L.~Donnay, A.~Fiorucci, Y.~Herfray, and R.~Ruzziconi, ``{Carrollian Perspective
  on Celestial Holography},''
  \href{http://dx.doi.org/10.1103/PhysRevLett.129.071602}{{\em Phys. Rev.
  Lett.} {\bf 129} (2022) no.~7, 071602},
  \href{http://arxiv.org/abs/2202.04702}{{\tt arXiv:2202.04702 [hep-th]}}.

\bibitem{Campoleoni:2023fug}
A.~Campoleoni, A.~Delfante, S.~Pekar, P.~M. Petropoulos, D.~Rivera-Betancour,
  and M.~Vilatte, ``{Flat from anti de Sitter},''
  \href{http://dx.doi.org/10.1007/JHEP12(2023)078}{{\em JHEP} {\bf 12} (2023)
  078}, \href{http://arxiv.org/abs/2309.15182}{{\tt arXiv:2309.15182
  [hep-th]}}.

\bibitem{Fiorucci:2025twa}
A.~Fiorucci, S.~Pekar, P.~Marios~Petropoulos, and M.~Vilatte,
  ``{Carrollian-Holographic Derivation of Gravitational Flux-Balance Laws},''
  \href{http://dx.doi.org/10.1103/qv17-ks32}{{\em Phys. Rev. Lett.} {\bf 135}
  (2025) no.~26, 261602}, \href{http://arxiv.org/abs/2505.00077}{{\tt
  arXiv:2505.00077 [hep-th]}}.

\bibitem{Geiller:2025dqe}
M.~Geiller, P.~Mao, and A.~Vincenti, ``{Twisting asymptotically-flat
  spacetimes},'' \href{http://dx.doi.org/10.21468/SciPostPhys.20.5.143}{{\em
  SciPost Phys.} {\bf 20} (2026) no.~5, 143},
  \href{http://arxiv.org/abs/2511.13814}{{\tt arXiv:2511.13814 [gr-qc]}}.

\bibitem{Hartong:2025jpp}
J.~Hartong, E.~Have, V.~Nenmeli, and G.~Oling, ``{Boundary Energy-Momentum
  Tensors for Asymptotically Flat Spacetimes},''
  \href{http://arxiv.org/abs/2505.05432}{{\tt arXiv:2505.05432 [hep-th]}}.

\bibitem{Barnich:2015mui}
G.~Barnich, H.~A. Gonzalez, A.~Maloney, and B.~Oblak, ``{One-loop partition
  function of three-dimensional flat gravity},''
  \href{http://dx.doi.org/10.1007/JHEP04(2015)178}{{\em JHEP} {\bf 04} (2015)
  178}, \href{http://arxiv.org/abs/1502.06185}{{\tt arXiv:1502.06185
  [hep-th]}}.

\bibitem{Cotler:2024xhb}
J.~Cotler, K.~Jensen, S.~Prohazka, A.~Raz, M.~Riegler, and J.~Salzer,
  ``{Quantizing Carrollian field theories},''
  \href{http://dx.doi.org/10.1007/JHEP10(2024)049}{{\em JHEP} {\bf 10} (2024)
  049}, \href{http://arxiv.org/abs/2407.11971}{{\tt arXiv:2407.11971
  [hep-th]}}.

\bibitem{Aggarwal:2025hji}
A.~Aggarwal, A.~Bagchi, S.~Detournay, D.~Grumiller, M.~Riegler, and J.~Simon,
  ``{Universal sectors of two-dimensional Carrollian CFTs},''
  \href{http://dx.doi.org/10.1007/JHEP11(2025)039}{{\em JHEP} {\bf 11} (2025)
  039}, \href{http://arxiv.org/abs/2508.05735}{{\tt arXiv:2508.05735
  [hep-th]}}.

\bibitem{Chen:2024voz}
B.~Chen, H.~Sun, and Y.-f. Zheng, ``{Quantization of Carrollian conformal
  scalar theories},'' \href{http://dx.doi.org/10.1103/PhysRevD.110.125010}{{\em
  Phys. Rev. D} {\bf 110} (2024) no.~12, 125010},
  \href{http://arxiv.org/abs/2406.17451}{{\tt arXiv:2406.17451 [hep-th]}}.

\bibitem{Agrawal:2023zea}
S.~Agrawal, L.~Donnay, K.~Nguyen, and R.~Ruzziconi, ``{Logarithmic soft
  graviton theorems from superrotation Ward identities},''
  \href{http://dx.doi.org/10.1007/JHEP02(2024)120}{{\em JHEP} {\bf 02} (2024)
  120}, \href{http://arxiv.org/abs/2309.11220}{{\tt arXiv:2309.11220
  [hep-th]}}.

\bibitem{Baulieu:2025itt}
L.~Baulieu, L.~Ciambelli, and T.~Wetzstein, ``{Extended-BMS anomalies and flat
  space holography},''
  \href{http://dx.doi.org/10.1016/j.physletb.2026.140905}{{\em Phys. Lett. B}
  {\bf 881} (2026)  140905}, \href{http://arxiv.org/abs/2504.10304}{{\tt
  arXiv:2504.10304 [hep-th]}}.

\bibitem{Baulieu:2023wqb}
L.~Baulieu and T.~Wetzstein, ``{BRST BMS4 symmetry and its cocycles from
  horizontality conditions},''
  \href{http://dx.doi.org/10.1007/JHEP07(2023)130}{{\em JHEP} {\bf 07} (2023)
  130}, \href{http://arxiv.org/abs/2304.12369}{{\tt arXiv:2304.12369
  [hep-th]}}.

\bibitem{Baulieu:2024oql}
L.~Baulieu and T.~Wetzstein, ``{BRST covariant phase space and holographic Ward
  identities},'' \href{http://dx.doi.org/10.1007/JHEP10(2024)055}{{\em JHEP}
  {\bf 10} (2024)  055}, \href{http://arxiv.org/abs/2405.18898}{{\tt
  arXiv:2405.18898 [hep-th]}}.

\bibitem{Barnich:2011mi}
G.~Barnich and C.~Troessaert, ``{BMS charge algebra},''
  \href{http://dx.doi.org/10.1007/JHEP12(2011)105}{{\em JHEP} {\bf 12} (2011)
  105}, \href{http://arxiv.org/abs/1106.0213}{{\tt arXiv:1106.0213 [hep-th]}}.

\bibitem{Barnich:2017ubf}
G.~Barnich, ``{Centrally extended BMS4 Lie algebroid},''
  \href{http://dx.doi.org/10.1007/JHEP06(2017)007}{{\em JHEP} {\bf 06} (2017)
  007},
\href{http://arxiv.org/abs/1703.08704}{{\tt arXiv:1703.08704 [hep-th]}}.

\bibitem{Hartong:2026rbr}
J.~Hartong, E.~Have, V.~Nenmeli, and G.~Oling, ``{The Energy-Momentum-News
  Complex near Future Null Infinity},''
  \href{http://arxiv.org/abs/2607.07872}{{\tt arXiv:2607.07872 [hep-th]}}.

\bibitem{Baulieu:2026tba}
L.~Baulieu, L.~Ciambelli, and T.~Wetzstein, ``{To appear},''.

\bibitem{Distler:2018rwu}
J.~Distler, R.~Flauger, and B.~Horn, ``{Double-soft graviton amplitudes and the
  extended BMS charge algebra},''
  \href{http://dx.doi.org/10.1007/JHEP08(2019)021}{{\em JHEP} {\bf 08} (2019)
  021}, \href{http://arxiv.org/abs/1808.09965}{{\tt arXiv:1808.09965
  [hep-th]}}.

\bibitem{Campiglia:2021bap}
M.~Campiglia and A.~Laddha, ``{BMS Algebra, Double Soft Theorems, and All
  That},'' \href{http://arxiv.org/abs/2106.14717}{{\tt arXiv:2106.14717
  [hep-th]}}.

\bibitem{Rignon-Bret:2024gcx}
A.~Rignon-Bret and S.~Speziale, ``{Centerless BMS charge algebra},''
  \href{http://dx.doi.org/10.1103/PhysRevD.110.044050}{{\em Phys. Rev. D} {\bf
  110} (2024) no.~4, 044050}, \href{http://arxiv.org/abs/2405.01526}{{\tt
  arXiv:2405.01526 [hep-th]}}.

\bibitem{Barnich:2006av}
G.~Barnich and G.~Compere, ``{Classical central extension for asymptotic
  symmetries at null infinity in three spacetime dimensions},''
  \href{http://dx.doi.org/10.1088/0264-9381/24/5/F01}{{\em Class. Quant. Grav.}
  {\bf 24} (2007)  F15--F23}, \href{http://arxiv.org/abs/gr-qc/0610130}{{\tt
  arXiv:gr-qc/0610130}}.

\bibitem{FarahmandParsa:2018ojt}
A.~Farahmand~Parsa, H.~R. Safari, and M.~M. Sheikh-Jabbari, ``{On Rigidity of
  3d Asymptotic Symmetry Algebras},''
  \href{http://dx.doi.org/10.1007/JHEP03(2019)143}{{\em JHEP} {\bf 03} (2019)
  143}, \href{http://arxiv.org/abs/1809.08209}{{\tt arXiv:1809.08209
  [hep-th]}}.

\bibitem{Barnich:2011ct}
G.~Barnich and C.~Troessaert, ``{Supertranslations call for superrotations},''
  {\em PoS} {\bf CNCFG} (2010)  010, \href{http://arxiv.org/abs/1102.4632}{{\tt
  arXiv:1102.4632 [gr-qc]}}.
[Ann. U. Craiova Phys.21,S11(2011)].

\bibitem{Bagchi:2012yk}
A.~Bagchi, S.~Detournay, and D.~Grumiller, ``{Flat-Space Chiral Gravity},''
  \href{http://dx.doi.org/10.1103/PhysRevLett.109.151301}{{\em Phys. Rev.
  Lett.} {\bf 109} (2012)  151301}, \href{http://arxiv.org/abs/1208.1658}{{\tt
  arXiv:1208.1658 [hep-th]}}.

\bibitem{Hartong:2015usd}
J.~Hartong, ``{Holographic Reconstruction of 3D Flat Space-Time},''
  \href{http://dx.doi.org/10.1007/JHEP10(2016)104}{{\em JHEP} {\bf 10} (2016)
  104}, \href{http://arxiv.org/abs/1511.01387}{{\tt arXiv:1511.01387
  [hep-th]}}.

\bibitem{Geiller:2021vpg}
M.~Geiller, C.~Goeller, and C.~Zwikel, ``{3d gravity in Bondi-Weyl gauge:
  charges, corners, and integrability},''
  \href{http://dx.doi.org/10.1007/JHEP09(2021)029}{{\em JHEP} {\bf 09} (2021)
  029}, \href{http://arxiv.org/abs/2107.01073}{{\tt arXiv:2107.01073
  [hep-th]}}.

\bibitem{Campoleoni:2022wmf}
A.~Campoleoni, L.~Ciambelli, A.~Delfante, C.~Marteau, P.~M. Petropoulos, and
  R.~Ruzziconi, ``{Holographic Lorentz and Carroll frames},''
  \href{http://dx.doi.org/10.1007/JHEP12(2022)007}{{\em JHEP} {\bf 12} (2022)
  007}, \href{http://arxiv.org/abs/2208.07575}{{\tt arXiv:2208.07575
  [hep-th]}}.

\bibitem{Bagchi:2021gai}
A.~Bagchi, S.~Dutta, K.~S. Kolekar, and P.~Sharma, ``{BMS field theories and
  Weyl anomaly},'' \href{http://dx.doi.org/10.1007/JHEP07(2021)101}{{\em JHEP}
  {\bf 07} (2021)  101}, \href{http://arxiv.org/abs/2104.10405}{{\tt
  arXiv:2104.10405 [hep-th]}}.

\bibitem{Sheikh-Jabbari:2026vqh}
M.~M. Sheikh-Jabbari and H.~Yavartanoo, ``{Null Strings Gauged and Reloaded, I:
  Null Strings Have Carroll-Weyl Gauge Symmetry},''
  \href{http://arxiv.org/abs/2605.25817}{{\tt arXiv:2605.25817 [hep-th]}}.

\bibitem{Delfante:2026ads}
A.~Delfante and C.~Markou, ``{Carroll-Weyl symmetries in flat holography},''
  \href{http://arxiv.org/abs/2609.36026}{{\tt arXiv:2609.36026 [hep-th]}}.

\bibitem{Wess:1971yu}
J.~Wess and B.~Zumino, ``{Consequences of anomalous Ward identities},''
  \href{http://dx.doi.org/10.1016/0370-2693(71)90582-X}{{\em Phys. Lett. B}
  {\bf 37} (1971)  95--97}.

\bibitem{Fiorucci:2026nyg}
A.~Fiorucci, S.~Pekar, P.~M. Petropoulos, and M.~Vilatte, ``{Carroll-Cotton
  Tensors and Gravitational Radiation at Null Infinity},''
  \href{http://arxiv.org/abs/2608.28741}{{\tt arXiv:2608.28741 [hep-th]}}.

\bibitem{Thierry-Mieg:1979fvq}
J.~Thierry-Mieg, ``{Geometrical reinterpretation of Faddeev-Popov ghost
  particles and BRS transformations},''
  \href{http://dx.doi.org/10.1063/1.524385}{{\em J. Math. Phys.} {\bf 21}
  (1980)  2834--2838}.

\bibitem{Baulieu:1983tg}
L.~Baulieu, ``{Perturbative Gauge Theories},''
  \href{http://dx.doi.org/10.1016/0370-1573(85)90091-2}{{\em Phys. Rept.} {\bf
  129} (1985)  1}.

\bibitem{Baulieu:1985md}
L.~Baulieu and M.~P. Bellon, ``{$p$ Forms and Supergravity: Gauge Symmetries in
  Curved Space},'' \href{http://dx.doi.org/10.1016/0550-3213(86)90178-1}{{\em
  Nucl. Phys. B} {\bf 266} (1986)  75--124}.

\bibitem{Ecker:2026lel}
F.~Ecker, L.~Montecchio, S.~Prohazka, and J.~Salzer, ``{BMS charge algebras
  from Carrollian energy-momentum commutators},''
  \href{http://arxiv.org/abs/2611.17424}{{\tt arXiv:2611.17424 [hep-th]}}.

\bibitem{Bondi:1962px}
H.~Bondi, M.~G.~J. van~der Burg, and A.~W.~K. Metzner, ``{Gravitational waves
  in general relativity. 7. Waves from axisymmetric isolated systems},''
\href{http://dx.doi.org/10.1098/rspa.1962.0161}{{\em Proc. Roy. Soc. Lond.}
  {\bf A269} (1962)  21}.

\bibitem{Sachs:1962wk}
R.~K. Sachs, ``{Gravitational waves in general relativity. 8. Waves in
  asymptotically flat space-times},''
\href{http://dx.doi.org/10.1098/rspa.1962.0206}{{\em Proc. Roy. Soc. Lond.}
  {\bf A270} (1962)  103--126}.

\bibitem{Newman:1962cia}
E.~T. Newman and T.~W.~J. Unti, ``{Behavior of Asymptotically Flat Empty
  Spaces},'' \href{http://dx.doi.org/10.1063/1.1724303}{{\em J. Math. Phys.}
  {\bf 3} (1962) no.~5, 891}.

\bibitem{Grumiller:2017sjh}
D.~Grumiller, W.~Merbis, and M.~Riegler, ``{Most general flat space boundary
  conditions in three-dimensional Einstein gravity},''
  \href{http://dx.doi.org/10.1088/1361-6382/aa8004}{{\em Class. Quant. Grav.}
  {\bf 34} (2017) no.~18, 184001}, \href{http://arxiv.org/abs/1704.07419}{{\tt
  arXiv:1704.07419 [hep-th]}}.

\bibitem{Adami:2020ugu}
H.~Adami, M.~M. Sheikh-Jabbari, V.~Taghiloo, H.~Yavartanoo, and C.~Zwikel,
  ``{Symmetries at null boundaries: two and three dimensional gravity cases},''
  \href{http://dx.doi.org/10.1007/JHEP10(2020)107}{{\em JHEP} {\bf 10} (2020)
  107}, \href{http://arxiv.org/abs/2007.12759}{{\tt arXiv:2007.12759
  [hep-th]}}.

\bibitem{Adami:2024rkr}
H.~Adami, M.~M. Sheikh-Jabbari, and V.~Taghiloo, ``{Gravitational stress tensor
  and current at null infinity in three dimensions},''
  \href{http://dx.doi.org/10.1016/j.physletb.2024.138835}{{\em Phys. Lett. B}
  {\bf 855} (2024)  138835}, \href{http://arxiv.org/abs/2405.00149}{{\tt
  arXiv:2405.00149 [hep-th]}}.

\bibitem{Campoleoni:2018ltl}
A.~Campoleoni, L.~Ciambelli, C.~Marteau, P.~M. Petropoulos, and K.~Siampos,
  ``{Two-dimensional fluids and their holographic duals},''
  \href{http://dx.doi.org/10.1016/j.nuclphysb.2019.114692}{{\em Nucl. Phys. B}
  {\bf 946} (2019)  114692}, \href{http://arxiv.org/abs/1812.04019}{{\tt
  arXiv:1812.04019 [hep-th]}}.

\bibitem{Ciambelli:2020eba}
L.~Ciambelli, C.~Marteau, P.~M. Petropoulos, and R.~Ruzziconi, ``{Gauges in
  Three-Dimensional Gravity and Holographic Fluids},''
  \href{http://dx.doi.org/10.1007/JHEP11(2020)092}{{\em JHEP} {\bf 11} (2020)
  092}, \href{http://arxiv.org/abs/2006.10082}{{\tt arXiv:2006.10082
  [hep-th]}}.

\bibitem{Campoleoni:2026abr}
A.~Campoleoni, A.~Delfante, M.~Geiller, and N.~Maindiaux,
  ``{Asymptotically-FLRW$_3$ spacetimes},''
  \href{http://arxiv.org/abs/2606.02722}{{\tt arXiv:2606.02722 [gr-qc]}}.

\bibitem{Ciambelli:2024vhy}
L.~Ciambelli and M.~Geiller, ``{Field-dependent diffeomorphisms and the
  transformation of surface charges between gauges},''
  \href{http://dx.doi.org/10.1007/JHEP05(2025)022}{{\em JHEP} {\bf 05} (2025)
  022}, \href{http://arxiv.org/abs/2412.14992}{{\tt arXiv:2412.14992
  [hep-th]}}.

\bibitem{Ciambelli:2019bzz}
L.~Ciambelli and R.~G. Leigh, ``{Weyl Connections and their Role in
  Holography},'' \href{http://dx.doi.org/10.1103/PhysRevD.101.086020}{{\em
  Phys. Rev. D} {\bf 101} (2020) no.~8, 086020},
  \href{http://arxiv.org/abs/1905.04339}{{\tt arXiv:1905.04339 [hep-th]}}.

\bibitem{Alessio:2020ioh}
F.~Alessio, G.~Barnich, L.~Ciambelli, P.~Mao, and R.~Ruzziconi, ``{Weyl charges
  in asymptotically locally AdS$_3$ spacetimes},''
  \href{http://dx.doi.org/10.1103/PhysRevD.103.046003}{{\em Phys. Rev. D} {\bf
  103} (2021) no.~4, 046003}, \href{http://arxiv.org/abs/2010.15452}{{\tt
  arXiv:2010.15452 [hep-th]}}.

\bibitem{Freidel:2019ohg}
L.~Freidel, F.~Hopfm\"uller, and A.~Riello, ``{Asymptotic Renormalization in
  Flat Space: Symplectic Potential and Charges of Electromagnetism},''
  \href{http://dx.doi.org/10.1007/JHEP10(2019)126}{{\em JHEP} {\bf 10} (2019)
  126}, \href{http://arxiv.org/abs/1904.04384}{{\tt arXiv:1904.04384
  [hep-th]}}.

\bibitem{Flanagan:2019vbl}
E.~E. Flanagan, K.~Prabhu, and I.~Shehzad, ``{Extensions of the asymptotic
  symmetry algebra of general relativity},''
  \href{http://dx.doi.org/10.1007/JHEP01(2020)002}{{\em JHEP} {\bf 01} (2020)
  002}, \href{http://arxiv.org/abs/1910.04557}{{\tt arXiv:1910.04557 [gr-qc]}}.

\bibitem{Chandrasekaran:2021vyu}
V.~Chandrasekaran, E.~E. Flanagan, I.~Shehzad, and A.~J. Speranza, ``{A general
  framework for gravitational charges and holographic renormalization},''
  \href{http://dx.doi.org/10.1142/S0217751X22501056}{{\em Int. J. Mod. Phys. A}
  {\bf 37} (2022) no.~17, 2250105}, \href{http://arxiv.org/abs/2111.11974}{{\tt
  arXiv:2111.11974 [gr-qc]}}.

\bibitem{Campoleoni:2023eqp}
A.~Campoleoni, A.~Delfante, D.~Francia, and C.~Heissenberg, ``{Renormalization
  of spin-one asymptotic charges in AdS$_{D}$},''
  \href{http://dx.doi.org/10.1007/JHEP12(2023)061}{{\em JHEP} {\bf 12} (2023)
  061}, \href{http://arxiv.org/abs/2308.00476}{{\tt arXiv:2308.00476
  [hep-th]}}. [Erratum: JHEP 03, 038 (2024)].

\bibitem{Ciambelli:2023ott}
L.~Ciambelli, A.~Delfante, R.~Ruzziconi, and C.~Zwikel, ``{Symmetries and
  charges in Weyl-Fefferman-Graham gauge},''
  \href{http://dx.doi.org/10.1103/PhysRevD.108.126003}{{\em Phys. Rev. D} {\bf
  108} (2023) no.~12, 126003}, \href{http://arxiv.org/abs/2308.15480}{{\tt
  arXiv:2308.15480 [hep-th]}}.

\bibitem{Capone:2023roc}
F.~Capone, P.~Mitra, A.~Poole, and B.~Tomova, ``{Phase space renormalization
  and finite BMS charges in six dimensions},''
  \href{http://dx.doi.org/10.1007/JHEP11(2023)034}{{\em JHEP} {\bf 11} (2023)
  034}, \href{http://arxiv.org/abs/2304.09330}{{\tt arXiv:2304.09330
  [hep-th]}}.

\bibitem{McNees:2023tus}
R.~McNees and C.~Zwikel, ``{Finite charges from the bulk action},''
  \href{http://dx.doi.org/10.1007/JHEP08(2023)154}{{\em JHEP} {\bf 08} (2023)
  154}, \href{http://arxiv.org/abs/2306.16451}{{\tt arXiv:2306.16451
  [hep-th]}}.

\bibitem{Riello:2024uvs}
A.~Riello and L.~Freidel, ``{Renormalization of conformal infinity as a
  stretched horizon},'' \href{http://dx.doi.org/10.1088/1361-6382/ad5cbb}{{\em
  Class. Quant. Grav.} {\bf 41} (2024) no.~17, 175013},
  \href{http://arxiv.org/abs/2402.03097}{{\tt arXiv:2402.03097 [gr-qc]}}.

\bibitem{McNees:2024iyu}
R.~McNees and C.~Zwikel, ``{The symplectic potential for leaky boundaries},''
  \href{http://arxiv.org/abs/2408.13203}{{\tt arXiv:2408.13203 [hep-th]}}.

\bibitem{Delfante:2024npo}
A.~Delfante, {\em {Of asymptotic charges and renormalizations}}.
\newblock PhD thesis, U. Mons, 2024.
\newblock \url{https://hdl.handle.net/20.500.12907/49576}.

\bibitem{Delfante:2025lxn}
A.~Delfante, ``{Boundary freedom in higher spin gravity},''
  \href{http://dx.doi.org/10.1016/j.physletb.2026.140208}{{\em Phys. Lett. B}
  {\bf 873} (2026)  140208}, \href{http://arxiv.org/abs/2509.14398}{{\tt
  arXiv:2509.14398 [hep-th]}}.

\bibitem{Campoleoni:2025bhn}
A.~Campoleoni, A.~Delfante, D.~Francia, and C.~Heissenberg, ``{Finite actions
  and asymptotic charges at null infinity for any spin},''
  \href{http://dx.doi.org/10.1016/j.physletb.2025.139908}{{\em Phys. Lett. B}
  {\bf 870} (2025)  139908}, \href{http://arxiv.org/abs/2507.19310}{{\tt
  arXiv:2507.19310 [hep-th]}}.

\bibitem{Ammon:2025jmy}
M.~Ammon, F.~Capone, and C.~Sieling, ``{Flat holography {\&} holographic
  renormalization: scalar field},''
  \href{http://dx.doi.org/10.1007/JHEP07(2026)124}{{\em JHEP} {\bf 07} (2026)
  124}, \href{http://arxiv.org/abs/2512.14818}{{\tt arXiv:2512.14818
  [hep-th]}}.

\bibitem{Krishna:2026sba}
H.~Krishna and V.~Patil, ``{Aspects of Carrollian field theory from
  holography},'' \href{http://arxiv.org/abs/2608.12241}{{\tt arXiv:2608.12241
  [hep-th]}}.

\bibitem{Lee:1990nz}
J.~Lee and R.~M. Wald, ``{Local symmetries and constraints},''
\href{http://dx.doi.org/10.1063/1.528801}{{\em J. Math. Phys.} {\bf 31} (1990)
  725--743}.

\bibitem{Iyer:1994ys}
V.~Iyer and R.~M. Wald, ``{Some properties of Noether charge and a proposal for
  dynamical black hole entropy},''
  \href{http://dx.doi.org/10.1103/PhysRevD.50.846}{{\em Phys. Rev. D} {\bf 50}
  (1994)  846--864}, \href{http://arxiv.org/abs/gr-qc/9403028}{{\tt
  arXiv:gr-qc/9403028}}.

\bibitem{Baulieu:2024rfp}
L.~Baulieu, T.~Wetzstein, and S.~Wu, ``{BRST Noether theorem and corner charge
  bracket},'' \href{http://dx.doi.org/10.1007/JHEP03(2026)059}{{\em JHEP} {\bf
  03} (2026)  059}, \href{http://arxiv.org/abs/2411.17829}{{\tt
  arXiv:2411.17829 [hep-th]}}.

\bibitem{Afshar:2013vka}
H.~Afshar, A.~Bagchi, R.~Fareghbal, D.~Grumiller, and J.~Rosseel, ``{Spin-3
  Gravity in Three-Dimensional Flat Space},''
  \href{http://dx.doi.org/10.1103/PhysRevLett.111.121603}{{\em Phys. Rev.
  Lett.} {\bf 111} (2013) no.~12, 121603},
  \href{http://arxiv.org/abs/1307.4768}{{\tt arXiv:1307.4768 [hep-th]}}.

\bibitem{Gonzalez:2013oaa}
H.~A. Gonzalez, J.~Matulich, M.~Pino, and R.~Troncoso, ``{Asymptotically flat
  spacetimes in three-dimensional higher spin gravity},''
  \href{http://dx.doi.org/10.1007/JHEP09(2013)016}{{\em JHEP} {\bf 09} (2013)
  016}, \href{http://arxiv.org/abs/1307.5651}{{\tt arXiv:1307.5651 [hep-th]}}.

\bibitem{DArcy:2026hgl}
E.~D'Arcy, A.~Delfante, and S.~Fredenhagen, ``{Holographic realization of
  higher-spin Carrollian free fields},''
  \href{http://dx.doi.org/10.1007/JHEP09(2026)026}{{\em JHEP} {\bf 09} (2026)
  026}, \href{http://arxiv.org/abs/2604.27068}{{\tt arXiv:2604.27068
  [hep-th]}}.

\bibitem{Afshar:2013bla}
H.~R. Afshar, ``{Flat/AdS boundary conditions in three dimensional conformal
  gravity},'' \href{http://dx.doi.org/10.1007/JHEP10(2013)027}{{\em JHEP} {\bf
  10} (2013)  027}, \href{http://arxiv.org/abs/1307.4855}{{\tt arXiv:1307.4855
  [hep-th]}}.

\bibitem{Horne:1988jf}
J.~H. Horne and E.~Witten, ``{Conformal Gravity in Three-dimensions as a Gauge
  Theory},'' \href{http://dx.doi.org/10.1103/PhysRevLett.62.501}{{\em Phys.
  Rev. Lett.} {\bf 62} (1989)  501--504}.

\bibitem{Fuentealba:2024thk}
O.~Fuentealba, I.~Lovrekovic, D.~Tempo, and R.~Troncoso, ``{Enhanced conformal
  BMS$_{3}$ symmetries},''
  \href{http://dx.doi.org/10.1007/JHEP04(2025)054}{{\em JHEP} {\bf 04} (2025)
  054}, \href{http://arxiv.org/abs/2501.00439}{{\tt arXiv:2501.00439
  [hep-th]}}.

\bibitem{Marsot:2021tvq}
L.~Marsot, ``{Planar Carrollean dynamics, and the Carroll quantum equation},''
  \href{http://dx.doi.org/10.1016/j.geomphys.2022.104574}{{\em J. Geom. Phys.}
  {\bf 179} (2022)  104574}, \href{http://arxiv.org/abs/2110.08489}{{\tt
  arXiv:2110.08489 [math-ph]}}.

\bibitem{Mehra:2023rmm}
A.~Mehra and A.~Sharma, ``{Toward Carrollian quantization: Renormalization of
  Carrollian electrodynamics},''
  \href{http://dx.doi.org/10.1103/PhysRevD.108.046019}{{\em Phys. Rev. D} {\bf
  108} (2023) no.~4, 046019}, \href{http://arxiv.org/abs/2302.13257}{{\tt
  arXiv:2302.13257 [hep-th]}}.

\bibitem{Martin:2026xvl}
C.~P. Martin, ``{Carrollian Yang-Mills theories in the homogeneous temporal
  gauge},'' \href{http://arxiv.org/abs/2610.18715}{{\tt arXiv:2610.18715
  [hep-th]}}.

\bibitem{Copetti:2019ooe}
C.~Copetti, ``{Torsion and anomalies in the warped limit of Lifschitz
  theories},'' \href{http://dx.doi.org/10.1007/JHEP01(2020)190}{{\em JHEP} {\bf
  01} (2020)  190}, \href{http://arxiv.org/abs/1909.01157}{{\tt
  arXiv:1909.01157 [hep-th]}}.

\bibitem{Isberg:1993av}
J.~Isberg, U.~Lindstrom, B.~Sundborg, and G.~Theodoridis, ``{Classical and
  quantized tensionless strings},''
  \href{http://dx.doi.org/10.1016/0550-3213(94)90056-6}{{\em Nucl. Phys. B}
  {\bf 411} (1994)  122--156}, \href{http://arxiv.org/abs/hep-th/9307108}{{\tt
  arXiv:hep-th/9307108}}.

\bibitem{Bagchi:2013bga}
A.~Bagchi, ``{Tensionless Strings and Galilean Conformal Algebra},''
  \href{http://dx.doi.org/10.1007/JHEP05(2013)141}{{\em JHEP} {\bf 05} (2013)
  141}, \href{http://arxiv.org/abs/1303.0291}{{\tt arXiv:1303.0291 [hep-th]}}.

\bibitem{Gustafsson:1994kr}
H.~Gustafsson, U.~Lindstrom, P.~Saltsidis, B.~Sundborg, and R.~van Unge,
  ``{Hamiltonian BRST quantization of the conformal string},''
  \href{http://dx.doi.org/10.1016/0550-3213(95)00051-S}{{\em Nucl. Phys. B}
  {\bf 440} (1995)  495--520}, \href{http://arxiv.org/abs/hep-th/9410143}{{\tt
  arXiv:hep-th/9410143}}.

\bibitem{Figueroa-OFarrill:2024wgs}
J.~M. Figueroa-O'Farrill and G.~S. Vishwa, ``{The BRST quantisation of chiral
  BMS-like field theories},'' \href{http://dx.doi.org/10.1063/5.0237868}{{\em
  J. Math. Phys.} {\bf 66} (2025) no.~4, 042303},
  \href{http://arxiv.org/abs/2407.12778}{{\tt arXiv:2407.12778 [hep-th]}}.

\bibitem{Batlle:2024ahz}
C.~Batlle, J.~M. Figueroa-O'Farrill, J.~Gomis, and G.~S. Vishwa, ``{BMS-like
  algebras: Canonical realisations and BRST quantisation},''
  \href{http://dx.doi.org/10.1063/5.0285397}{{\em J. Math. Phys.} {\bf 67}
  (2026) no.~9, 092301}, \href{http://arxiv.org/abs/2411.14866}{{\tt
  arXiv:2411.14866 [hep-th]}}.

\bibitem{Sheikh-Jabbari:2026tpf}
M.~M. Sheikh-Jabbari and H.~Yavartanoo, ``{Null strings gauged and reloaded,
  II: Consistent classical treatment of the null strings},''
  \href{http://dx.doi.org/10.1016/j.physletb.2026.140775}{{\em Phys. Lett. B}
  {\bf 880} (2026)  140775}, \href{http://arxiv.org/abs/2605.26822}{{\tt
  arXiv:2605.26822 [hep-th]}}.

\bibitem{Duary:2026rlo}
S.~Duary and S.~Maji, ``{Path integral quantization of null bosonic strings
  with Carroll-Weyl ghosts},'' \href{http://arxiv.org/abs/2606.04999}{{\tt
  arXiv:2606.04999 [hep-th]}}.

\bibitem{Duary:2026lmk}
S.~Duary and S.~Maji, ``{BRST quantization of Carroll-Weyl gauged null
  strings},'' \href{http://arxiv.org/abs/2608.02731}{{\tt arXiv:2608.02731
  [hep-th]}}.

\bibitem{Chen:2026cau}
B.~Chen and Z.~Hu, ``{Quantum Anomalies of Tensionless Bosonic Strings},''
  \href{http://arxiv.org/abs/2608.02987}{{\tt arXiv:2608.02987 [hep-th]}}.

\bibitem{Figueroa-OFarrill:2025njv}
J.~Figueroa-O'Farrill, E.~Have, and N.~A. Obers, ``{Quantum carrollian bosonic
  strings},'' \href{http://dx.doi.org/10.1007/JHEP07(2026)098}{{\em JHEP} {\bf
  07} (2026)  098}, \href{http://arxiv.org/abs/2509.04397}{{\tt
  arXiv:2509.04397 [hep-th]}}.

\bibitem{Duary:2026izp}
S.~Duary and S.~Maji, ``{Null string holography in AdS from local BRST
  descent},'' \href{http://arxiv.org/abs/2610.10540}{{\tt arXiv:2610.10540
  [hep-th]}}.

\bibitem{Herfray:2020rvq}
Y.~Herfray, ``{Asymptotic shear and the intrinsic conformal geometry of
  null-infinity},'' \href{http://dx.doi.org/10.1063/5.0003616}{{\em J. Math.
  Phys.} {\bf 61} (2020) no.~7, 072502},
  \href{http://arxiv.org/abs/2001.01281}{{\tt arXiv:2001.01281 [gr-qc]}}.

\bibitem{Herfray:2021qmp}
Y.~Herfray, ``{Carrollian manifolds and null infinity: A view from Cartan
  geometry},'' \href{http://arxiv.org/abs/2112.09048}{{\tt arXiv:2112.09048
  [gr-qc]}}.

\bibitem{Hartong:2026bvh}
J.~Hartong, ``{The Geometry of Gravitational Radiation},''
  \href{http://arxiv.org/abs/2609.09954}{{\tt arXiv:2609.09954 [hep-th]}}.

\bibitem{Figueroa-OFarrill:2022mcy}
J.~Figueroa-O'Farrill, E.~Have, S.~Prohazka, and J.~Salzer, ``{The gauging
  procedure and carrollian gravity},''
  \href{http://dx.doi.org/10.1007/JHEP09(2022)243}{{\em JHEP} {\bf 09} (2022)
  243}, \href{http://arxiv.org/abs/2206.14178}{{\tt arXiv:2206.14178
  [hep-th]}}.

\bibitem{Achucarro:1986uwr}
A.~Achucarro and P.~K. Townsend, ``{A Chern-Simons Action for Three-Dimensional
  anti-De Sitter Supergravity Theories},''
  \href{http://dx.doi.org/10.1016/0370-2693(86)90140-1}{{\em Phys. Lett. B}
  {\bf 180} (1986)  89}.

\bibitem{Witten:1988hc}
E.~Witten, ``{(2+1)-Dimensional Gravity as an Exactly Soluble System},''
  \href{http://dx.doi.org/10.1016/0550-3213(88)90143-5}{{\em Nucl. Phys. B}
  {\bf 311} (1988)  46}.

\bibitem{Baulieu:1987jz}
L.~Baulieu and M.~P. Bellon, ``{Beltrami Parametrization and String Theory},''
  \href{http://dx.doi.org/10.1016/0370-2693(87)90594-6}{{\em Phys. Lett. B}
  {\bf 196} (1987)  142--150}.

\bibitem{Wetzstein:2025tqv}
T.~Wetzstein, {\em {From ghosts to holograms : a BRST road to asymptotic
  symmetries}}.
\newblock PhD thesis, LPTHE - Laboratoire de Physique Th{\'e}orique et Hautes
  Energies - SU - Sorbonne Universit{\'e} - CNRS - Centre National de la
  Recherche Scientifique, 2025.

\bibitem{Brandt}
F.~Brandt, ``{Local BRST cohomology and covariance},''
  \href{http://dx.doi.org/10.1007/s002200050248}{{\em Commun. Math. Phys.} {\bf
  190} (1997)  459--489}, \href{http://arxiv.org/abs/hep-th/9604025}{{\tt
  arXiv:hep-th/9604025}}.

\bibitem{BBHEYM}
G.~Barnich, F.~Brandt, and M.~Henneaux, ``{Local BRST cohomology in Einstein
  Yang-Mills theory},''
  \href{http://dx.doi.org/10.1016/0550-3213(95)00471-4}{{\em Nucl. Phys. B}
  {\bf 455} (1995)  357--408}, \href{http://arxiv.org/abs/hep-th/9505173}{{\tt
  arXiv:hep-th/9505173}}.

\end{thebibliography}\endgroup

\end{document}